\documentclass[a4paper,11pt]{article}
\pdfoutput=1 

\usepackage{jheppub} 

\usepackage[T1]{fontenc} 
\usepackage{caption}
\usepackage{tikz}
\usepackage{subcaption}
\usepackage{graphicx}
\usepackage{array}
\usepackage{makecell}
\usepackage{longtable}
\usepackage{float}
\usepackage{bm}
\usepackage{cleveref}
\usepackage[export]{adjustbox}[2011/08/13]

\definecolor{darkgreen}{rgb}{0.1,0.5,0.1}
\definecolor{cerulean}{rgb}{0.0, 0.48, 0.65}

\newcommand{\pmssm}{pMSSM}

\usepackage{amsmath}
\usepackage{graphicx}

\title{Iterative Flows: Towards an exhaustive search of the PMSSM}
\author{Jason Baretz$^{a}$}
\author{Jacob Hollingsworth$^{a}$}
\author{Daniel Whiteson$^{a}$}

\affiliation{$^{a}$Department of Physics and Astronomy, University of California, Irvine, CA, USA 92627}

\abstract{ The phenomenological MSSM (pMSSM) is a 19-dimensional HEP theory space which holds significant influence  in guiding new LHC experiments and analyses. Small or irregular enclaves of theory points which meet experimental constraints could inspire novel analyses, but finding them by brute-force search is intractable because of the pMSSM's high-dimensionality (a raster/grid scan with just 2 values per dimension would require $2^{19}$ individual point evaluations). To make matters worse, the more experimental constraints one wishes to apply in unison, the lower the resolution of any found enclave, making it easy for potentially-promising 'fertile islands' to avoid detection entirely. This makes drawing definitive conclusions about which regions are viable under experiment a non-trivial challenge.  We utilize normalizing flows to perform an \textit{iterative} search of the 19-dimensional \pmssm{} across multiple experimental constraints. After learning the distribution of theory points which meet a single constraint, we generate a new dataset which we use to train on the distribution which meets 2 simultaneous constraints, and so on. While most searches are forced to choose between going "deep" (many constraints) or "wide" (more coverage of the search space), our iterative methodology allows us to bridge the gap and apply these constraints jointly to conduct a thorough search without loss of resolution.

}

\begin{document}
\maketitle

\section{Introduction}
 In the growing field of Machine Learning (ML) for High Energy Physics (HEP) theory applications, one common task is efficiently searching through a large 'parameter space' for individual theories which agree with experiment ~\cite{Caron2017, Kronheim_2021, Bridges_2011,Hollingsworth:2021sii, Morrison:2022, Abel_2014,Souza,https://doi.org/10.48550/arxiv.1805.03615,park2022neural,brehmer2020flows,kumar2022manifold,kumar2022shining,baretz2025aiassistedneutrinoflavortheory,baretz2023visualizationefficientgenerationconstrained}. This is difficult because the theory parameters are expressed at the Grand Unified Theory (GUT) scale and the experimental observables are expressed at the weak scale. While there exists a mapping from GUT to weak via evaluation software, 
 experimental observables cannot be simply mapped onto GUT parameter spaces. This difficulty is compounded by the high-dimensionality of many HEP parameter spaces. For instance the Minimal Super-Symmetric Model (MSSM) has >100 parameters ~\cite{MARTIN_1998}.  
 Broadly speaking, these searches can currently be divided into two categories: 
    \begin{itemize}
    \item 'Search-as-you-go' methods 
     which explore theory space $\textit{sequentially}$ without the overhead of a large initial scan, but do so with limited breadth, often introducing potential for bias \cite{Morrison:2022, baretz2025aiassistedneutrinoflavortheory,https://doi.org/10.48550/arxiv.1805.03615,chatterjee2025exploringbsmparameterspace, harvey2021particlephysicsmodelbuilding,nishimura2025reinforcementlearningbasedstatisticalsearch,Wojcik_2025,carta2025bpsspectroscopyreinforcementlearning,Halverson_2019,Nishimura_2023,Chatterjee_2025,Caron_2019}   
      
    \item 'Proportional' methods \footnote{  Naively, one might define a method as 'ideally proportional' if it generates points which minimize the earth-mover or Wasserstein distance \cite{710701,Givens1984ACO} with respect to the desired target distribution. However this is complicated in our case because our methodology seeks explicitly to discover regions of the parameter space which a naive scan has missed due to lack of resolution. For our purposes then, we utilize "reproducing the proportionality" as qualitative description of the model's ability to avoid biased under-sampling of regions that the naive scan suggests should contain valid theory points. In the ideal case, a proportional method should not overlook any such regions.  \label{fn:prop}} 
    which perform high-dimensional interpolation to generate theory points from a desired distribution, but require a typically large initial dataset to accurately do so \cite{Hollingsworth:2021sii,park2022neural,brehmer2020flows,kumar2022manifold,kumar2022shining,Souza}. 
  
    \end{itemize}
    
    While 'as-you-go' searches are highly adept at finding viable models in 'needle-in-a-haystack' contexts like previously unexplored spaces, they are not designed to exhaustively search through theory-space, and cannot capture the full breadth of desirable points across various sub-regions without incurring significant bias. To do so requires a methodology which can capture the underlying proportionality of the desired subspace to ensure that promising regions are not overlooked: Only proportional methods can approximate an initial distribution this way. If one is satisfied with finding \textit{any} good model, as-you-go methods will suffice, but to find \textit{every} good model---or even rule out a search space's viability entirely---requires a proportional methodology.
    \par
\begin{figure}[H]
\centering
\includegraphics[scale=0.6]{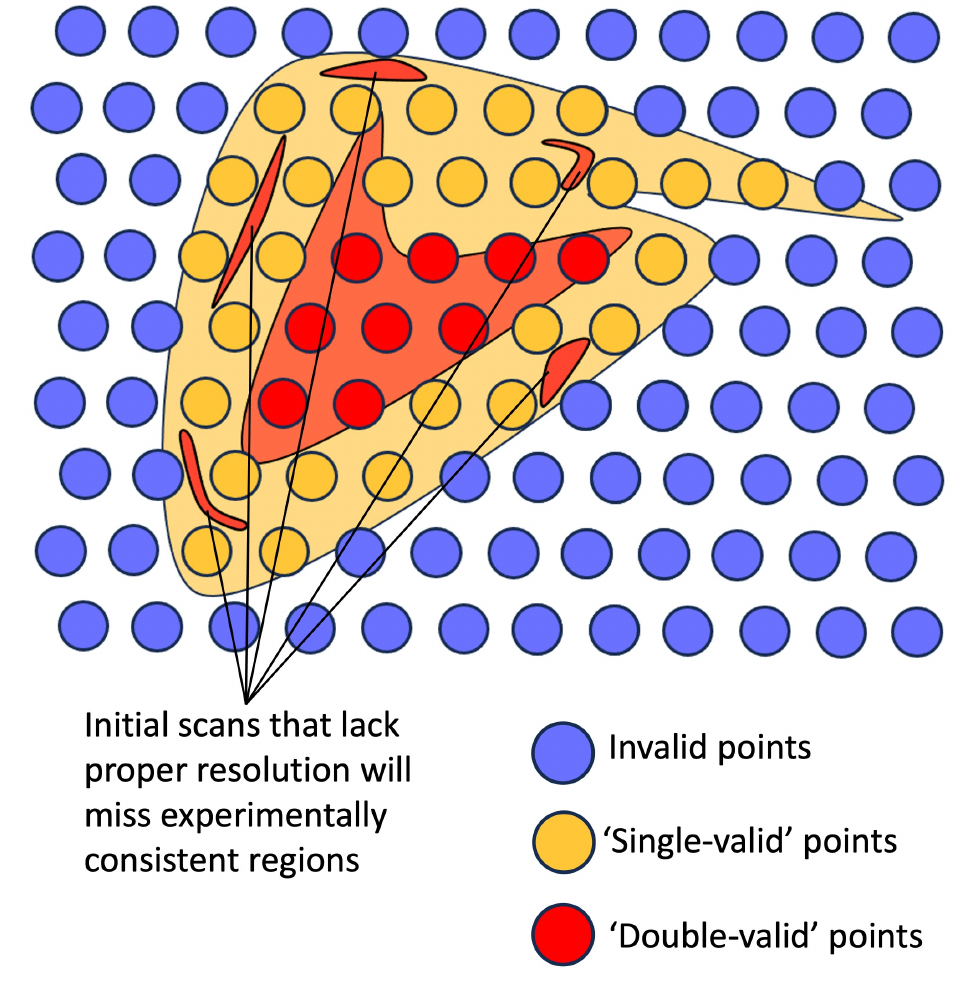}
\caption{A simplified 2D cartoon demonstrating the issue with applying multiple experimental constraints at once on the same dataset/scan. Insufficient resolution means that irregular but desirable regions in theory space may be overlooked. Interesting and unique theories may hide in these enclaves.}
\label{fig:scand}
\end{figure}

 The accuracy of such proportional methods depends heavily on the initial training data, which is a significant limitation: Biased or sparse training data can inadvertently teach an ML model to ignore promising regions of search space. \textbf{Crucially}, this poses particular difficulty when attempting to apply multiple constraints in parallel: the more one constricts, the sparser and less reliable data from that initial scan becomes in representing the true nature of the multi-valid subspace. 
In high dimensional spaces, where initial scans often lack the sufficient resolution to adequately represent such complex distributions, the small, irregular or isolated pockets containing desirable models can easily be overlooked, as demonstrated by the simplified illustration in \ref{fig:scand}.  
    \par
    However, using such methods \textit{iteratively} presents an appealing solution to this problem: since new datasets can be generated between each additional constraint, the search-resolution is not diluted. Building on past work ~\cite{Hollingsworth:2021sii}, we perform an iterative search of the Phenonmenological MSSM ({\pmssm}), a 19-dimensional subspace of the MSSM \cite{Djouadi1998d,Djouadi:1999}.\par
    
    Because immense spaces like the full MSSM are essentially intractable to search,  the \pmssm{} acts as a simplified, theory-motivated intermediary, by enforcing three high-level constraints:  No new sources of CP violation, no flavor-changing neutral currents, and first-second generation universality \cite{Djouadi1998d}. These limitations exclude phenomenologically ill-behaved portions of the MSSM while also reducing the over-all dimensionality and allowing searches to take place \cite{Djouadi1998d}.
    While tightening experimental constraints   \cite{Abel_2014,PhysRevLett.126.141801} and lack of direct detection at colliders \cite{FAWCETT:20168R} have gradually disfavored the PMSSM amongst other possible theories, it still plays a significant role in guiding current Large Hadron Collider (LHC) experiments and inspiring new analyses \cite{Ghosh_2012, HAN2017470,PhysRevD.83.095019,Buchmueller2014,Bridges_2011,cahillrowley2013pmssm,PhysRevD.91.055002,Aad_2015,Khachatryan_2016,https://doi.org/10.48550/arxiv.2207.05103} making it very relevant to present-day HEP physics.

    \par We proceed with our iterative search of the \pmssm{} as follows: Instead of learning multiple experimental constraints in parallel, we do so in series. Once a constraint is learned with the correct proportionality, a new dataset is generated 
    and the cycle repeats.  We utilize normalizing flows for this task, a generative method known for its reliability in reproducing the proportionality of high dimensional data \cite{Kobyzev_2021}, to generate points which satisfy a multitude of constraints simultaneously. Importantly, the iterative nature of our search method ensures that the space is probed without loss of search-resolution, minimizing the possibility of missing small or isolated but promising regions of theory space.
\par
We proceed as follows: In section 2 we describe the task  and define our experimental constraints and detail our initial dataset generation procedures. In section 3 we describe the specifics of our iterative approach. In section 4  we present and discuss our results. Section 5 consists of additional discussion and conclusions.     

\section{Task \& Initial Dataset}
 To perform an exhaustive search of the {\pmssm} for points which satisfy multiple experimental constraints, we require a methodology which
\begin{itemize}
    \item  captures the proportionality of the underlying valid subspace with high accuracy, 
    \item allows for the iterative generation of subsequent training datasets, to prevent resolution loss. 
\end{itemize}
In each leg i of the search, we define as 'j-valid' those theory points which meet the $i=j$-th desired constraint as well as all $j-1$ previous constraints. Theory points which meet \textit{all 7} of the listed constraints will be referred to from here on as '7-valid' points. Our list of experimental constraints is defined in Table~\ref{tab:expcons} and all references to 'simultaneous constraints' in this work will assume the specific ordering provided therein. While there are many possible choices for experimental constraints, previous studies have focused on these \cite{https://doi.org/10.48550/arxiv.1805.03615, Souza,Morrison:2022, Hollingsworth:2021sii, baretz2023visualizationefficientgenerationconstrained}.

 \begin{table}[h]
 \centering
         \caption{A list of relevant experimental constraints for our search, presented in order of their application.}
         \label{tab:expcons}
         \centering
\begin{tabular}{l | c  l} 
 \hline \hline
 j & Constraint & Description \\ [0.5ex] 
 \hline
 1 &  122.09 GeV $\leq m_h \leq$ 128.09 GeV ~\cite{20121,ce431d39f29d462482f95f2cb27c9583} & Mass of Higgs Boson\\ 
2 &  $m_{LSP}=\chi^0_1$ \cite{Morrison:2022}& Neutralino LSP  \\
3 & $0.08 \leq \sigma_{DM}h^2 \leq 0.14 $ ~\cite{Spergel_2003,Bennett_2013}  & Dark Matter Relic Density \\
4 & $ 5.6 \times 10^{-10} \leq a^{SUSY}_\mu \leq  44.6 \times 10^{-10}$ \cite{PhysRevD.73.072003,PhysRevLett.126.141801} &  Magnetic Muon Moment\\ 
5 & $ 0.7 \leq \frac{BR(B_u \rightarrow \tau\nu)}{BR(B_u \rightarrow \tau\nu)_{SM}} \leq 1.38$ ~\cite{Akeroyd2010-xh,heavyflavoraveraginggroup2014averagesbhadronchadrontaulepton} & Ratio of MSSM/SM Branching Fractions \\
6  & $ 2.142 \times 10^{-9}\leq BR(B_s^0 \rightarrow \mu^+\mu^-) \leq 3.658 \times 10^{-9}$ ~\cite{Khachatryan2015-nq} & Dimuon Branching fraction \\
7 & $ 3.104 \times 10^{-4}\leq BR(B \rightarrow X_s\gamma) \leq 3.756 \times 10^{-4}$ ~\cite{heavyflavoraveraginggroup2014averagesbhadronchadrontaulepton}  & Radiative Branching Fraction \\ 
 \hline \hline
\end{tabular}
\end{table}
 \par
We begin with an initial uniform scan of $\mathcal{O}(20.9M)$ \pmssm{} points, as described in Table ~\ref{tab:pmssm}. The subset of this dataset which satisfies the $j=1$ constraint, the mass of the Higgs Boson, is then used to train our first flow. All theory points are evaluated via SOFTSUSY 4.1.10 and MicrOMEGAS 5.2.6 ~\cite{ALLANACH2002305,micrOMEGAs}. We normalize all data values to between 0 and 1 before training.

 \begin{table}[h]
 \centering
         \caption{Ranges for the {\pmssm} parameters used in the initial brute-force scan $D_0$. Before training an additional pre-processing step was taken to manually remove the gaps in $|M_1|< 0.05$ TeV, $|M_2|< 0.1$ TeV, and $|\mu|< 0.1$ TeV. This step was reversed during the generation of new data.}
         \label{tab:pmssm}
         \centering
\begin{tabular}{c c c} 
 \hline \hline
 Parameter & Domain & Description \\ [0.5ex] 
 \hline
 $|M_1|$ & [0.05,4] TeV & Bino Mass \\ 
$|M_2|$ & [0.1,4] TeV & Wino Mass \\
$M_3$ & [0.4,4] TeV & Gluino Mass  \\
$|\mu|$ & [0.1,4] TeV & Bilinear Higgs Mass \\ 
$M_A$ & [0.1,4] TeV & Pseudo-scalar Higgs Mass \\
$|A_b|$ & [0,4] TeV & Trilinear Bottom Coupling  \\ 
$|A_t|$ & [0,4] TeV & Trilinear Top Coupling\\
$|A_\tau|$ & [0,4] TeV & Trilinear $\tau$ Coupling \\ 
$m_{\tilde{L}_1}$ & [0.1,4] TeV & 1st Generation L.h. Slepton Mass  \\
$m_{\tilde{L}_3}$ & [0.1,4] TeV & 3rd Generation L.h. Slepton Mass \\
$m_{\tilde{e}_1}$ & [0.1,4] TeV & 1st Generation R.h. Slepton Mass \\ 
$m_{\tilde{e}_3}$ & [0.1,4] TeV & 3rd Generation R.h. Slepton Mass   \\
 $m_{\tilde{Q}_1}$ & [0.4,4] TeV & 1st Generation L.h. Squark Mass  \\ 
 $m_{\tilde{Q}_3}$ & [0.2,4] TeV & 3rd Generation L.h. Squark Mass  \\ 
$m_{\tilde{u}_1}$ & [0.4,4] TeV & 1st Generation R.h. up-type Squark Mass  \\
$m_{\tilde{u}_3}$ & [0.2,4]  TeV & 3rd Generation R.h. up-type Squark Mass   \\
$m_{\tilde{d}_1}$ & [0.4,4] TeV & 1st Generation R.h. down-type Squark Mass   \\
$m_{\tilde{d}_3}$ & [0.2,4]  TeV & 3rd Generation R.h. down-type Squark Mass   \\
$\tan\beta$ & [1,60] & Ratio of Higgs VEVs\\ [1ex] 
 \hline \hline
\end{tabular}
\end{table}

 \begin{figure}[h]
\centering
\includegraphics[scale=0.5]{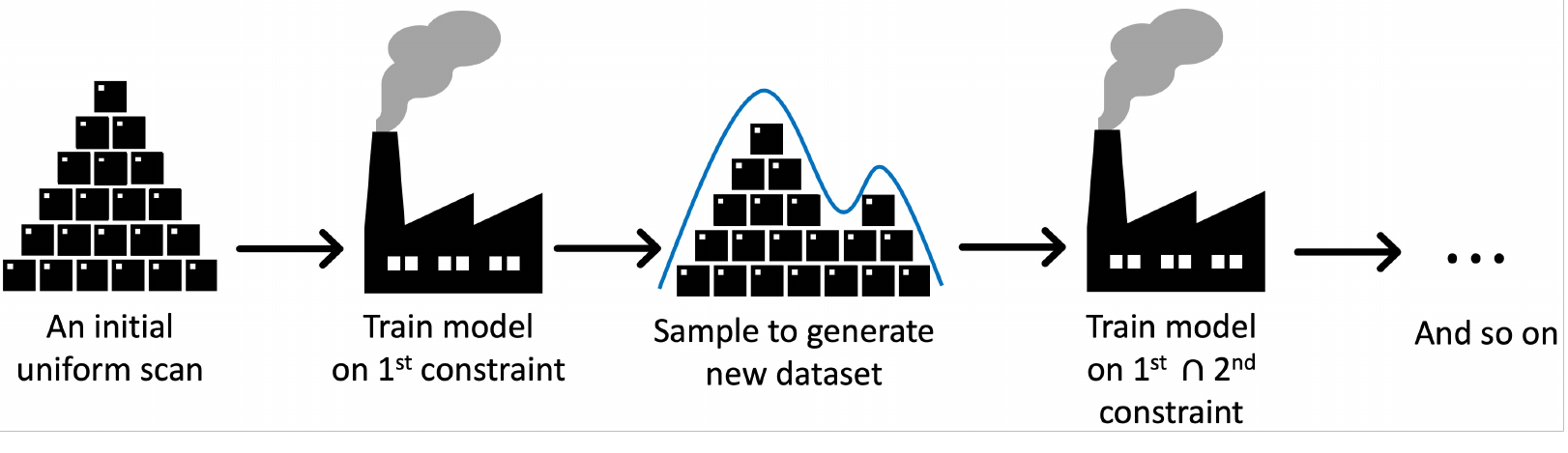}
\caption{A simplified cartoon demonstrating an iterative training regimen. While our methodology uses the cumulative valid points from all prior datasets to train the next flow, in practice the majority of these points frequently come from the most recent preceding flow.}
\label{fig:scand2}
\end{figure}
       
\section{Approach}
\subsection{A Brief Introduction to Normalizing Flows}
 Normalizing flows are invertible mappings which take points from an easy-to-sample base distribution, typically a gaussian, to a more complex target distribution \cite{Kobyzev_2021}. They are known for high fidelity and low bias in recovering the proportionality of the desired distribution~\cite{papamakarios2018masked,Golling_2023, klein2022flowsflowstrainingnormalizing,Lipman2022-rt}: a crucial property for the iterative nature of our task, to minimize compounding of errors. This mapping is learned by maximizing the log-likelihood of training data from the desired distribution \cite{Kobyzev_2021}. For our purposes, we choose a map which is the composite of successive autoregressive transformations, specifically rational quadratic splines \cite{papamakarios2018masked,durkan2019neural} defined over the interval $[-B,B]$. A more rigorous description of this methodology can be found here: \cite{Hollingsworth:2021sii,mlapr} .
    
\subsection{Iterating Our Flows}
 Our iteration procedure is as follows:
    \begin{enumerate}
  \item Flow $F_i$ is trained on data $T_i$ to generate points which satisfy i constraints simultaneously, using the constraint ordering listed in Table \ref{tab:expcons}.
  \item A new dataset $D_i$ is generated from $F_i$ and evaluated. 
  \item If $O_{in}$ is the subset of $D_i$ which satisfies $\textit{only}$ the $n$th constraint,\footnote{While it is possible, and in fact desirable, for individual points in $O_{in}$ to satisfy other constraints beyond the nth constraint, there is no guarantee of this, and the set is defined as only those points from $D_i$ which meet the nth constraint. For example, all points in $O_{11}$ \textit{must} be valid under the $n=1$ constraint, but may or may not be valid under the other $n>1$ constraints.}  then we can define \[ S_i^j=\bigcap_{n=1}^{j}O_{in},\] as the subset of $D_i$ which satisfies j constraints $\textit{simultaneously}$, using the Table \ref{tab:expcons} ordering, and the efficiency of the ith leg of the search under j simultaneous constraints can be expressed as $E_i^j=\frac{|S_i^j|}{|D_i|}$.
  \item Our new training data can then be written as: \[ T_{i+1}=\bigcup_{n=1}^{i} S_n^{i+1},\] where $D_0$ represents our initial scan as described in Table \ref{tab:pmssm}. For example, $T_2 = S_0^2 \cup S_1^2$.
  \item Repeat the process, training $F_{i+1}$ on $T_{i+1}$, and  generating $D_{i+1}$, and so on.
\end{enumerate}
 To ensure our search resolution is not lost, each new $D_i$ generated consists of $\mathcal{O}(22M)$ points. We assert that this high number of evaluations allows us to search the space more thoroughly than contemporary 'as-you-go' approaches, while applying more constraints than standard proportional searches.

\section{Results and Discussion}
\begin{figure}[h]
\centering
\includegraphics[scale=0.53]{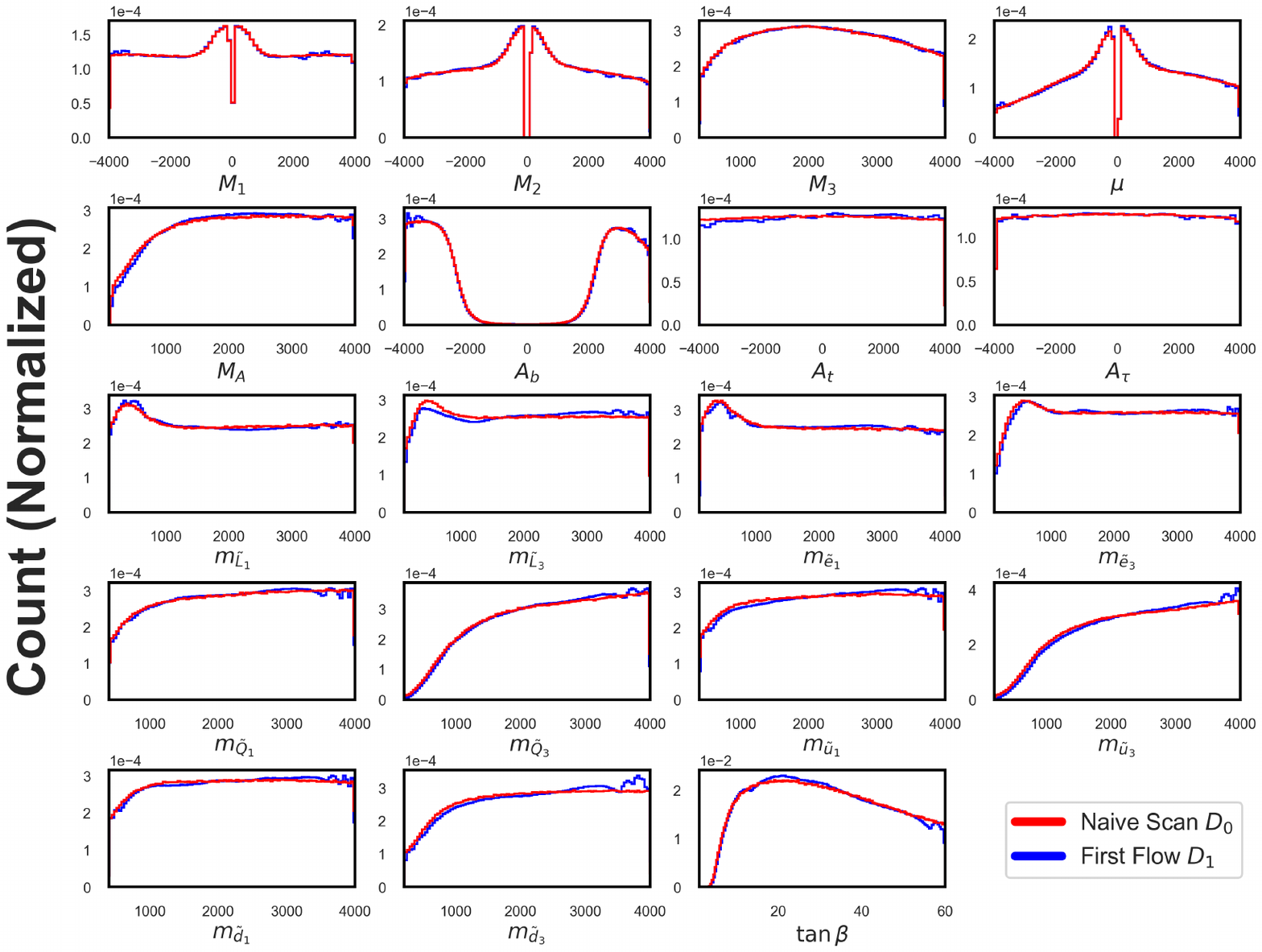}
\caption{The normalized distributions of Higgs-valid \pmssm{} subsets are shown here: $S^1_0$ from the naive scan $D_0$ in red and $S^1_1$ from the flow-generated $D_1$ in blue. The proportionalities are a close match, demonstrating that our flow is behaving as expected in capturing the proportionality of the Higgs-valid subspace.}
\label{fig:ghistH}
\end{figure}

\begin{figure}[h]
\centering
\includegraphics[scale=0.53]{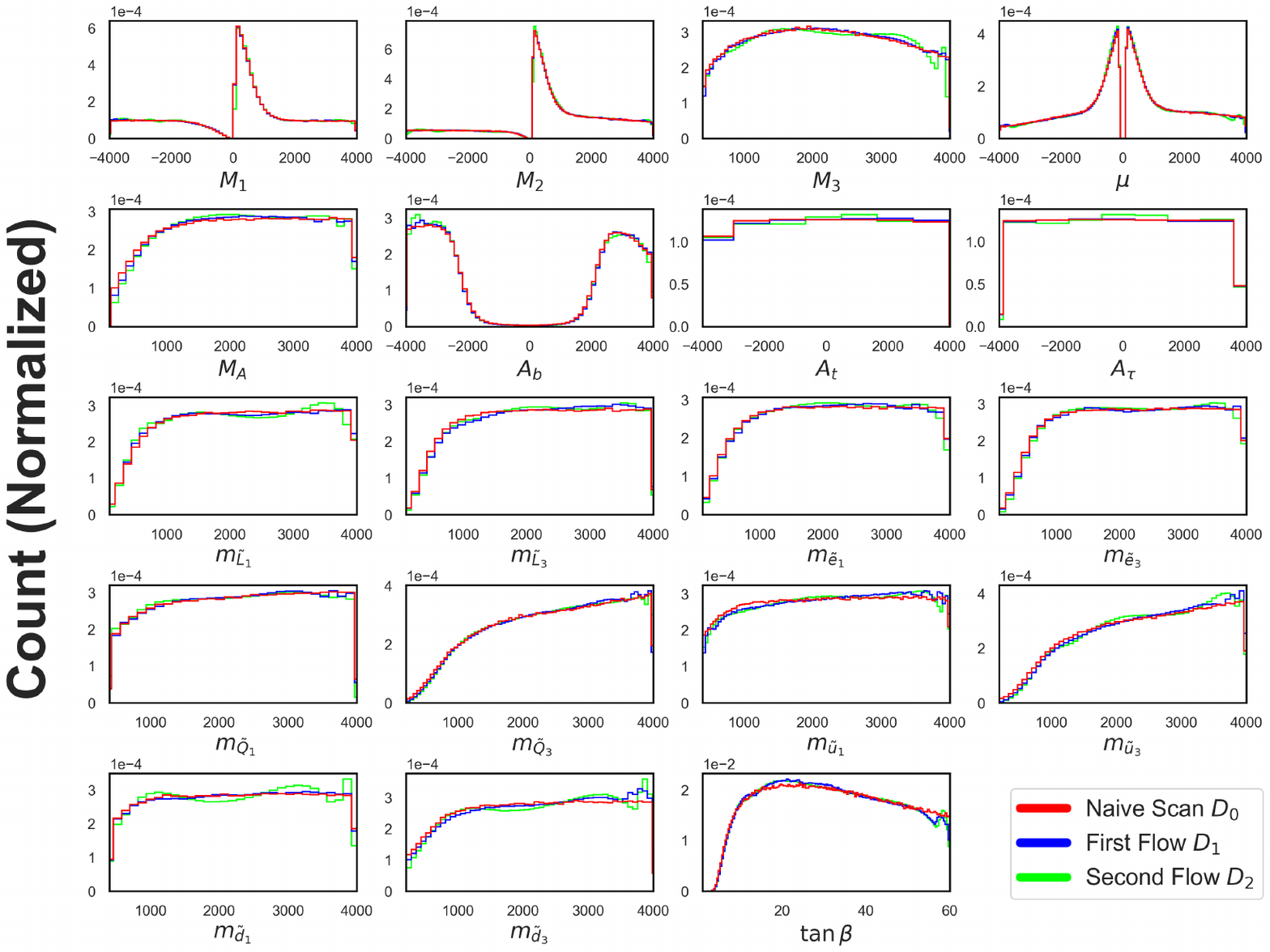}
\caption{The normalized distributions of '2-valid' \pmssm{} subsets are shown here: $S^2_0$ from the naive scan $D_0$ in red, $S^2_1$ from $D_1$ in blue, and $S^2_2$ from $D_2$ in green, whose flow was trained on $S^2_0 \cup S^2_1$. We observe only minor deviations from the expected proportionality.}
\label{fig:ghistHL}
\end{figure}
 
 \begin{figure}[h]
\centering
\includegraphics[scale=0.53]{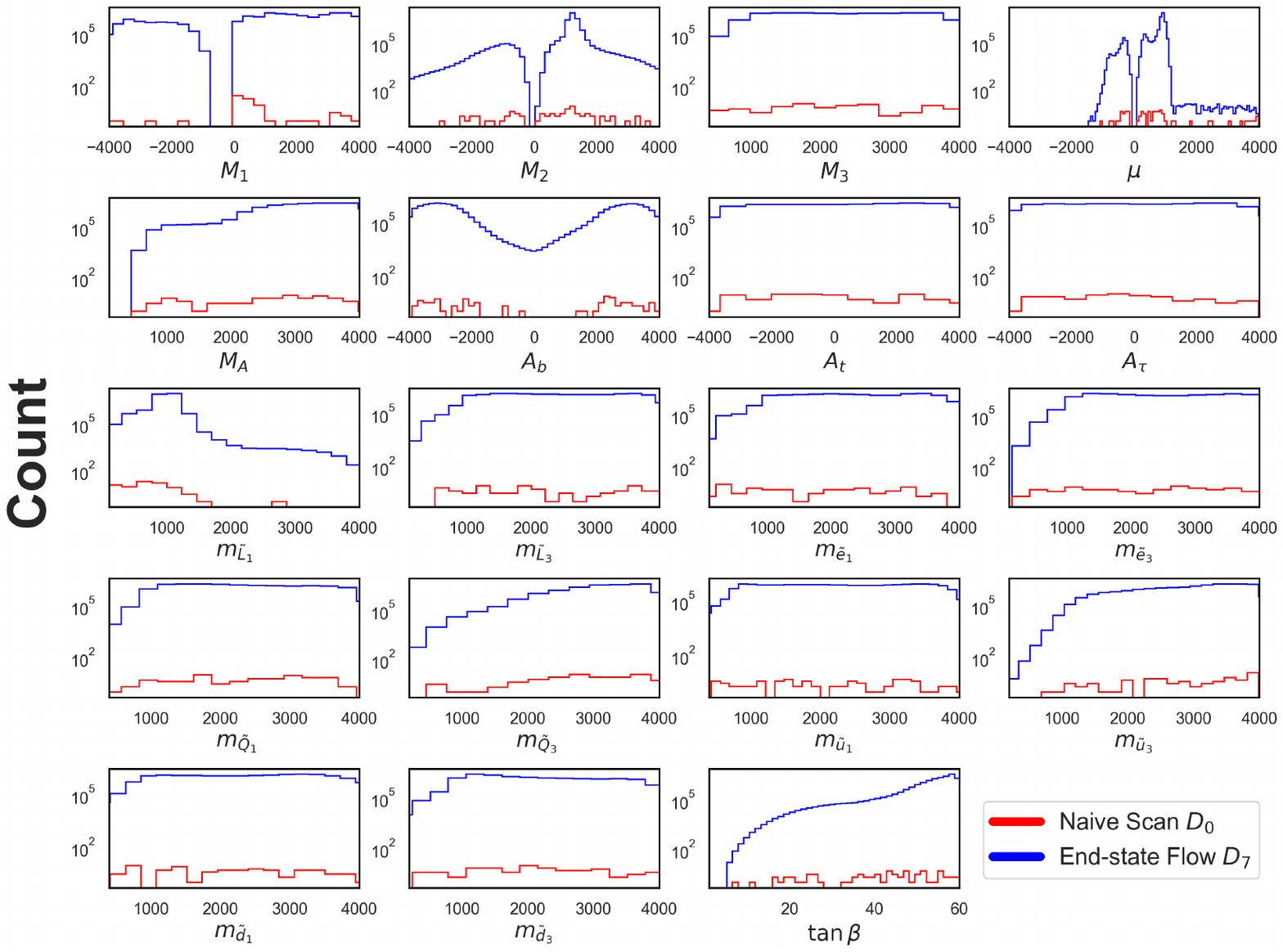}
\caption{The distribution of 7-valid \pmssm{} points $S^7_0$ from the naive scan $D_0$ are shown in red, against the 7-valid points $S^7_7$ from the flow-generated $D_7$ which are shown in blue. Several regions where the initial scan found few or no 7-valid points are in fact still viable. See discussion below for specific ranges.}
\label{fig:ghist}
\end{figure}

 \begin{figure}[h]
\centering
\includegraphics[scale=0.5]{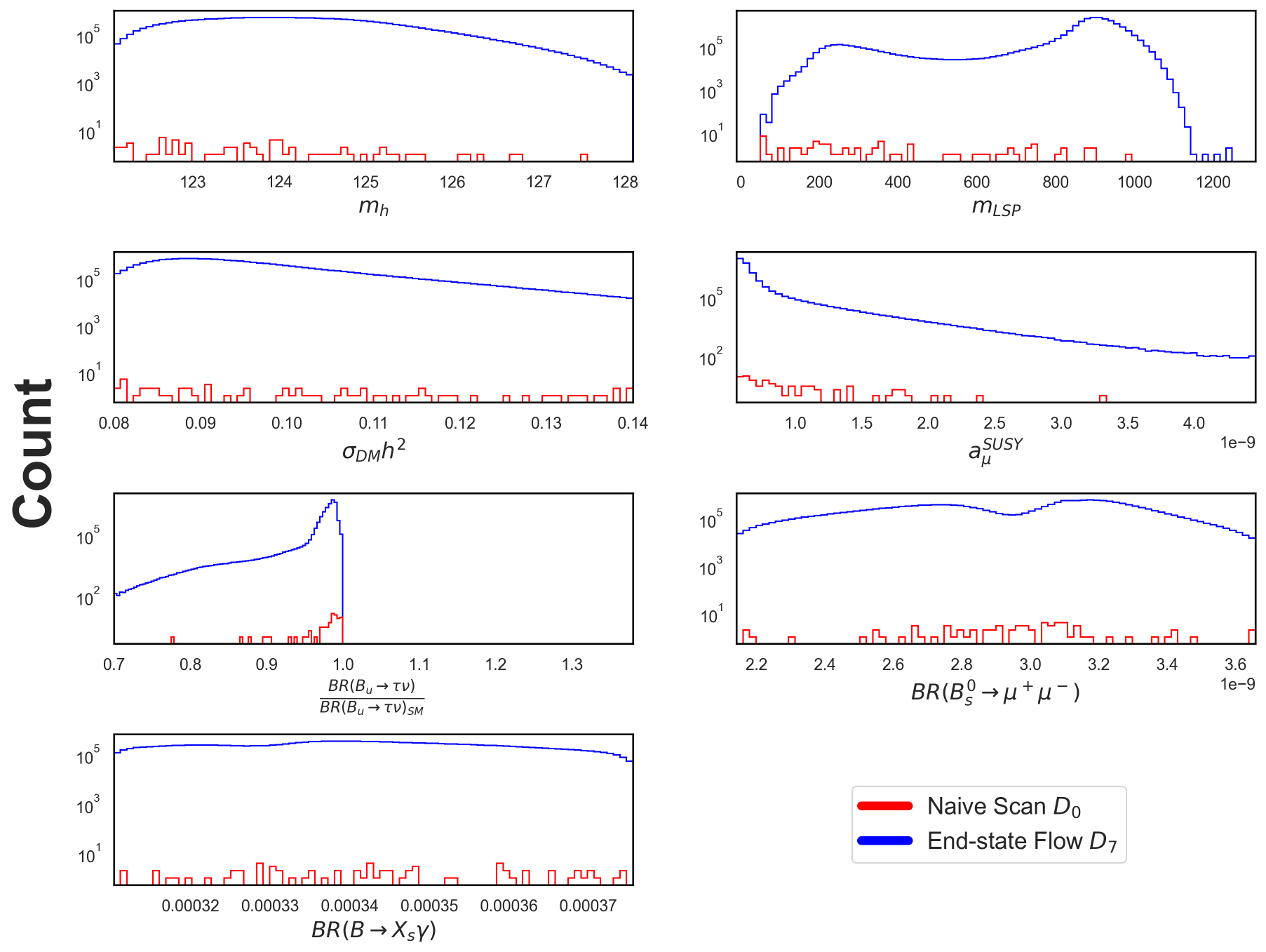}
\caption{The weak-scale observables of the two 7-valid subsets shown in figure \ref{fig:ghist} are shown here, as distributions in 'constraint space'. $S^7_0$ from $D_0$ is shown in red, and $S^7_7$ from $D_7$ in blue. Note that since constraint 2 ($m_{LSP}=\chi^0_1$) is not a range of values, the actual value of $m_{LSP}$ for points which meet this constraint is plotted here instead.} 
\label{fig:whist}
\end{figure}

\begingroup
\setlength{\tabcolsep}{2pt} 
\begin{center}
\begin{table}[h]
\caption{Table of efficiencies for each flow and set of constraints, where a "valid point" in each row is defined as one that meets both a.) the specified constraint, and b.) all prior constraints. Each dataset consists of $\mathcal{O}(22M)$ theory points with the exception of $D_0$ which contains $\mathcal{O}(20.9 M)$ points. The efficiency term for the ith leg of the training under j cumulative constraints, following the ordering in table \ref{tab:expcons}, can be written as $E_i^j=\frac{|S_i^j|}{|D_i|}$. The $E_i^{j=i}$ terms are marked here in bold.}
\label{tab:efficiencies}

\setlength{\tabcolsep}{4pt} 
\renewcommand{\arraystretch}{1.2} 
\resizebox{\textwidth}{!}{
\begin{tabular}{ |c|c|c|c|c|c|c|c|c|c|} 
\hline
 & &\multicolumn{8}{|c|}{Dataset} \\
\hline
j & Constraints   & $D_{i=0}$  & $D_1$ & $D_2$ &$D_3$ &$D_4$  & $D_5$ & $D_6$ & $D_7$\\
& (cumulative)&(Naive scan) &&&&&&&
\\
\hline
1&$m_h$ & 0.17081 & \textbf{0.87865} & 0.86881 & 0.74879 & 0.82514 & 0.91844 & 0.93258 &0.93844 \\ 2&
$m_{LSP}$  & 0.04407 & 0.23042 & \textbf{0.83470} & 0.67529 & 0.71766 & 0.89695  & 0.92749 &0.93365 \\ 3&
 $\sigma_{DM}h^2$   & 0.00115 & 0.00576 & 0.02025 & \textbf{0.44854} & 0.21395 & 0.72421  & 0.83947 &0.88689 \\ 4&
  $a^{SUSY}_\mu $    &  $1.0 \times 10^{-5}$ &  $5.1 \times 10^{-5}$ & 0.00016 & 0.00024 & \textbf{0.18960} & 0.70604  & 0.82870 &0.87775 \\ 5&
  $\frac{BR(B_u \rightarrow \tau\nu)}{BR(B_u \rightarrow \tau\nu)_{SM}} $    & $9.0 \times 10^{-6}$ & $4.5 \times 10^{-5}$ & 0.00014 & 0.00023 & 0.17998 & \textbf{0.70459}    & 0.82850 &0.87767 \\ 6&
  $ BR(B_s^0 \rightarrow \mu^+\mu^-) $    & $6.3\times 10^{-6}$ & $3.2 \times 10^{-5}$ & $9.8 \times 10^{-5}$ & 0.00017 & 0.14818 & 0.59905  & \textbf{0.81750} &0.87307 \\ 7&
  $ BR(B\rightarrow X_s \gamma) $    & $3.4 \times 10^{-6}$ & $1.9 \times 10^{-5}$ & $5.9 \times 10^{-5}$  & 0.00011 & 0.10178 & 0.42509 & 0.59386 & \textbf{0.86360}\\ 
\hline
\end{tabular}}
\end{table}
\end{center}
\endgroup

Overall we find our search method to be highly effective, generating points which meet all 7 experimental constraints simultaneously and with high efficiency.  Looking at the results of the first two legs of the training in  \cref{fig:ghistH,fig:ghistHL},
    we demonstrate that the flow captures the proportionality of the Higgs-valid subspace accurately and can then be iterated to the next constraint without introducing significant bias. 
     Over the course of iterating, with only $\mathcal{O}(174.9M)$ cumulative evaluations we are able to generate a total of $\mathcal{O}(43.7M)$ 7-valid points: a brute force scan would require $\mathcal{O}(12.8T)$ evaluations to produce the same quantity, making the task essentially intractable. 
   The resulting end state normalizing flow yields an overall efficiency improvement of more than 5 orders of magnitude compared to a naive scan.
   \par
    Furthermore, we find specifically that the iterative nature of our approach allowed for a level of high-resolution sampling that would not have been possible otherwise. Our naive scan had only 71 points which met all 7 constraints simultaneously: a single flow trained from only those points would undoubtedly miss subtle details of the valid manifold where novel theories might hide.  \par  Examining figure \ref{fig:ghist}, we see that our end-state flow was able to sample 7-valid points in several regimes where the initial scan lacked sufficient resolution, most notably $M_1<0$  GeV, $|A_b|<2000$ GeV and $m_{\tilde{L}_1}>1500$ GeV,
     but also the regions $M_2<2500$ GeV, 1000 GeV<$\mu$<3500 GeV, and $\tan \beta$<15.
    \par Looking at the weak-scale observable space (Fig. \ref{fig:whist}) we see similarly that the naive scan had significant difficulty finding 7-valid points in multiple regions, most visibly in the $m_h$>125.5 GeV, $m_{LSP}$>900 GeV, $a^{SUSY}_\mu$>2.0, $\frac{BR(B_u \rightarrow \tau\nu)}{BR(B_u \rightarrow \tau\nu)_{SM}}$ <0.9 and 2.2<$BR(B_s^0 \rightarrow \mu^+\mu^-)$<2.6 sectors of the valid subspace. Our normalizing flow was able to generate points from these regions without difficulty. \par
\begin{figure}[h]
    \centering
    \begin{tabular}{cc}
        \begin{subfigure}{0.46\textwidth}
            \centering
            \includegraphics[width=\textwidth]{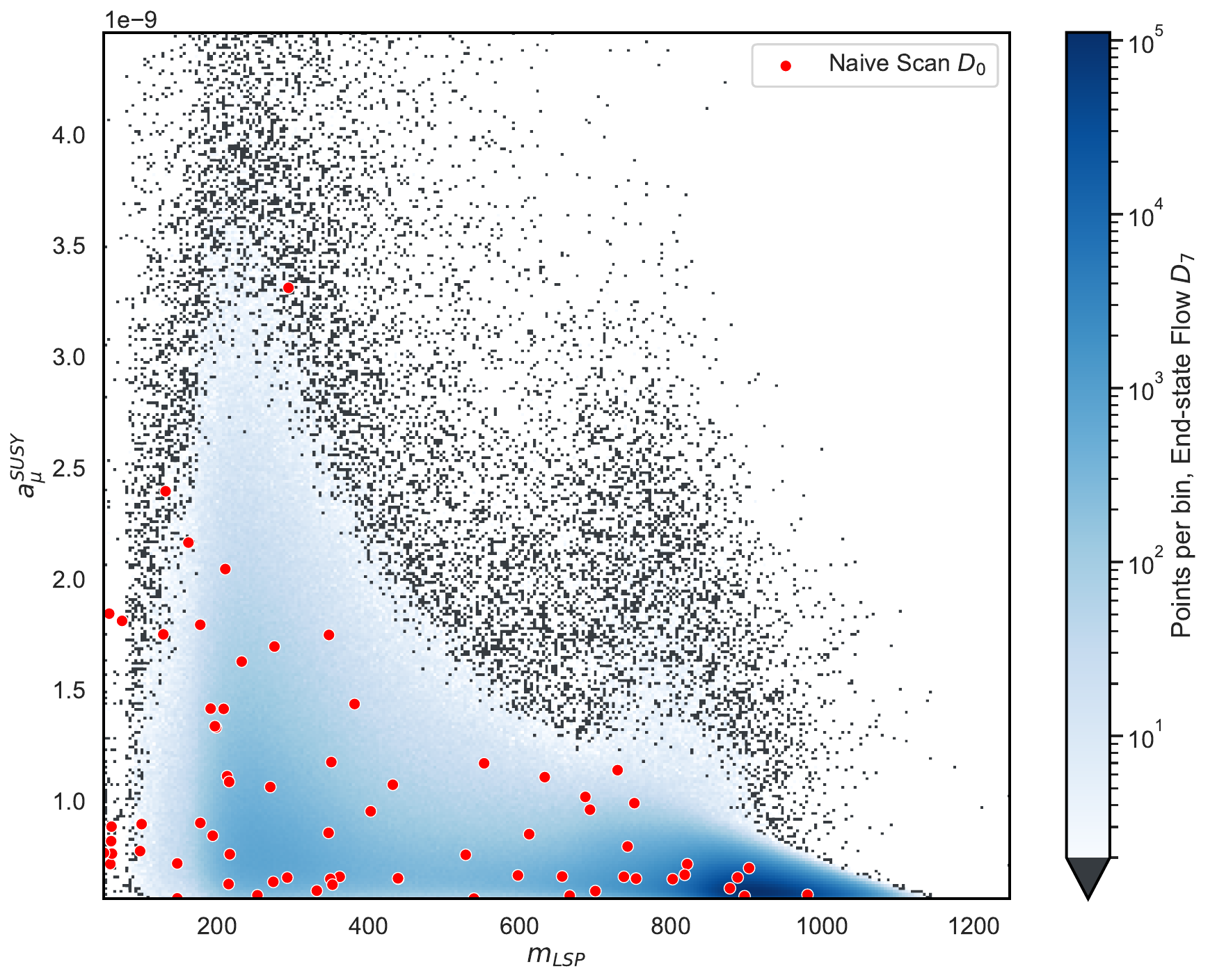 }
            \caption{}
            \label{fig:subR1_1}
        \end{subfigure} 
        & 
        \begin{subfigure}{0.46\textwidth}
            \centering
             
     \includegraphics[width=\textwidth]{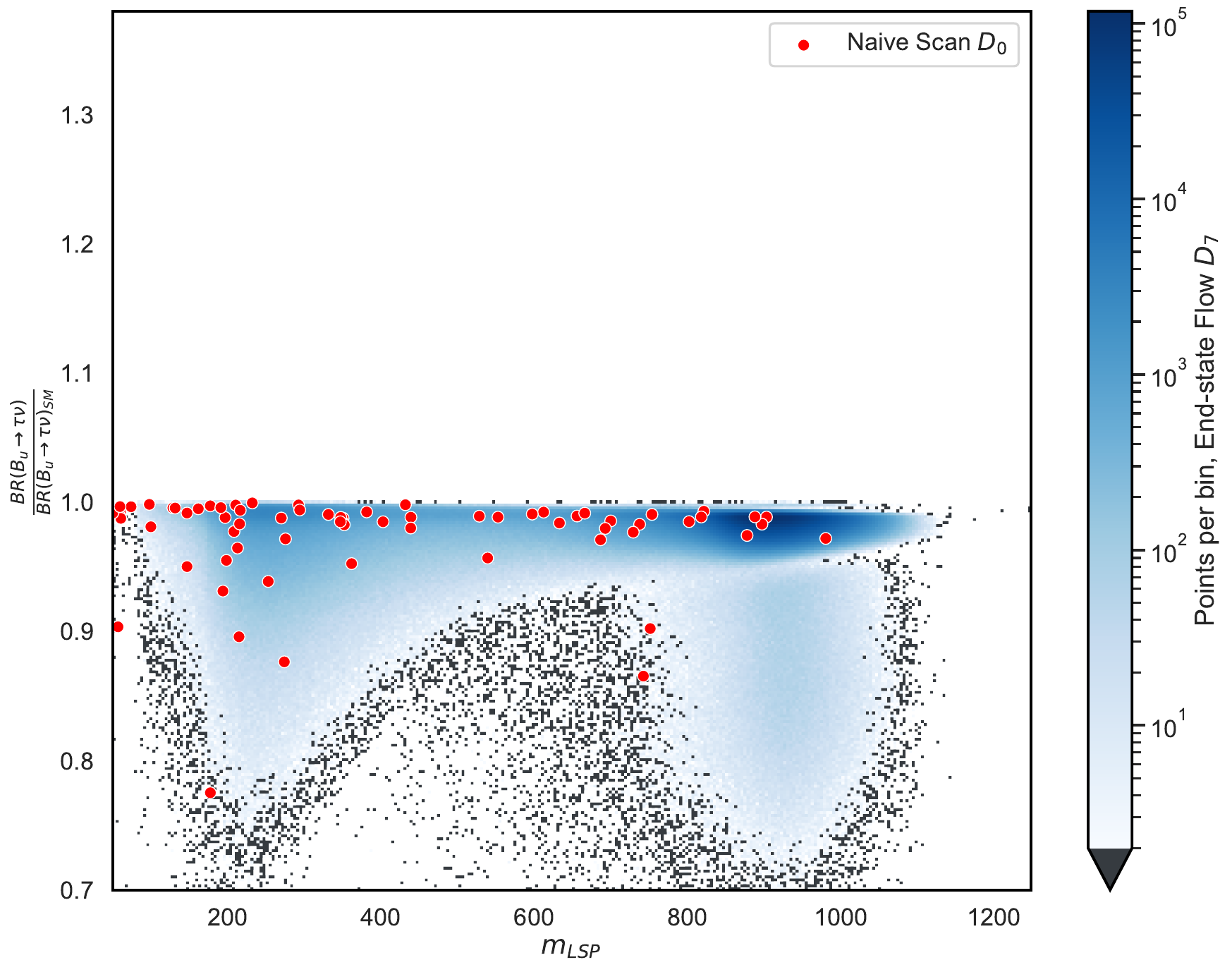}
            \caption{}
            \label{fig:subR1_2}
        \end{subfigure} \\ [0.4cm] 
        
        \begin{subfigure}{0.46\textwidth}
            \centering
            \includegraphics[width=\textwidth]{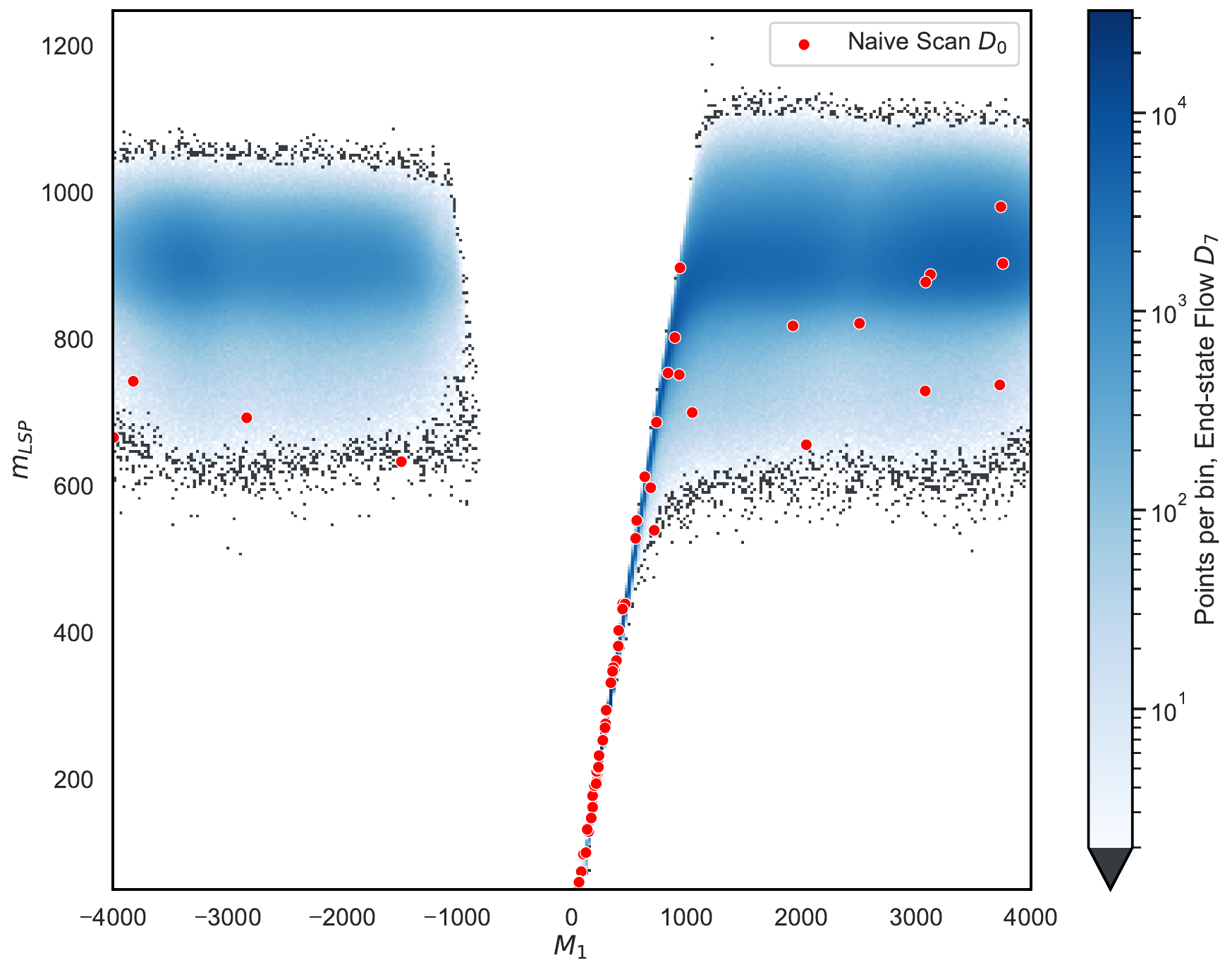}
            \caption{}
            \label{fig:subR1_3}
        \end{subfigure} 
        & 
        \begin{subfigure}{0.46\textwidth}
            \centering
             \includegraphics[width=\textwidth]{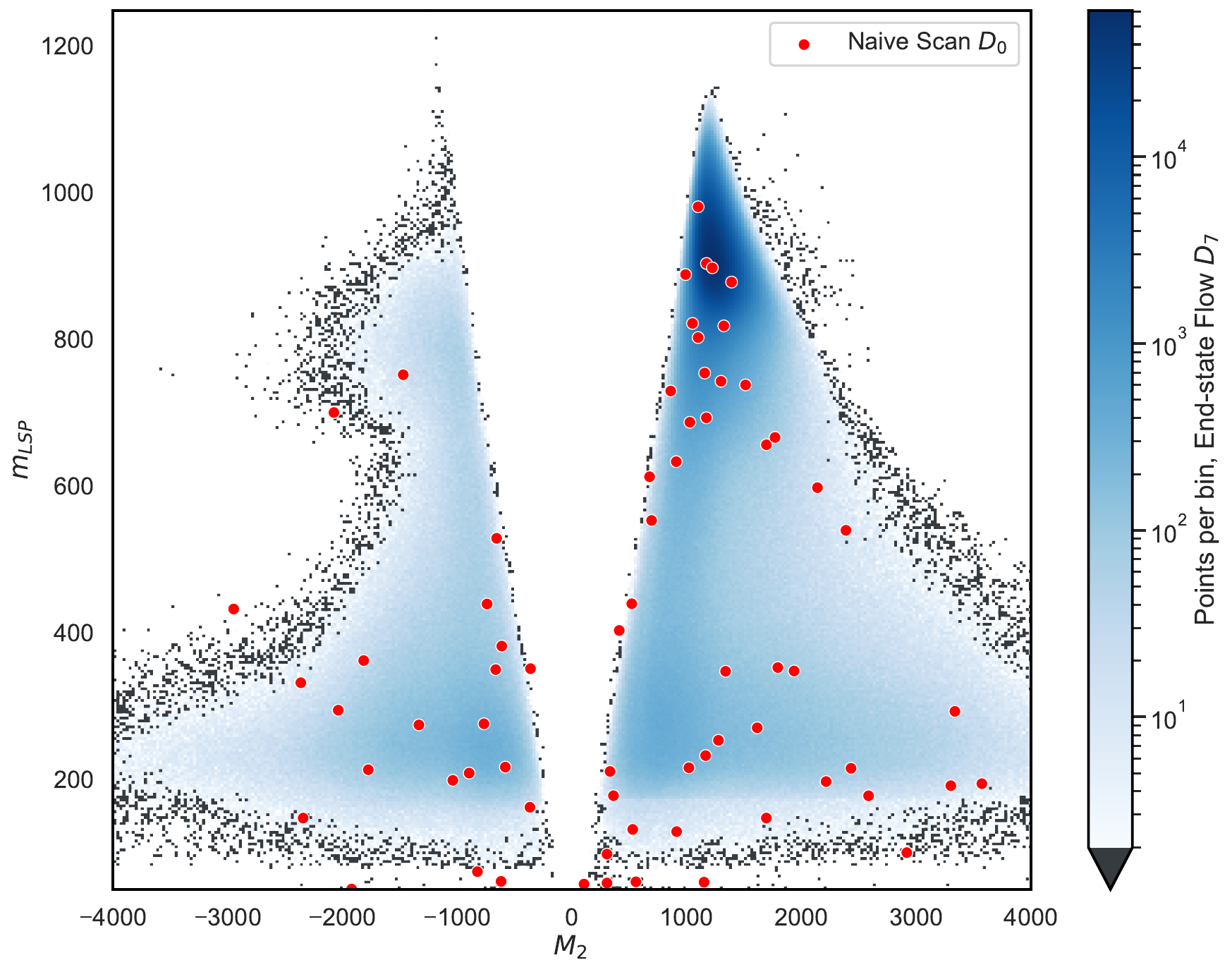}
            \caption{}
            \label{fig:subR1_4}
        \end{subfigure}
\\ [0.4cm] 
        
        \begin{subfigure}{0.46\textwidth}
            \centering
            \includegraphics[width=\textwidth]{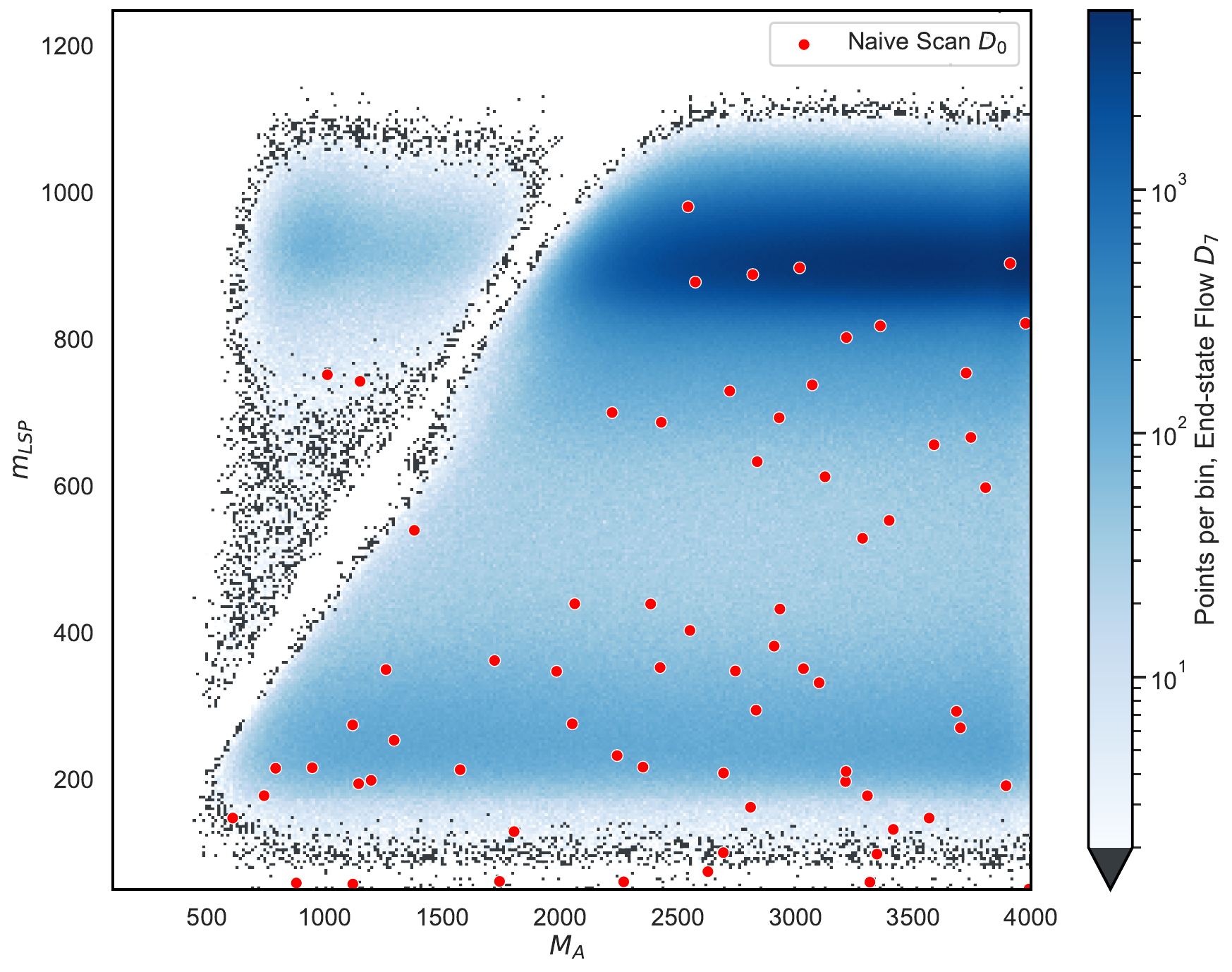}
            \caption{}
            \label{fig:subR1_5}
        \end{subfigure} 
        & 
        \begin{subfigure}{0.46\textwidth}
            \centering
             \includegraphics[width=\textwidth]{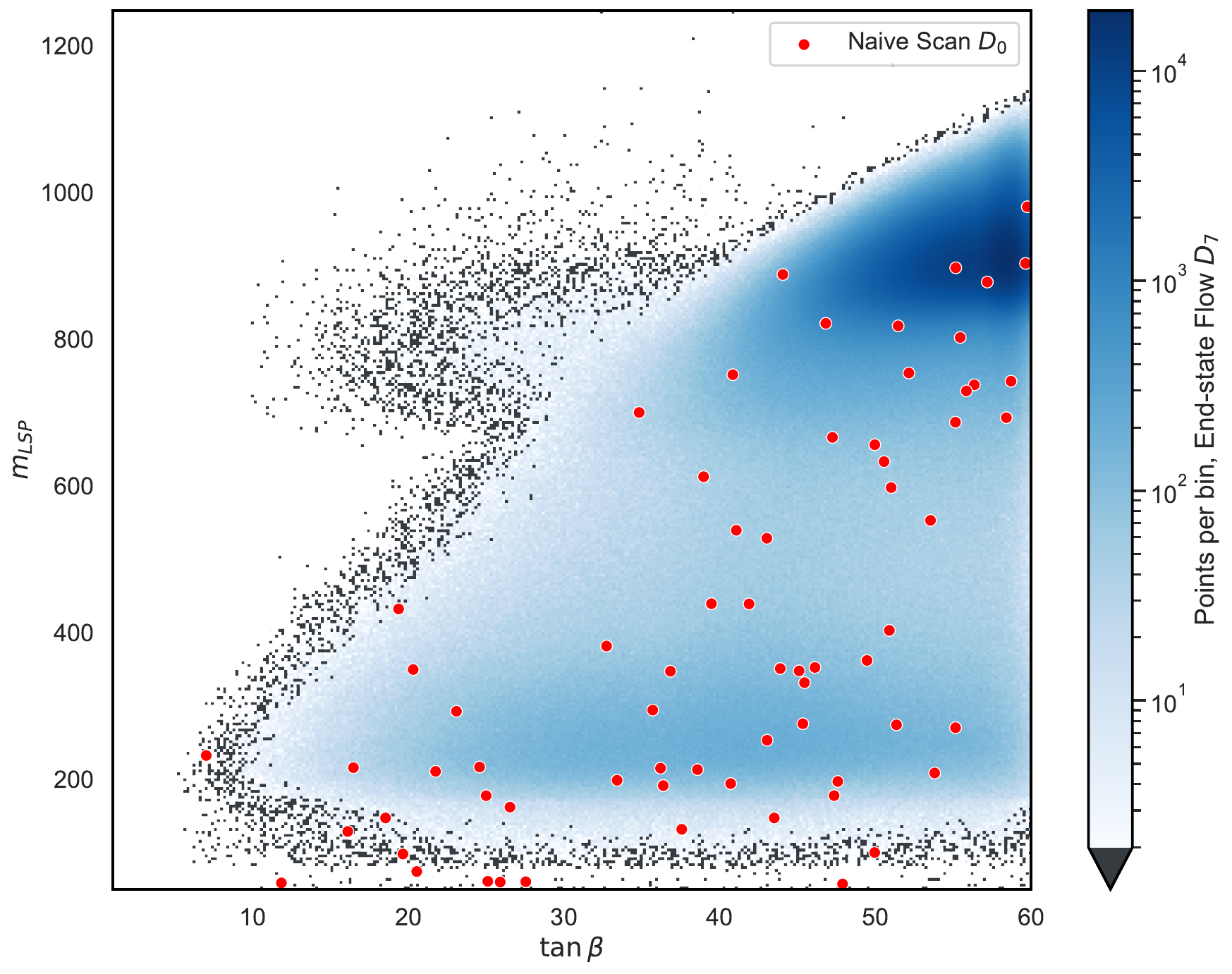}
            \caption{}
            \label{fig:subR1_6}
        \end{subfigure}
    \end{tabular}
    \caption{Selected 2D histograms comparing the 7-valid distributions $S^7_0$ from $D_0$ in red, and $S^7_7$ from $D_7$ in blue. Bins containing only a single theory point from $S^7_7$ are shown in charcoal for improved visibility in sparse regions and the axes for GUT-scale parameters are set to exclude points outside the initial scan boundaries. Note the islands/peninsulas found around 600 GeV $\lesssim  m_{LSP} \lesssim$ 1100 GeV which the naive scan largely missed, but which the flow was able to sample admirably. The parameters plotted are as follows: a.) $a^{SUSY}_\mu$  vs. $m_{LSP} $      b.) $\frac{BR(B_u \rightarrow \tau\nu)}{BR(B_u \rightarrow \tau\nu)_{SM}}$ vs. $m_{LSP} $ c.) $m_{LSP} $ vs.  $M_1$     d.)$m_{LSP} $ vs.  $M_2$  e.) $m_{LSP} $ vs. $M_A$   f.)$m_{LSP} $ vs. $\tan\beta$   }
     
    \label{fig:main_square_gridR}
\end{figure}

\begin{figure}[h]
    \centering
    \begin{tabular}{c}
        \begin{subfigure}{0.46\textwidth}
            \centering
            \includegraphics[width=\textwidth]{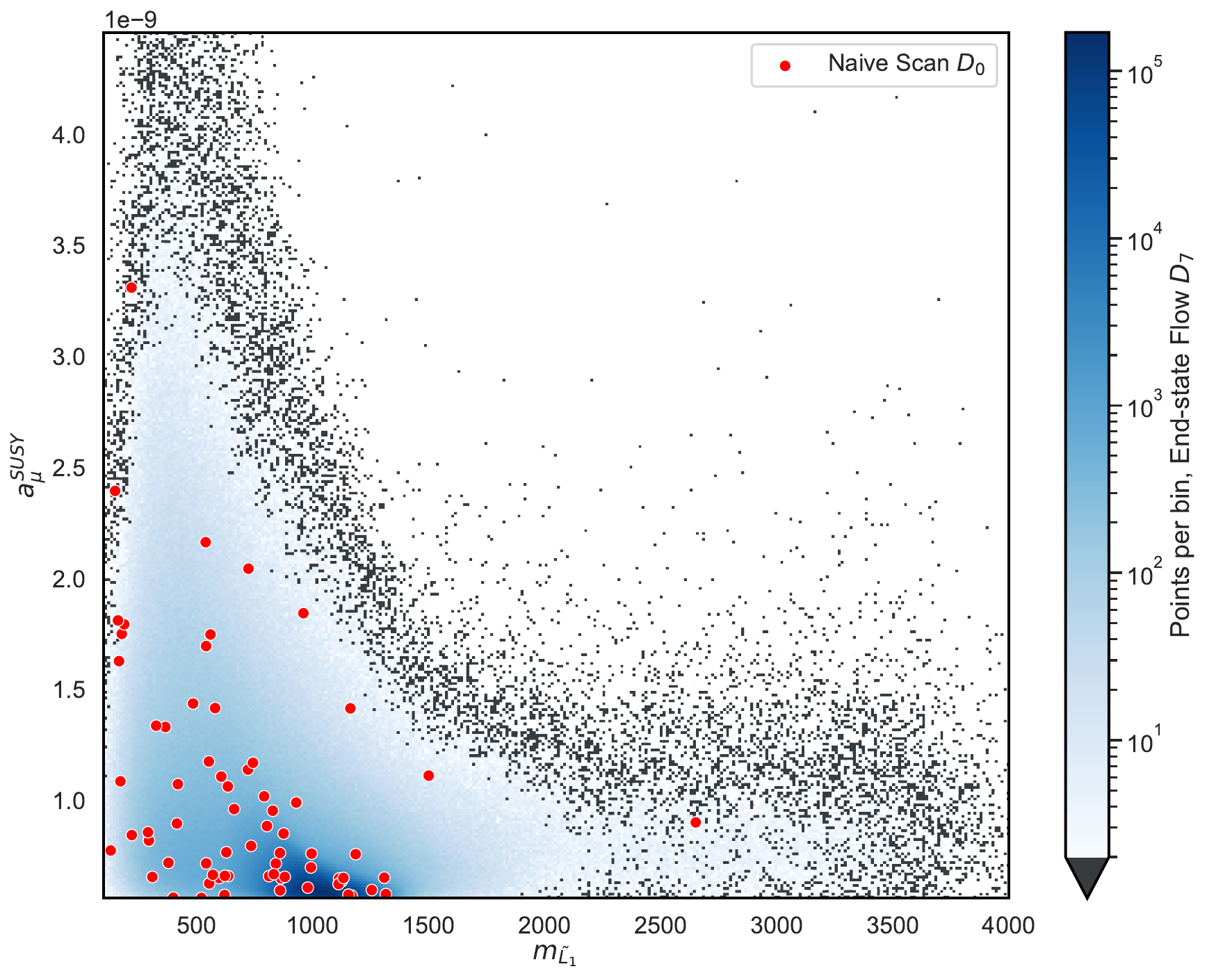 }
            \caption{}
            \label{fig:subR2_1}
        \end{subfigure} 
        \\ [0.4cm] 
        
        \begin{subfigure}{0.46\textwidth}
            \centering
            \includegraphics[width=\textwidth]{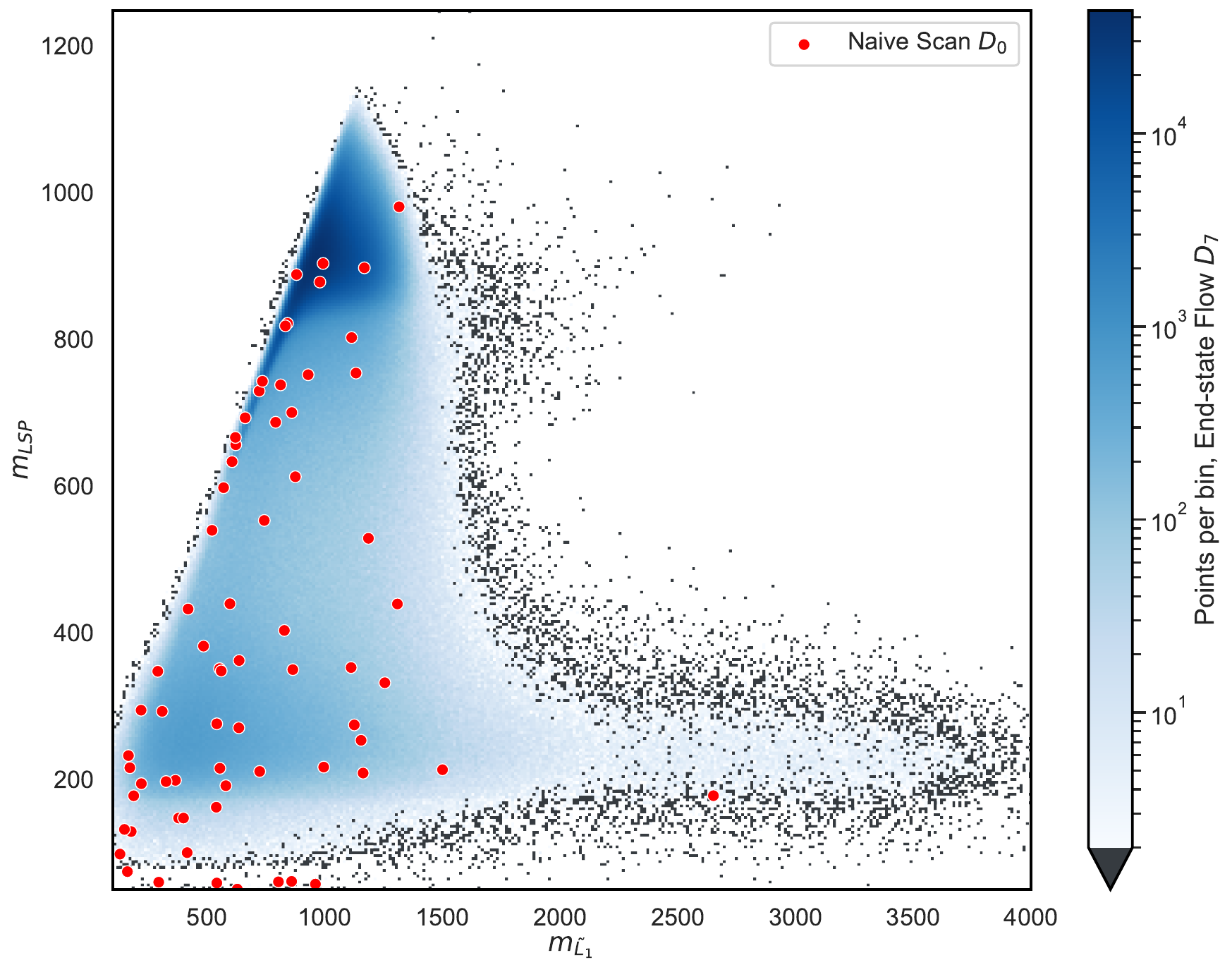}
            \caption{}
            \label{fig:subR2_2}
        \end{subfigure} 
        
\\ [0.4cm] 
        
        \begin{subfigure}{0.46\textwidth}
            \centering
            \includegraphics[width=\textwidth]{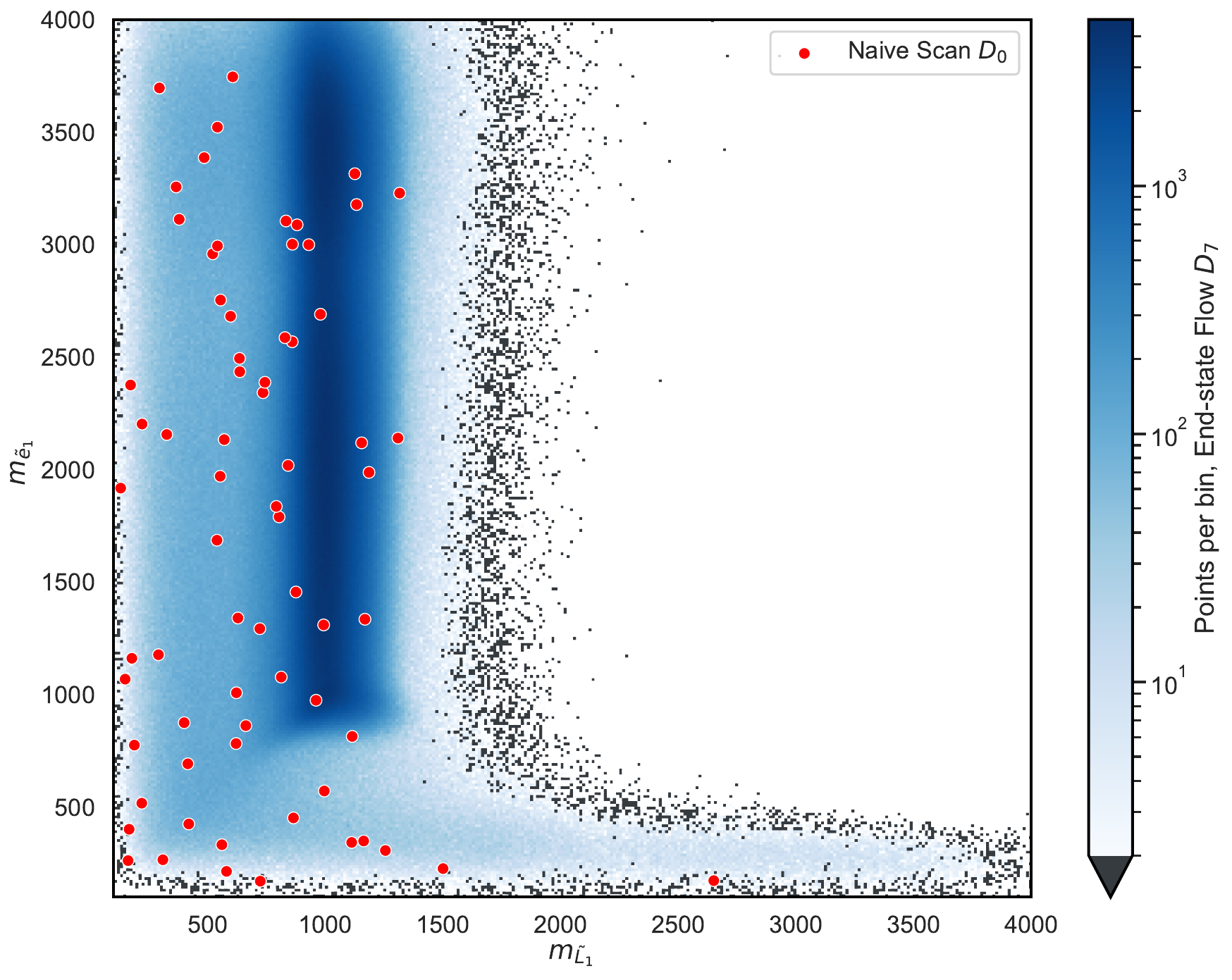}
            \caption{}
            \label{fig:subR2_3}
        \end{subfigure} 
        
    \end{tabular}
    \caption{Selected 2D histograms comparing the 7-valid distributions $S^7_0$ from $D_0$ in red, and $S^7_7$ from $D_7$ in blue. Bins containing only a single theory point from $S^7_7$ are shown in charcoal for improved visibility in sparse regions, and the axes for GUT-scale parameters are set to exclude points outside the initial scan boundaries. Note the islands/peninsulas found around $m_{\tilde{L}_1} \gtrsim$ 1500 GeV  which the naive scan largely missed, but which the flow was able to sample admirably. The parameters plotted are as follows: a.) $a^{SUSY}_\mu$   vs. $m_{\tilde{L}_1}$     b.)  $m_{LSP} $  vs. $m_{\tilde{L}_1}$    c.)$m_{\tilde{e}_1}$    vs. $m_{\tilde{L}_1}$   }
     
    \label{fig:main_square_gridR2}
\end{figure}

\begin{figure}[H]
\centering
\includegraphics[scale=0.5]{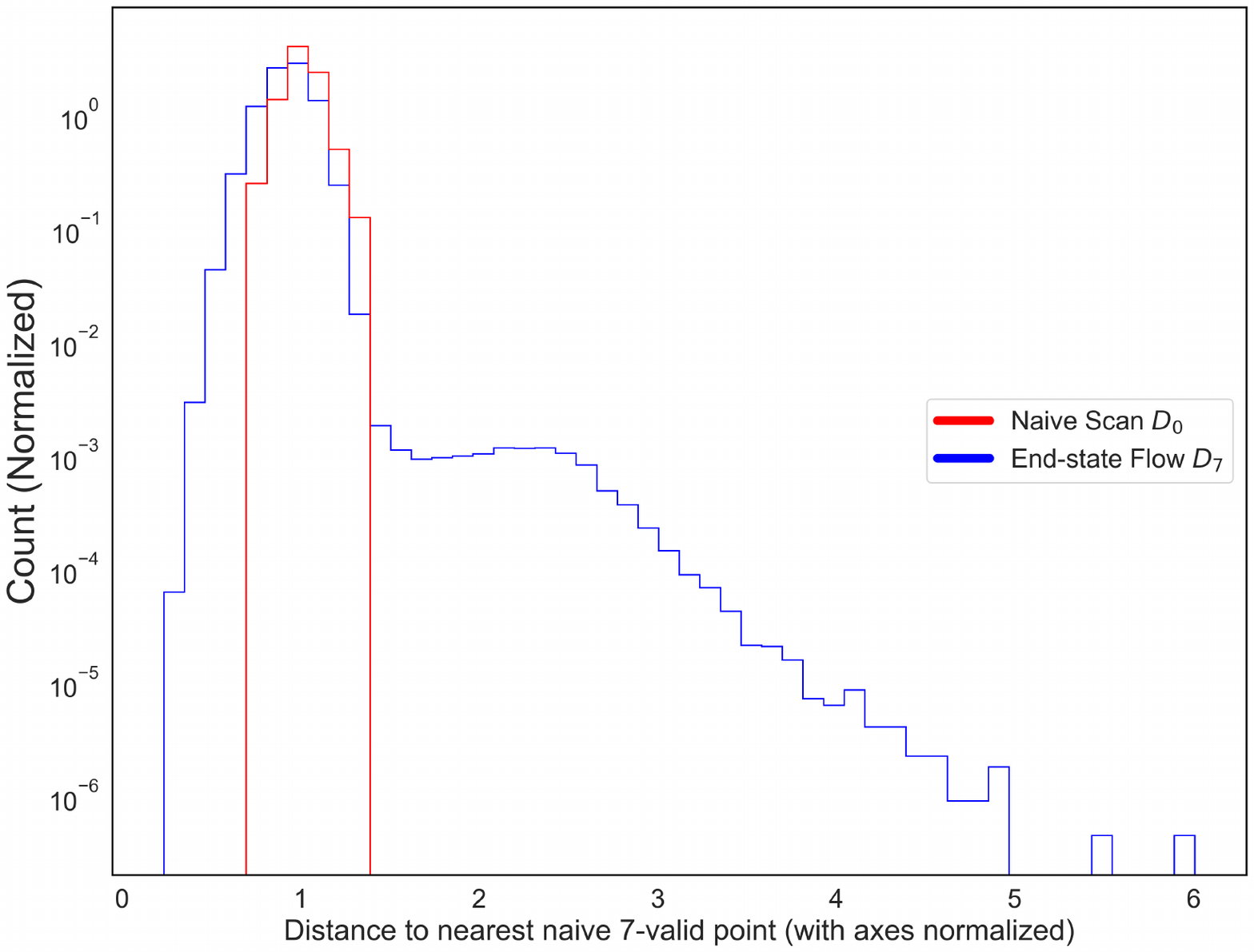}
\caption{The distribution of distances from each point in $S^7_0$ in red and $S^7_7$ in blue to the nearest non-identical neighboring point in $S^7_0$. Distances were calculated with axes normalized using the values in Table \ref{tab:pmssm}. The ranges of these distributions suggest our flow was able to discover new 7-valid points that the naive scan missed due to low resolution (i.e. distances $\lesssim$ 1.5) as well as those outside the range of the initial scan (See Appendix \ref{app:a_B1})} 
\label{fig:Dhist}
\end{figure}

 Looking at the 2D histograms in  \cref{fig:main_square_gridR,fig:main_square_gridR2},
    we see prominent islands/peninsulas in the ranges 600 GeV $\lesssim  m_{LSP} \lesssim$ 1100 GeV and $m_{\tilde{L}_1} \gtrsim$ 1500 GeV which the naive scan largely overlooked. Proceeding iteratively allowed us to 'dig deeper' into the space and sample areas the naive scan could not capture. We also quantify this in fig. \ref{fig:Dhist}, by calculating the distance from each flow-generated 7-valid point to the nearest naive 7-valid point. We plot this alongside the distance from each naive 7-valid point to the nearest non-identical naive 7-valid point,  as a baseline. 
    \par 
    Our 7-valid points also reproduce known physics structures, for instance: the Bino line \cite{Ellis_2008} is visible in Fig. \ref{fig:subR1_3}, the Higgsino line \cite{graham2026enhancingdirectdetectionhiggsino} in Fig. \ref{fig:sub3_5}, the A-funnel \cite{Freese_2016} in Fig. \ref{fig:subR1_5},
    and the asymptotic behavior of $\frac{BR(B_u \rightarrow \tau\nu)}{BR(B_u \rightarrow \tau\nu)_{SM}}$ at large $M_A$  due to charged-Higgs suppression \cite{Itoh_2005} in Fig. \ref{fig:sub3_4}.
    \par
    Also, across all legs of our search we find no 7-valid points in the regimes of $\mu$<-2600 GeV in the GUT-scale parameter space and $\frac{BR(B_u \rightarrow \tau\nu)}{BR(B_u \rightarrow \tau\nu)_{SM}}$>1.0 in weak-scale parameter space. The naive scan did probe these regions, with $\mathcal{O}(3.75M)$ and $\mathcal{O}(21.8k)$ \pmssm{} points respectively, but cumulatively our flows were able to generate an additional  $\mathcal{O}(5.52M)$ and $\mathcal{O}(129.3k)$ points in each of these regimes, none of which were 7-valid.
   Our results suggest the valid density in these regions can be constrained to a lower threshold than the naive scan would allow. 
   
   Additionally, our flows found points approaching these boundary regions which the naive scan missed: the minimum 7-valid value for $\mu$ in the naive scan was -1041.61 GeV, but our T7 set contains individual '7-valid' points with values as low as $\mu=-2530.06$ GeV. Similarly, the highest value for $\frac{BR(B_u \rightarrow \tau\nu)}{BR(B_u \rightarrow \tau\nu)_{SM}}$ amongst the naive 7-valids was 0.99946, but in T7 we found values as high as $\frac{BR(B_u \rightarrow \tau\nu)}{BR(B_u \rightarrow \tau\nu)_{SM}} =0.99991 $ Our improved search resolution allows us to make stronger inferences about the boundaries where portions of the space might be ruled out, where a brute force scan would struggle due to lack of data.
\par
  \subsection{Improvements in Efficiency} 
As expected, we see that after each stage of training there are significant improvements in the $E_i^{j=i}$ term (the efficiency of $D_i$ under $j=i$ simultaneous constraints) as seen in bold in table \ref{tab:efficiencies}. This confirms our flow is learning to generate the desired distributions accurately at each step. In addition to this, we observe varying, though usually incremental improvements in the $E_i^{j>i}$  efficiencies at each stage: for instance the $E_1^2$ efficiency outperforms the $E_0^2$  efficiency. We attribute these correlations in efficiency to the underlying structure of the space and the spatial overlap of the various $O_{ij}$ subsets. The efficiencies in the $E_i^{j<i}$ regime are much less straightforward. \par
    For $i \leq 3 $ we observe that these terms \textit{decrease} in efficiency at each step. Naively we posit that this represents the model focusing on the constraint at hand at the expense of previous learned constraints.
However, at $i=4$ we see this trend begin to reverse, such that the $E_i^{j<i}$ efficiencies are now improving after each training.
    Stranger still, this change does not happen uniformly across all efficiencies until $i=5$. While $E_4^1$ and $E_4^2$ are improvements over their $D_3$ counterparts, the efficiency for $E_4^3$ still decreases in comparison to $E_3^3$.
     A partial explanation may be that the iterative process allows the flows to transition from initial "exploration" at the boundaries of these overlapping subsets into later "exploitation" of the regimes it has found.
    For instance, perhaps the $j=3$ or $j=4$ constraint create particularly irregular or disjointed manifolds, but the subsets of those manifolds which are valid under the $j=5$ constraint become neater and easier to sample, either because of the geometry of the space or because our iterative method does not lose resolution as we 'zoom in'. 
\par


\clearpage     
\subsection{Comparability to other methods}
    Direct comparison to other state-of-the-art methods proves difficult:
    Differences in evaluation software, constraint quantity and window size, and even the number of free vs. fixed parameters make direct juxtaposition difficult \cite{baretz2023visualizationefficientgenerationconstrained}. \par Adding to this,
   most proportional methods focus on maximizing the efficiency of generated points across only one or two constraints, perhaps due to low resolution,
 while the "as-you-go" methods that can more robustly tackle many constraints at once tend to emphasize lowering efficiency primarily through minimizing the number of software evaluations  instead of maximizing a percent yield. \par
\begin{figure}[H]
\centering
\includegraphics[scale=0.5]{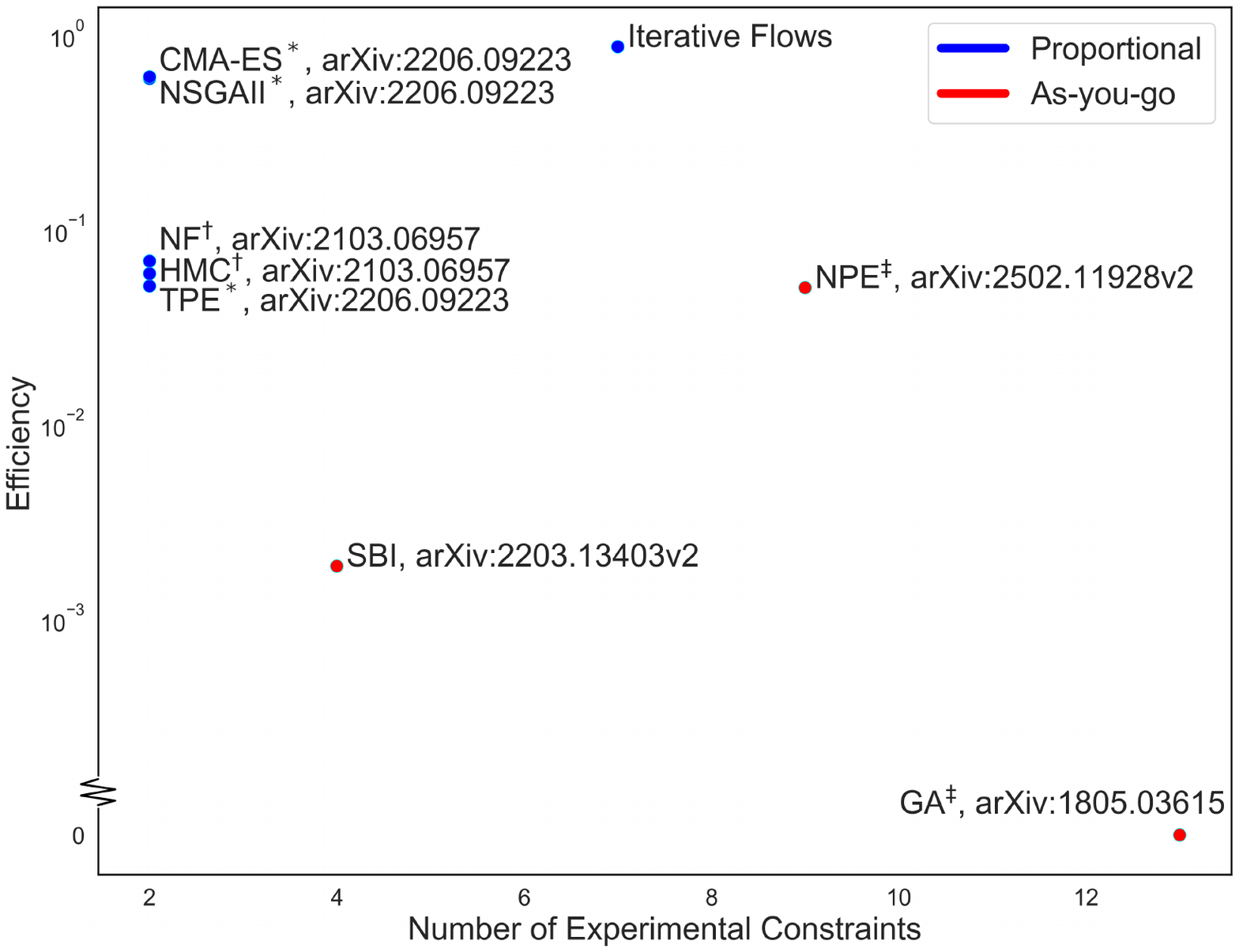}
\caption{A scatterplot of recent SOTA \pmssm{} search methods showing efficiency vs. number of experimental constraints. The studies cited are as follows: CMA-ES \cite{Souza}, NSGAII \cite{Souza}, TPE \cite{Souza}, HMC \cite{Hollingsworth:2021sii}, Normalizing Flows \cite{Hollingsworth:2021sii}, SBI  \cite{Morrison:2022}, NPE (amortized SBI) \cite{chatterjee2025exploringbsmparameterspace} and Genetic Algorithms \cite{https://doi.org/10.48550/arxiv.1805.03615} are plotted against our results (listed here as "Iterative Flows"). Many of the proportional search papers listed here also conducted single-constraint trials (typically using the Higgs Mass constraint) which achieved higher efficiencies than their respective two-constraint runs. These single-constraint runs are omitted here for legibility. Please note the following caveats and stipulations: \\ $^*$ Efficiency values for \cite{Souza} are taken from [\textit{Phys.\ Rev.\ D} 107, 035004 (2023)], which differ from the values specified in the arxiv preprint. \\ \textdagger{}   Efficiency values for \cite{Hollingsworth:2021sii} are taken from [\textit{Eur.\ Phys.\ J.\ C} 81, 1138 (2021)] which differ from the values specified in the arxiv preprint. The evaluation software used in \cite{Hollingsworth:2021sii} has known computational differences which may have led to artificially lowered efficiencies, as noted in Footnote 10 of \cite{Souza}. \\ \ddag{}  The convention used in \cite{https://doi.org/10.48550/arxiv.1805.03615} contains 'aggregated composite' constraints such as HiggsSignals \cite{Bechtle_2014}  which combines multiple signals into a single experimental constraint with a single $\chi^2$ contribution. We count each such composite as one individual constraint, and as such, when observables which appear within that composite block are instead studied individually, as in  
\cite{chatterjee2025exploringbsmparameterspace}, we group and count those as one individual constraint as well. This discrepancy in how individual constraints are denoted is illustrative of the broader difficulties in comparing results across multiple \pmssm{} search studies. We also note that \cite{https://doi.org/10.48550/arxiv.1805.03615} contains two separate trials with nearly identical constraints, with the exception that $\delta a_\mu^{SUSY}$ in trial 1 is replaced with the GCE constraint \cite{Cerde_o_2015} in trial 2 (in both cases, no theory points which meet all 13 constraints were found).  } 
\label{fig:Cplot}
\end{figure}

 Nevertheless, in Figure \ref{fig:Cplot}
 we plot a broad strokes comparison of efficiency vs. number of experimental constraints, across a number of recent search methodologies in the \pmssm{}. While this does not account for the individual difficulty of each experimental constraint, it is notable perhaps that of the proportional studies, we found no other methods capable of generating theory points which are valid for $>2$ constraints simultaneously, and that for the 'as-you-go' methods the highest efficiency yield was only 0.05, more than an order of magnitude lower than our $E_7^7$ efficiency of 0.86360. \par
 We also note here that efficiency is not a legitimate measure of the breadth or thoroughness of a search\footnote{In the most extreme cases, such as mode collapse \cite{9934291}, the repeated generation of the same individual valid point regardless of input data would give a misleading efficiency of 100\%. One possible solution is to only consider the number of unique generated points, but this causes complications in the subjective determination of what is 'sufficiently unique,' and does not address the underlying issue of quantifying how accurately a given search captures the true valid distribution within the space.}. Most \pmssm{} searches do not include any direct measure which quantifies this 'proportionality fidelity,' and those which do \cite{Souza} present their measurements separately for individual theory parameter, as opposed to using a single 'global' metric, which makes cross-study comparisons a challenge.  While we have suggested in the past \cite{baretz2023visualizationefficientgenerationconstrained} that Sliced Wasserstein distance \cite{Kolouri:2018,Howard:2021pos,7974883} could serve as a metric in this regard, even this would not address the issue we pose in footnote \ref{fn:prop}: that discovering new or unexpected regions which are unrepresented in the initial naive scan would result in a worse score with such a metric.
 \par  
   The dearth of methods which can do high-efficiency proportional point generation across multiple constraints further underlines the necessity of iterative approaches which can bridge this gap in order to generate points that are valid across many constraints with high efficiency, and do so while providing more exhaustive coverage of the space than the 'as-you-go' methodologies.

\section{Conclusion} 
We trained a series of normalizing flows iteratively on 19D \pmssm{} distributions of experimental constraints, using the output from each to constitute the training data of the next, resulting in an end-state flow which can probe a total of 7 experimental constraints at once, without significant loss of resolution.  Our results demonstrated a significant $\mathcal{O}(10^5)$ improvement over naive efficiencies as well as an improvement in resolution over non-iterative methods such as brute-force scans.

\par However one possible drawback of this iterative framework is that if additional observables are desired which were not included in the original MicrOMEGAS evaluation script, significant re-evaluations would be required to calculate the desired observable for all prior datasets. 
 
Another potential drawback is the potential under-sampling of sparse but viable regions:
Because sparse regions of the valid manifold are harder to sample than dense ones, the flow has fewer points to train on in the areas where the constraints are already the most challenging.
   When iterating, this bias has the potential to compound, causing the model to over-sample dense regions which are easier to learn at the expense of more isolated and potentially interesting ones. However, even in this worst case scenario, the model will still capture some aspect of the proportionality more reliably than 'as-you-go' methods, which do not explore the entire search space and tend to hone in on the first viable region they find.   
\par
   
  More work remains in probing the depths of the \pmssm, most notably with regard to potentially challenging constraints such as the Galactic center gamma ray excess constraint (GCE) from Fermi-LAT ~\cite{https://doi.org/10.48550/arxiv.1805.03615,Cerde_o_2015}. Flushing out the isolated, novel, and unexplored regions that hide in high dimensional parameter spaces, and doing so \textit{exhaustively}, will require methodologies that can dig deep across multiple difficult constraints without loss of breadth or data resolution. 
   We posit, optimistically, that iterative methodologies have a role to play in the future of this work, both in searching for promising 'islands' and ruling out portions of parameter space, in increasingly higher-dimensional HEP applications. Such discoveries have the potential to motivate new LHC analyses for supersymmetric signatures.
   In the words of Blues Traveler's John Popper: "as we seek so shall we find". When high-dimensionality makes brute-force scans intractable, we will find novel theory-space enclaves only by seeking them out.

\acknowledgments
This work was supported by the DOE, High Energy Physics Research and Technology Division under grant DE-SC0023966. Training was conducted in part using the Greenplanet cluster (NSF Grant No. CHE- 0840513) and for evaluations utilized the infrastructure for high-performance and high-throughput computing, research data storage and analysis, and scientific software tool integration built, operated, and updated by the Research Cyberinfrastructure Center (RCIC) at the University of California, Irvine (UCI). The RCIC provides cluster-based systems, application software, and scalable storage to directly support the UCI research community. https://rcic.uci.edu. Special thanks to Jake Rudolph and Kevin Greif for their feedback and perspective.
 
\appendix
\section{Hyperparameters}

\begin{table}[H]
\centering
\caption{ Table of Hyperparameters}
\label{table:hyperparams1}
\begin{tabular}{c | c } 
 \hline \hline
 Num. Transforms & 4\\ 
 Batch Sz. & $\begin{cases} 
      25000, & |T_i| > 25000 \\
      250 & |T_i| \leq 25000 
   \end{cases}
$
 \\ 
 Num. Epochs & 600  \\ 
\textit{B} & 3\\
 NN Hidden Features & 100\\  
\hline \hline
\end{tabular}
\end{table}
\section{Supplementary plots}
\subsection{Valid points beyond initial boundaries}
\label{app:a_B1} 
While the boundaries specified in table \ref{tab:pmssm} define the intended scope of our search, our methodology also produced a lesser number of 7-valid points which fall outside those bounds. Because these points are generated as an artifact of our iterative search procedures, they do not convey information about the relative proportionality of the valid subspace in these regions. Nevertheless we include them here.
\begin{figure}[H]
\centering
\includegraphics[scale=0.53]{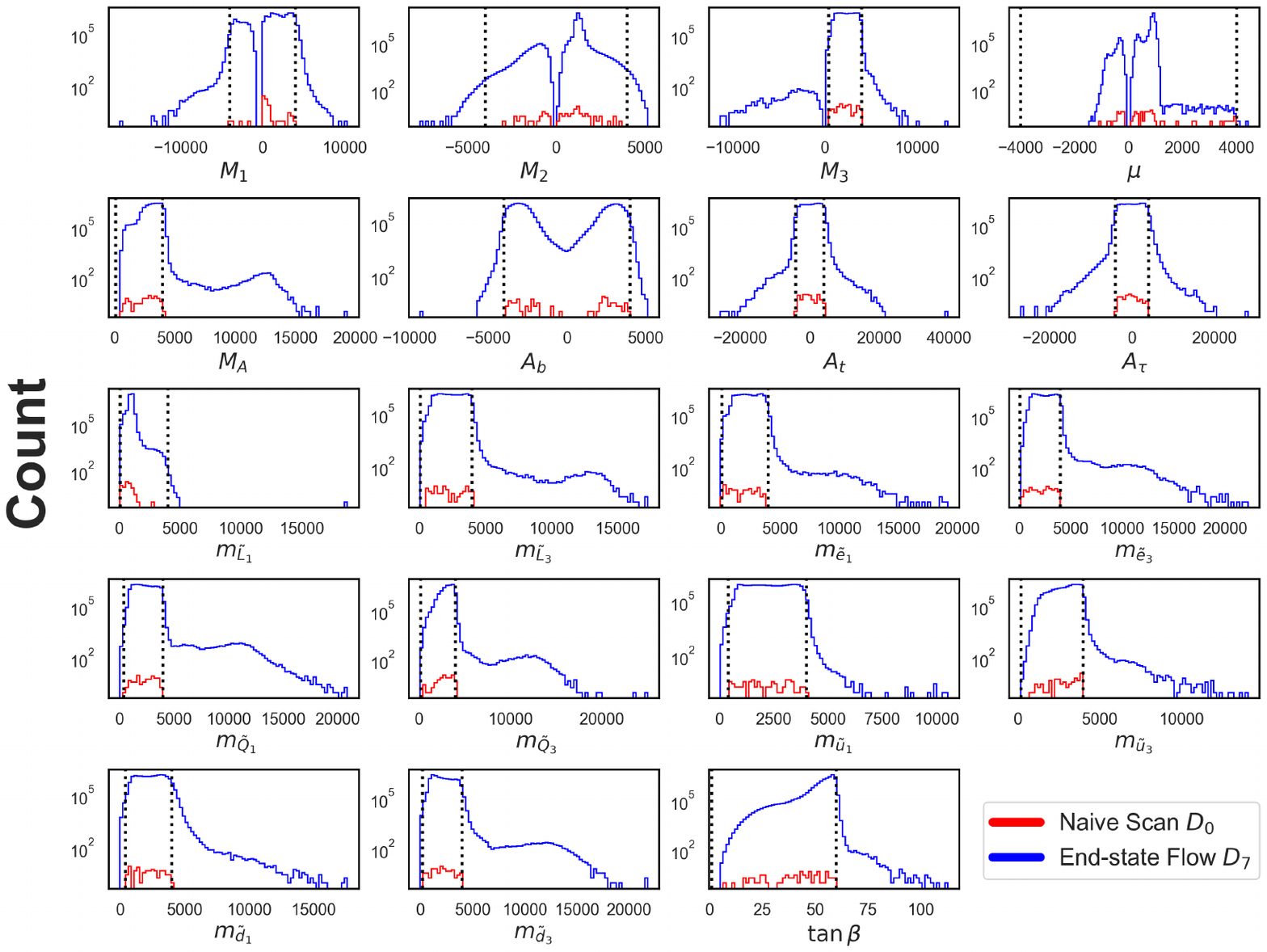}
\caption{The same two distributions from figure \ref{fig:ghist}, $S^7_0$ from $D_0$ in red, and $S^7_7$ from $D_7$ in blue, are shown here, but with the axes expanded to include  the 7-valid points found beyond the initial scan's boundaries, which  are represented via dashed lines.}
\label{fig:ghistD}
\end{figure}

\subsection{Additional 2D Histograms }
\label{app:a_B2} 
In this work we focus primarily on displaying our results via 1D histograms. While it would be prohibitive to include all possible unique 2D Histograms of the same results, we recognize that some common choices may be useful for comparison to future studies, or show interesting proportionalities of the 7-valid manifold, and include them here.
\begin{figure}[H]
    \centering
    \begin{tabular}{cc}
        \begin{subfigure}{0.46\textwidth}
            \centering
            \includegraphics[width=\textwidth]{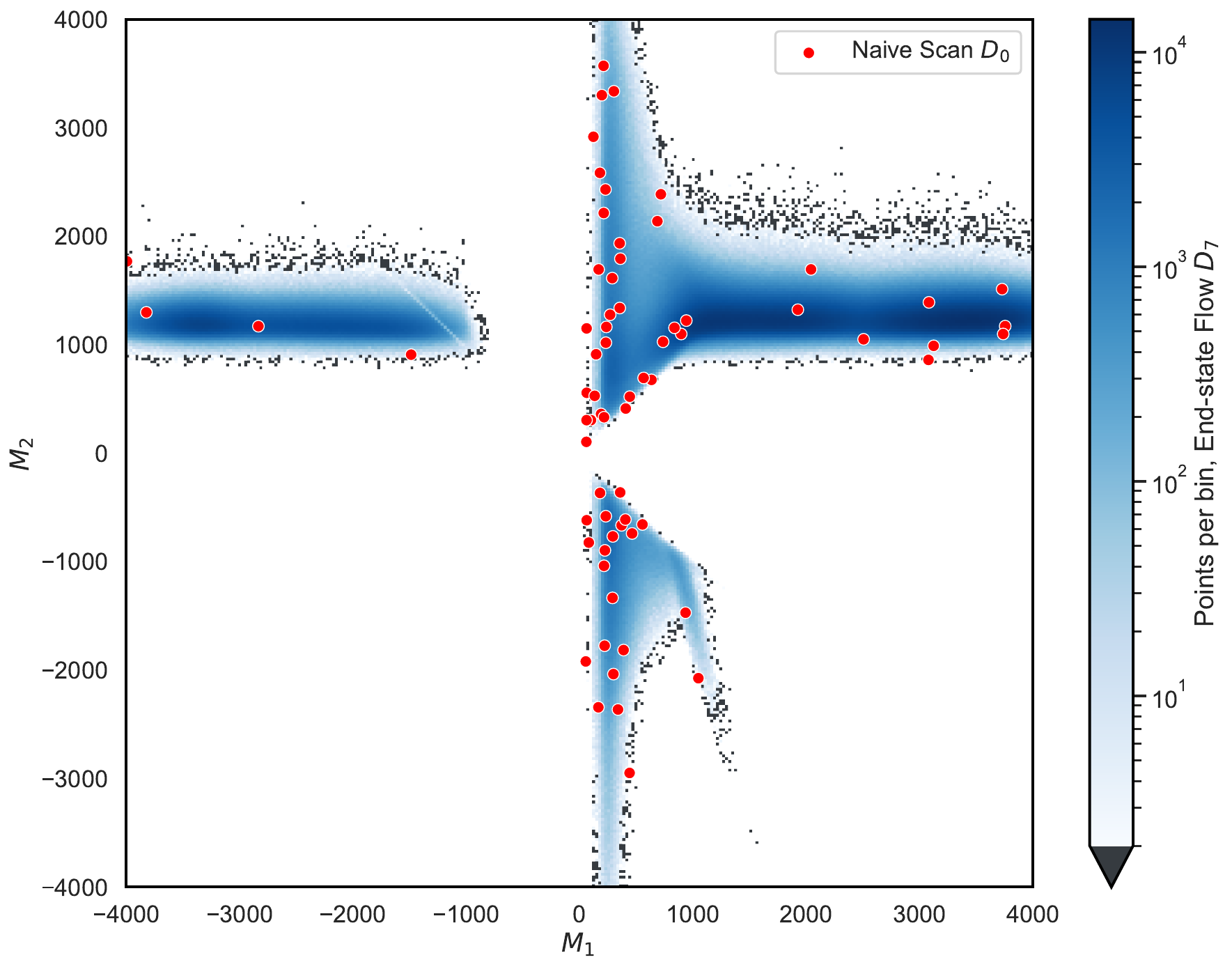}
            \caption{}
            \label{fig:sub1_1}
        \end{subfigure} 
        & 
        \begin{subfigure}{0.46\textwidth}
            \centering
             
     \includegraphics[width=\textwidth]{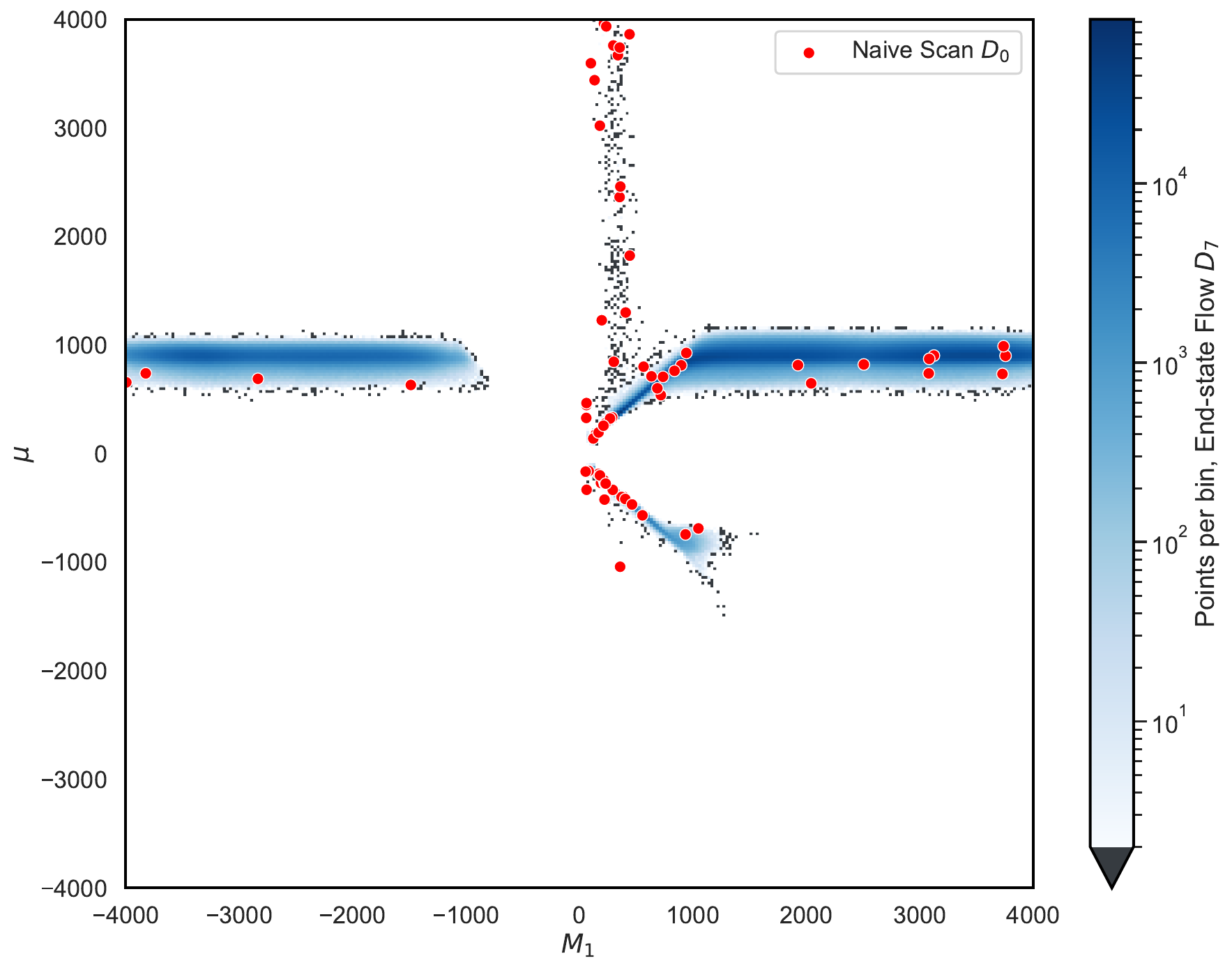}
            \caption{}
            \label{fig:sub1_2}
        \end{subfigure} \\ [0.4cm] 
        
        \begin{subfigure}{0.46\textwidth}
            \centering
            \includegraphics[width=\textwidth]{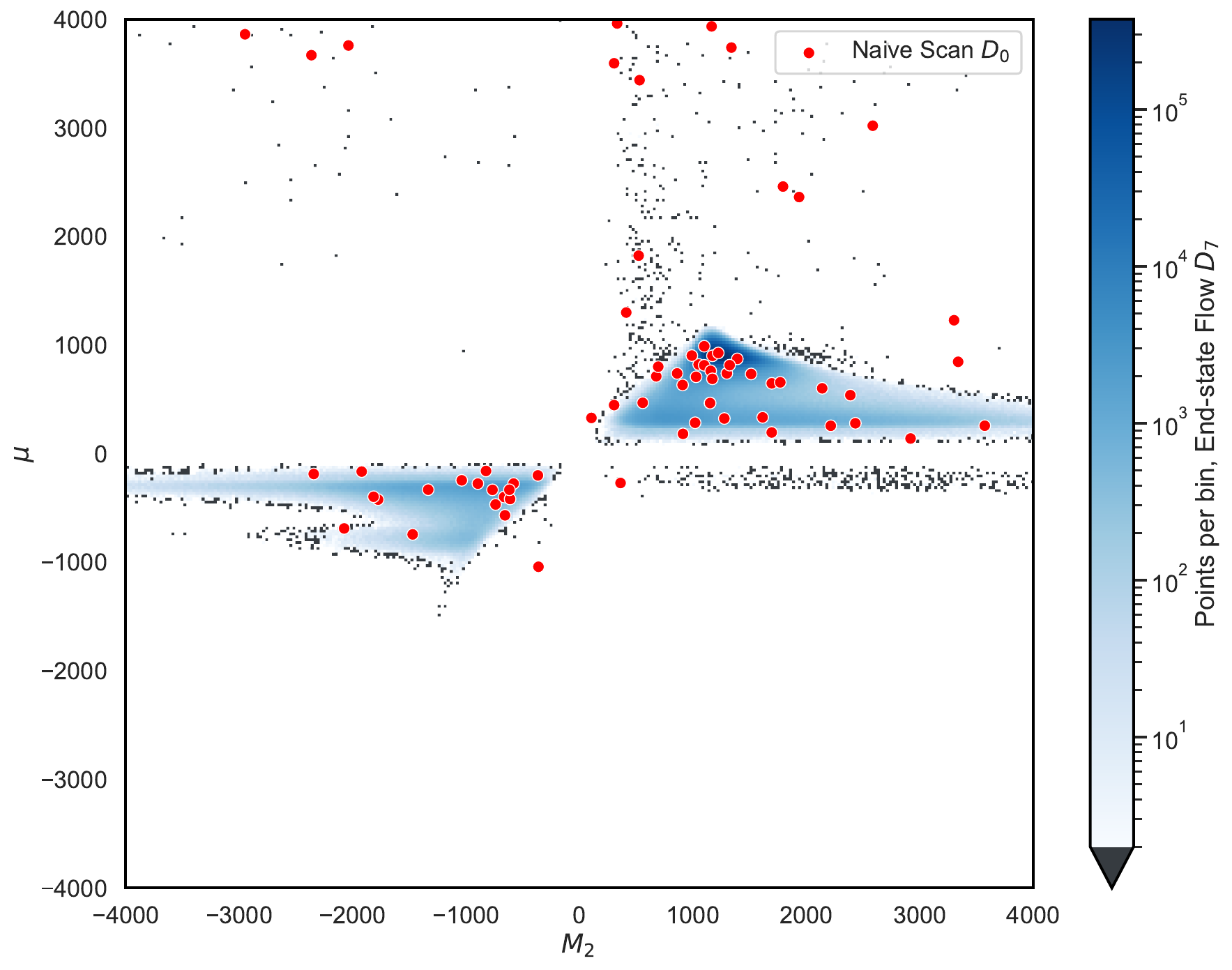}
            \caption{}
            \label{fig:sub1_3}
        \end{subfigure} 
        & 
        \begin{subfigure}{0.46\textwidth}
            \centering
             \includegraphics[width=\textwidth]{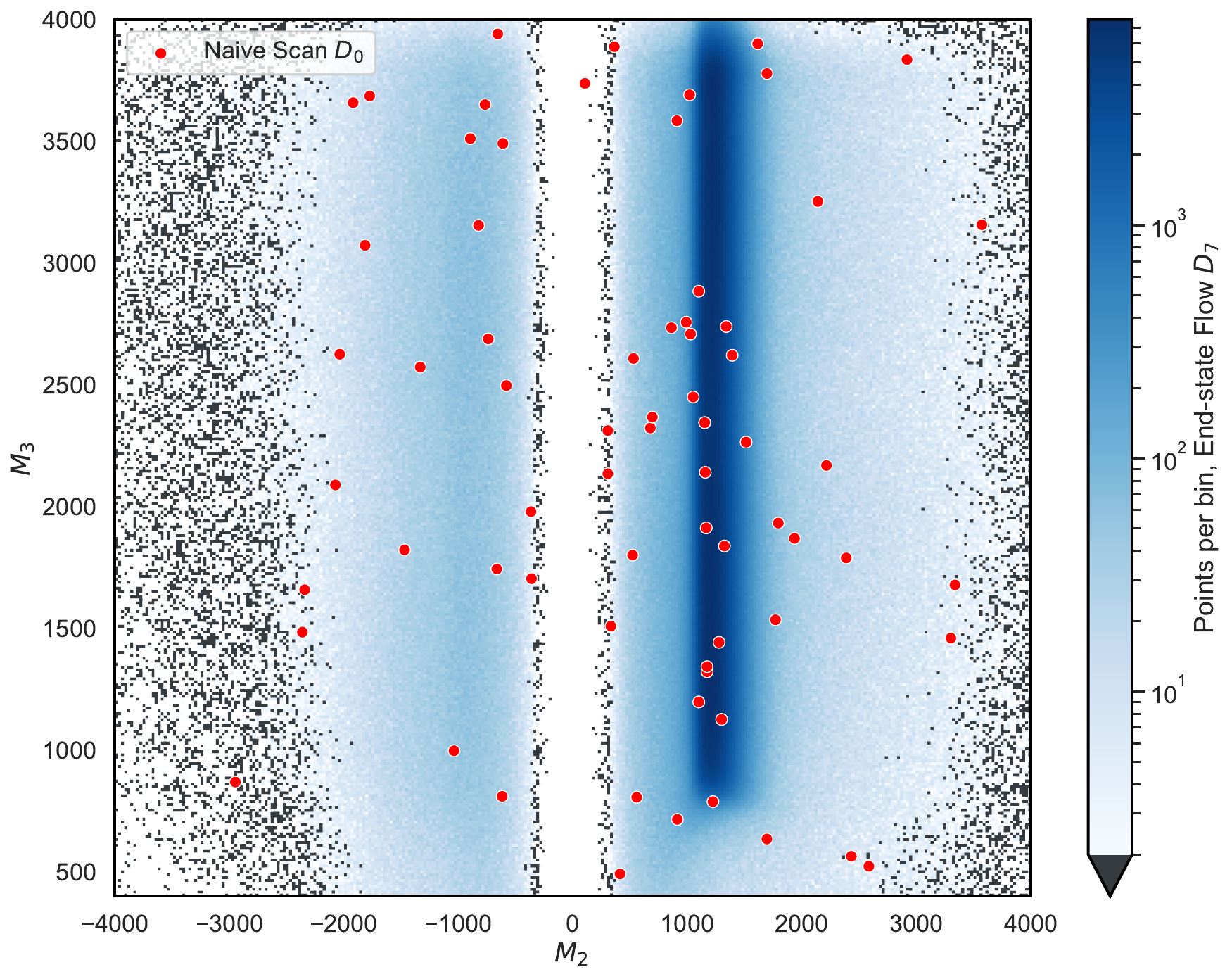}
            \caption{}
            \label{fig:sub1_4}
        \end{subfigure}
\\ [0.4cm] 
        
        \begin{subfigure}{0.46\textwidth}
            \centering
            \includegraphics[width=\textwidth]{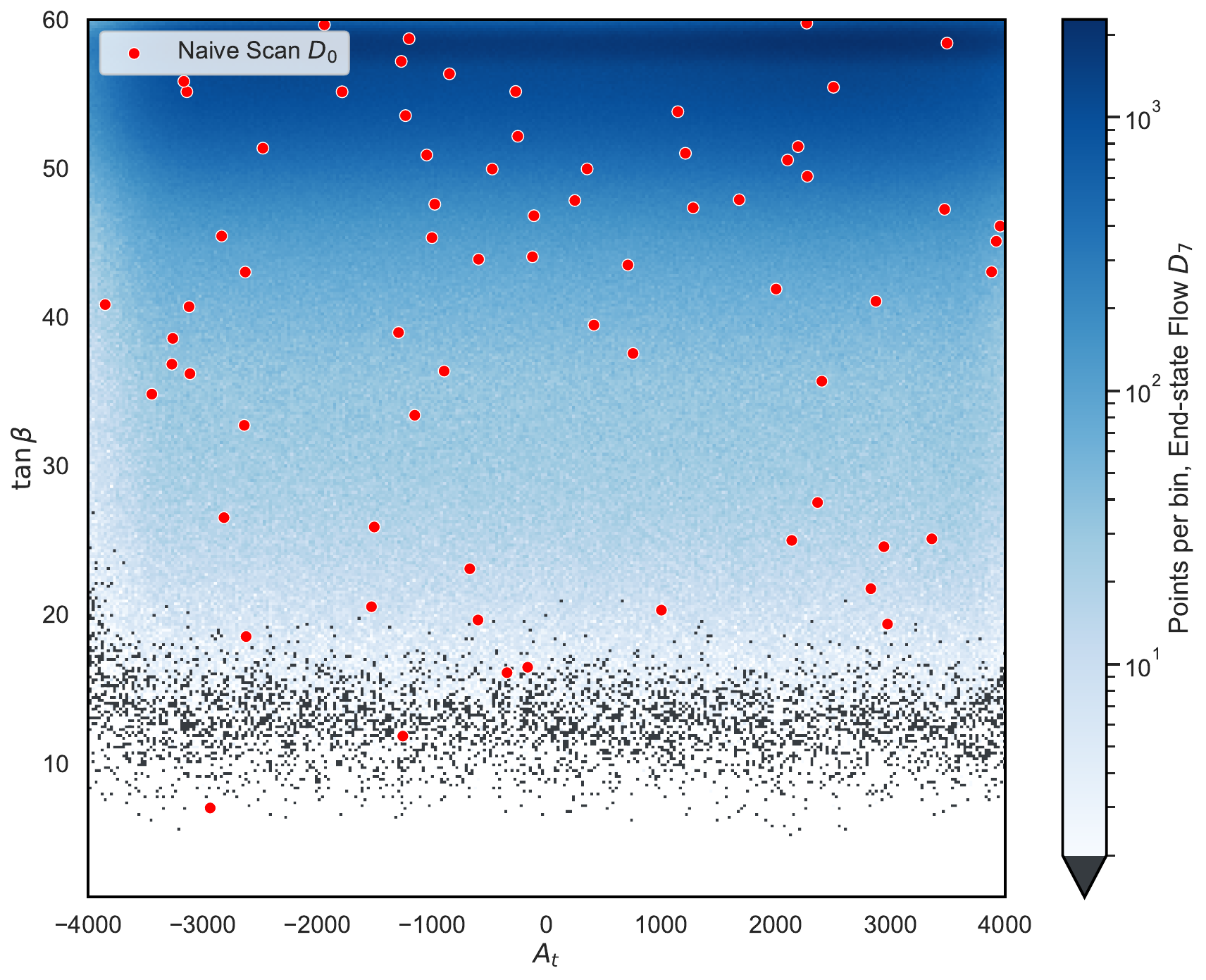}
            \caption{}
            \label{fig:sub1_5}
        \end{subfigure} 
        & 
        \begin{subfigure}{0.46\textwidth}
            \centering
             \includegraphics[width=\textwidth]{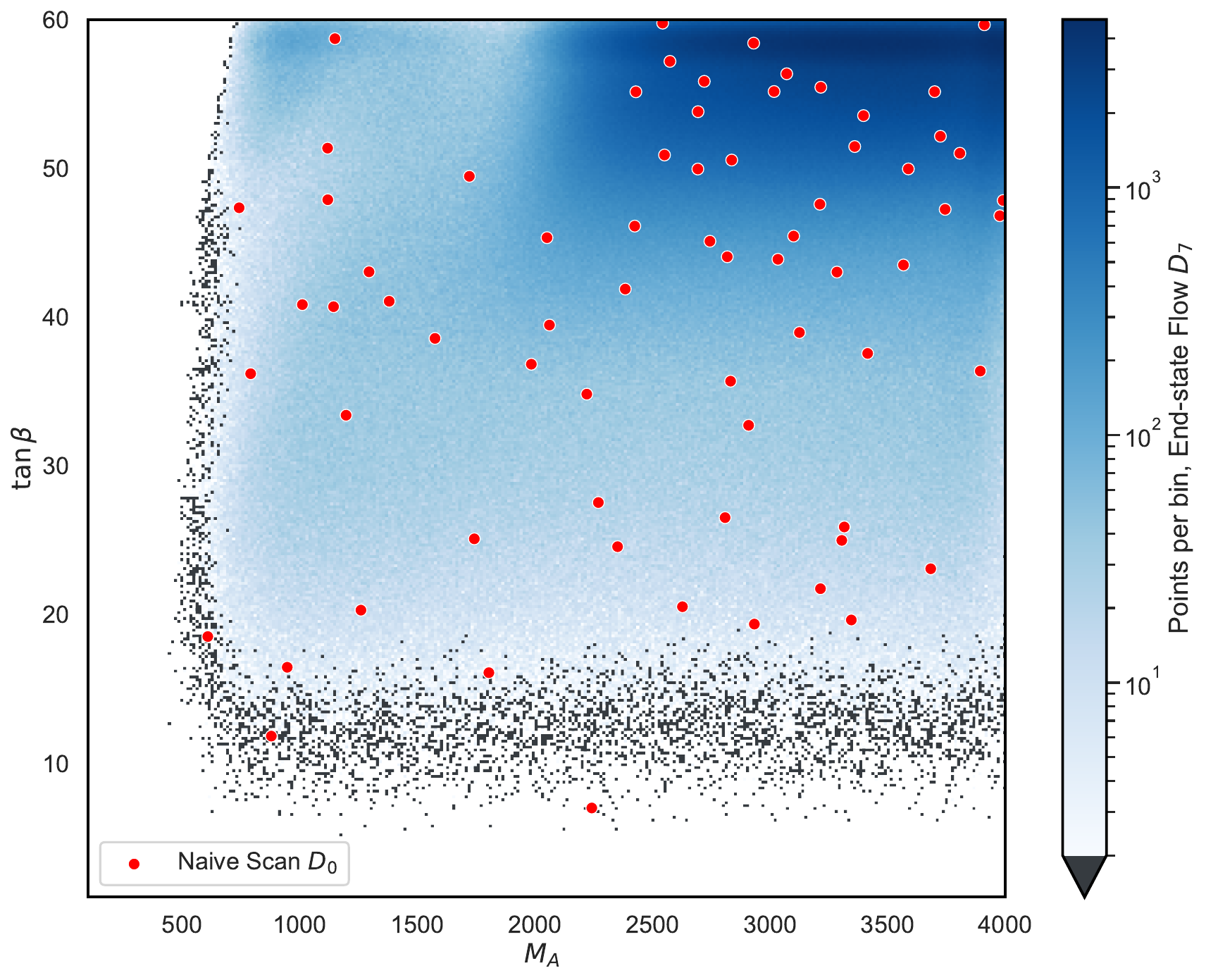}
            \caption{}
            \label{fig:sub1_6}
        \end{subfigure}
    \end{tabular}
    \caption{Selected 2D histograms comparing the 7-valid distributions $S^7_0$ from $D_0$ in red, and $S^7_7$ from $D_7$ in blue. Bins containing only a single theory point from $S^7_7$ are shown in charcoal for improved visibility in sparse regions and the axes are set to exclude points outside the initial scan boundaries. The parameters plotted are as follows: a.) $M_2$  vs. $M_1$   b.) $\mu$ vs. $M_1$  c.) $\mu$ vs. $M_2$ d.) $M_3$ vs. $M_2$  e.) $\tan\beta$  vs. $A_t$   f.) $\tan\beta$  vs. $M_A$}
     
    \label{fig:main_square_grid}
\end{figure}

\begin{figure}[H]
    \centering
    \begin{tabular}{cc}
        \begin{subfigure}{0.46\textwidth}
            \centering
            \includegraphics[width=\textwidth]{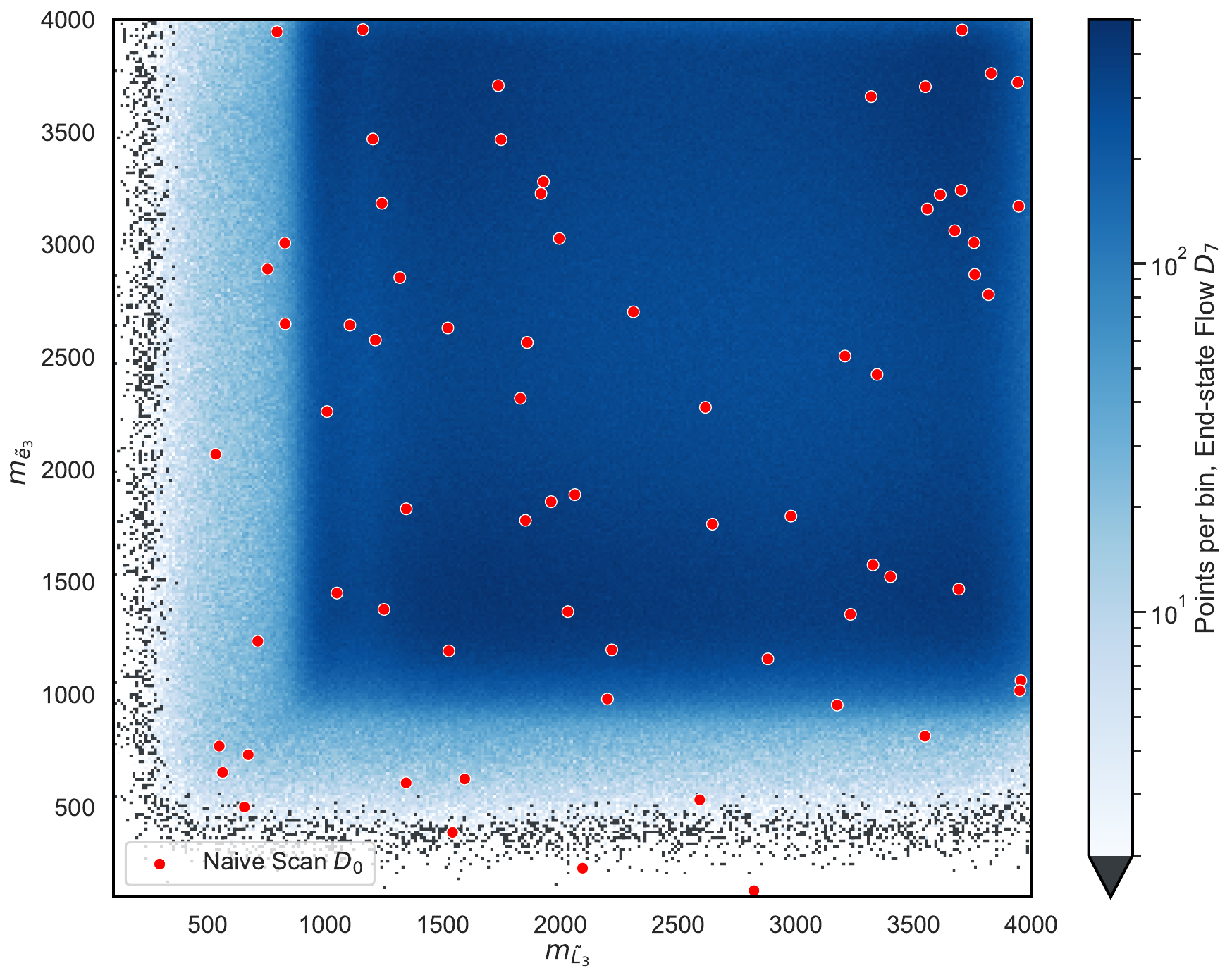}
            \caption{}
            \label{fig:sub2_1}
        \end{subfigure} 
        & 
        \begin{subfigure}{0.46\textwidth}
            \centering
            \includegraphics[width=\textwidth]{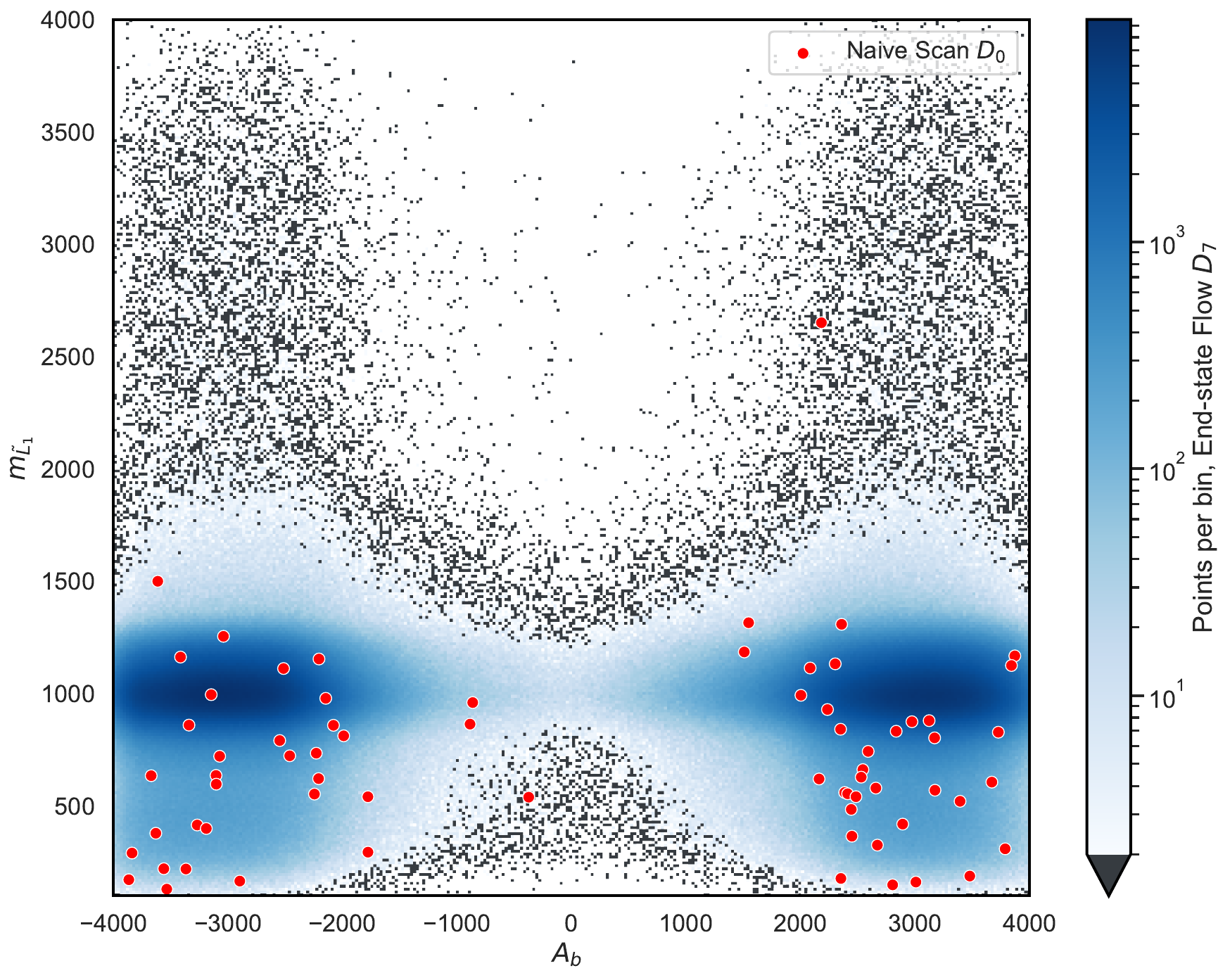}
            \caption{}
            \label{fig:sub2_2}
        \end{subfigure} \\ [0.4cm] 
        
        \begin{subfigure}{0.46\textwidth}
            \centering
            \includegraphics[width=\textwidth]{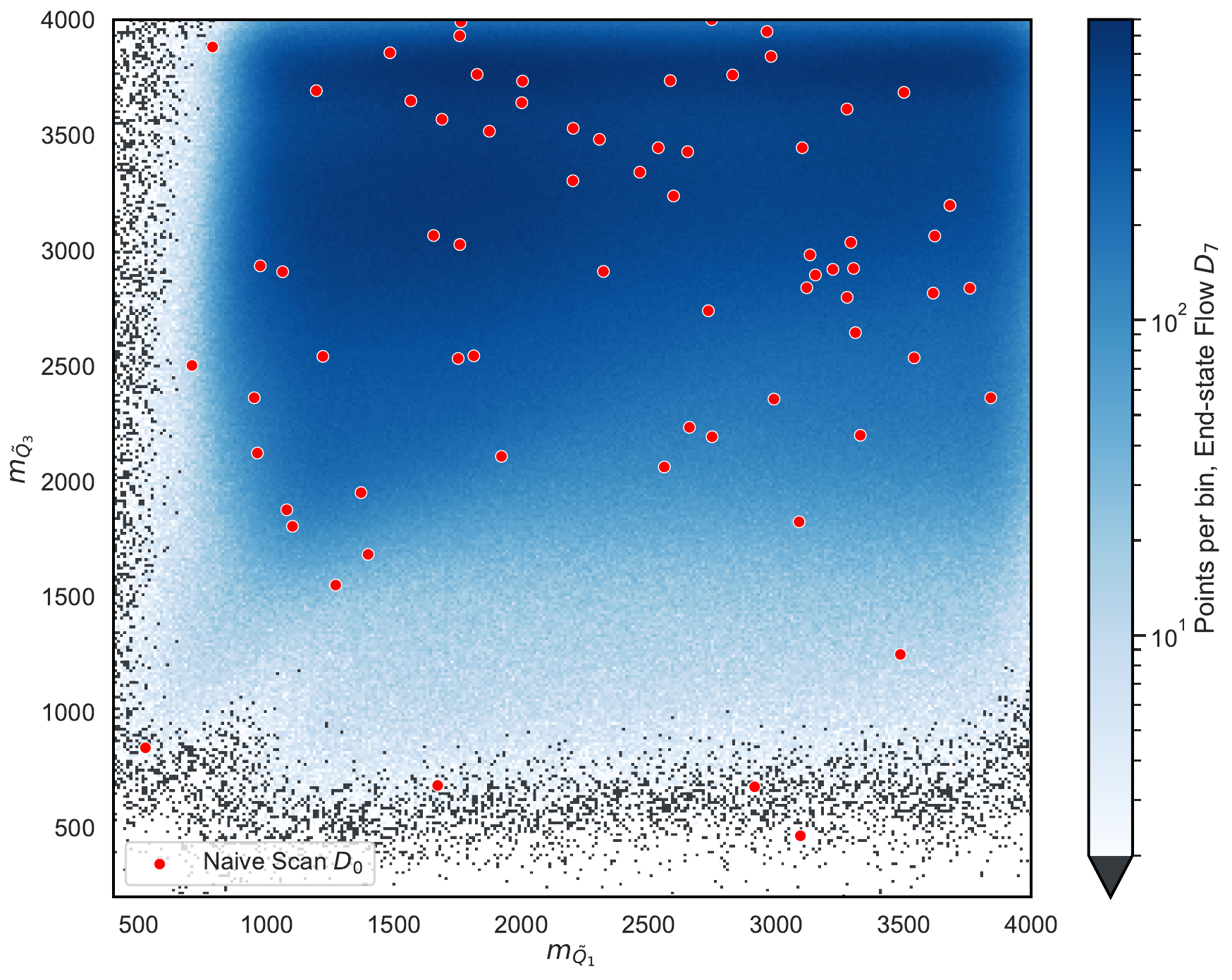}
            \caption{}
            \label{fig:sub2_3}
        \end{subfigure} 
        & 
        \begin{subfigure}{0.46\textwidth}
            \centering
             \includegraphics[width=\textwidth]{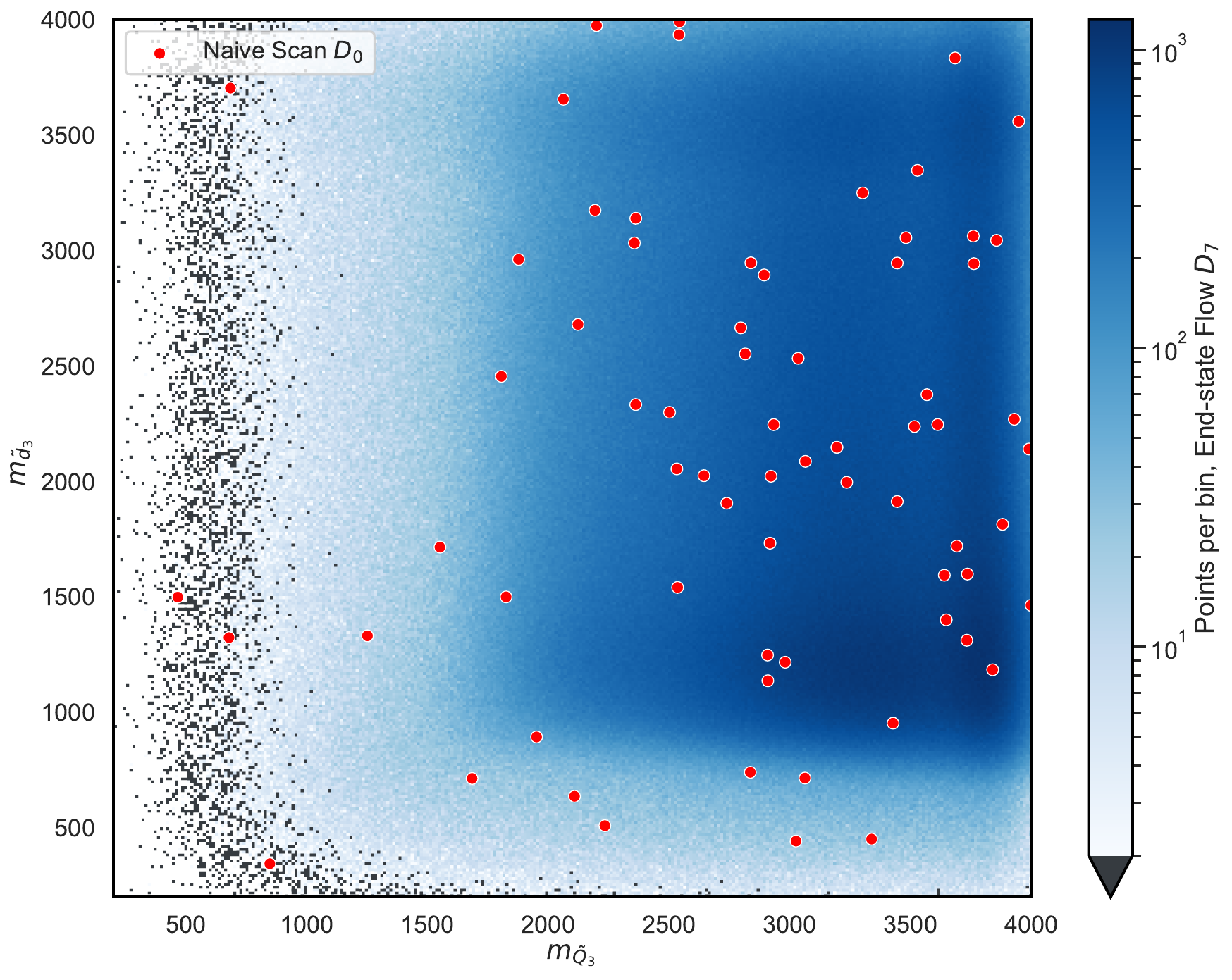}
            \caption{}
            \label{fig:sub2_4}
        \end{subfigure}
\\ [0.4cm] 
        
        \begin{subfigure}{0.46\textwidth}
            \centering
            \includegraphics[width=\textwidth]{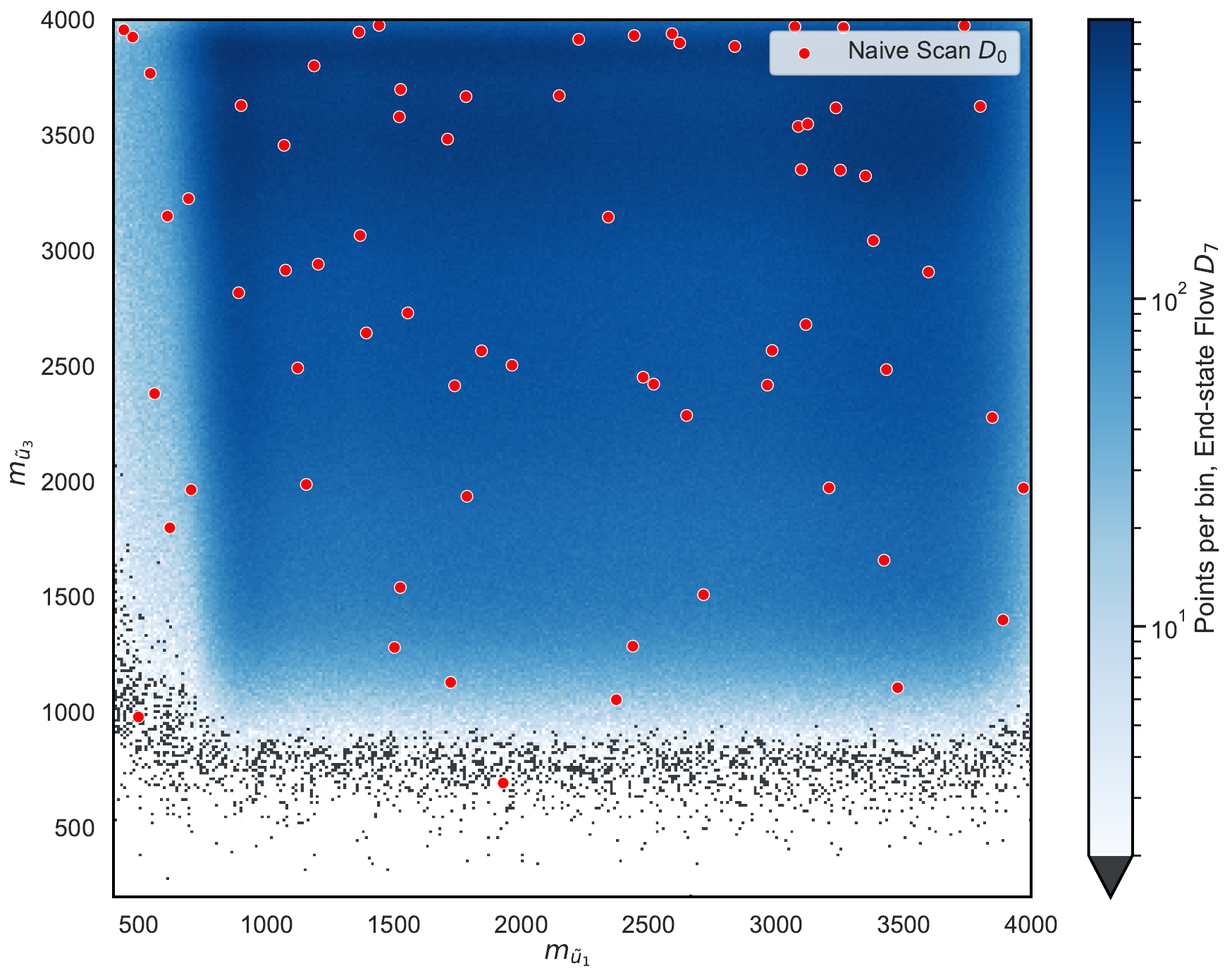}
            \caption{}
            \label{fig:sub2_5}
        \end{subfigure} 
        & 
        \begin{subfigure}{0.46\textwidth}
            \centering
             \includegraphics[width=\textwidth]{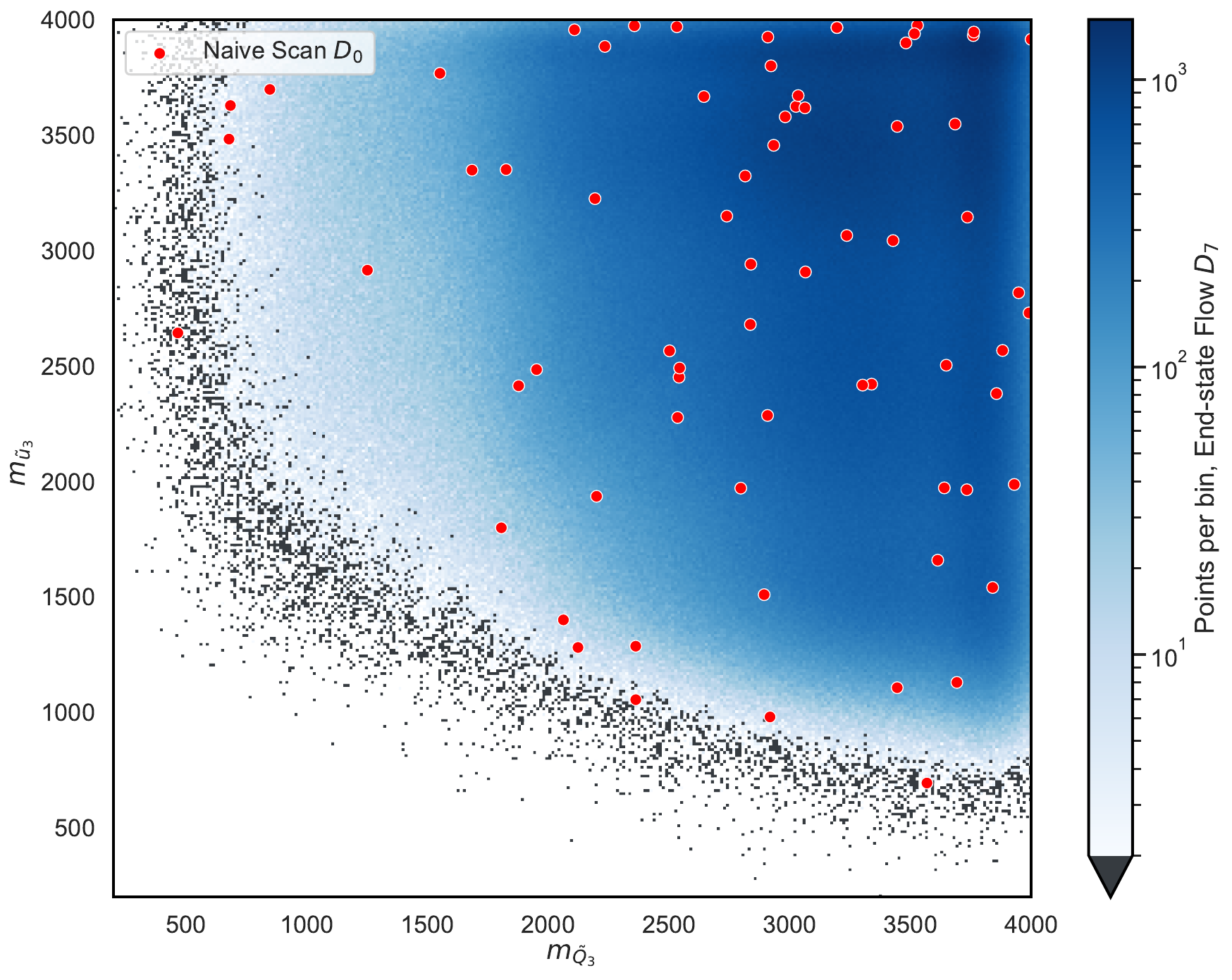}
            \caption{}
            \label{fig:sub2_6}
        \end{subfigure}
    \end{tabular}
    \caption{2D histograms comparing the 7-valid distributions $S^7_0$ from $D_0$ in red, and $S^7_7$ from $D_7$ in blue. Bins containing only a single theory point from $S^7_7$ are shown in charcoal for improved visibility in sparse regions and the axes are set to exclude points outside the initial scan boundaries. The parameters plotted are as follows: a.) $m_{\tilde{e}_3}$   vs. $m_{\tilde{L}_3}$   b.) $m_{\tilde{L}_1}$ vs. $A_b$   c.) $m_{\tilde{Q}_3}$   vs.  $m_{\tilde{Q}_1}$   d.) $m_{\tilde{d}_3}$  vs. $m_{\tilde{Q}_3}$  e.) $m_{\tilde{u}_3}$   vs. $m_{\tilde{u}_1}$    f.) $m_{\tilde{u}_3}$   vs. $m_{\tilde{Q}_3}$  }
     
    \label{fig:main_square_grid2}
\end{figure}

\begin{figure}[H]
    \centering
    \begin{tabular}{cc}
        \begin{subfigure}{0.46\textwidth}
            \centering
            \includegraphics[width=\textwidth]{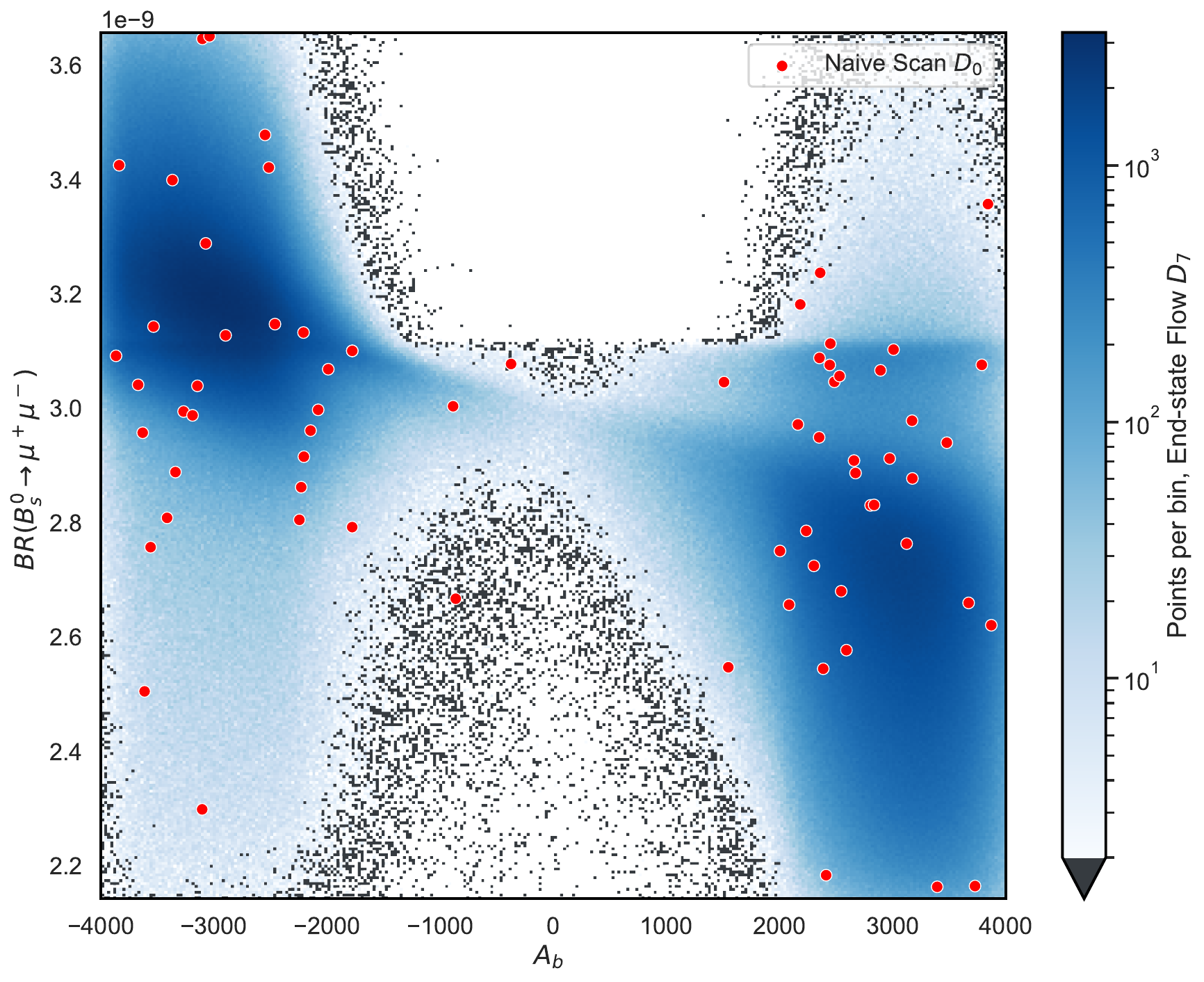}
            \caption{}
            \label{fig:sub3_1}
        \end{subfigure} 
        & 
        \begin{subfigure}{0.46\textwidth}
            \centering
             
     \includegraphics[width=\textwidth]{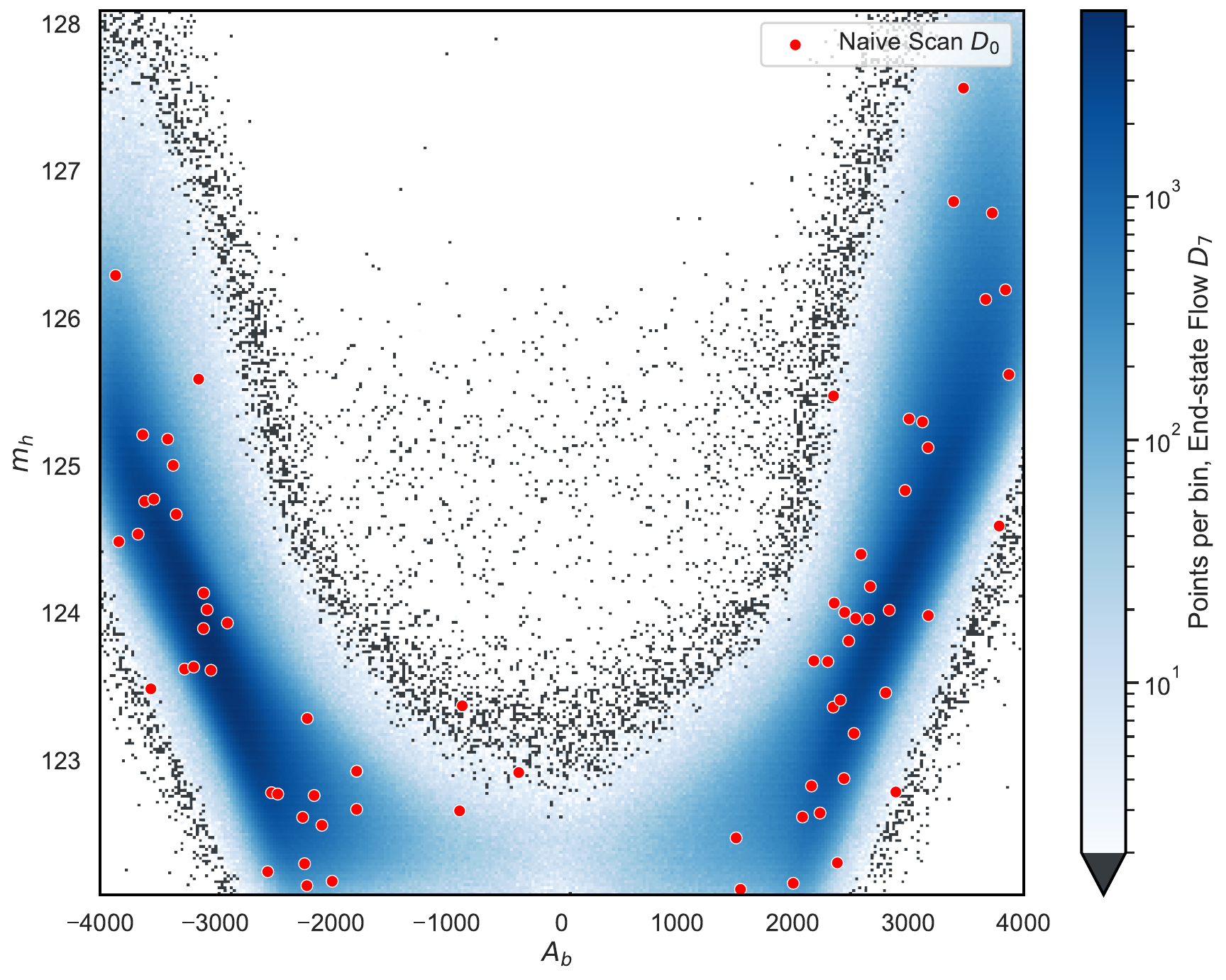}
            \caption{}
            \label{fig:sub3_2}
        \end{subfigure} \\ [0.4cm] 
        
        \begin{subfigure}{0.46\textwidth}
            \centering
            \includegraphics[width=\textwidth]{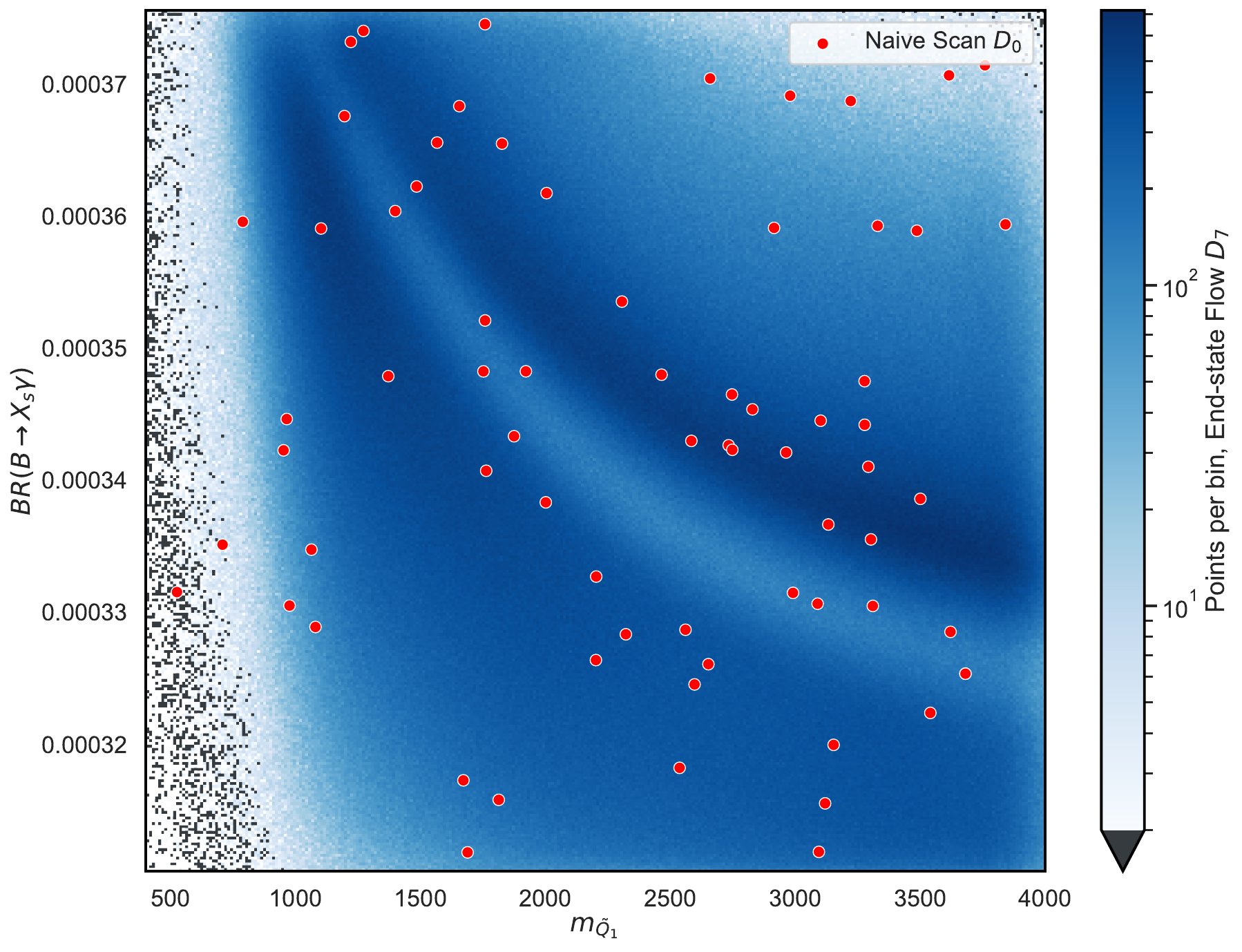}
            \caption{}
            \label{fig:sub3_3}
        \end{subfigure} 
        & 
        \begin{subfigure}{0.46\textwidth}
            \centering
             \includegraphics[width=\textwidth]{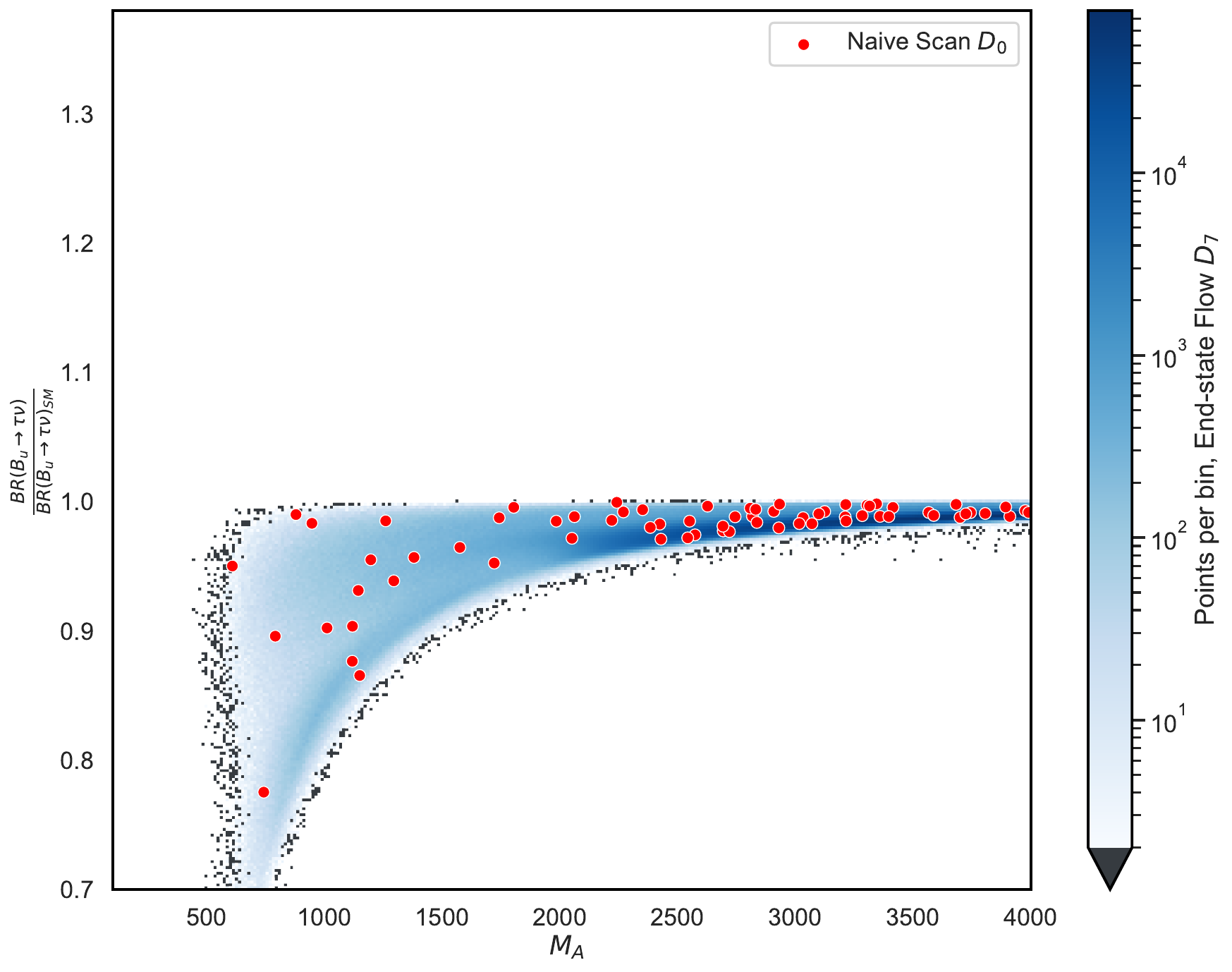}
            \caption{}
            \label{fig:sub3_4}
        \end{subfigure}
\\ [0.4cm] 
        
        \begin{subfigure}{0.46\textwidth}
            \centering
            \includegraphics[width=\textwidth]{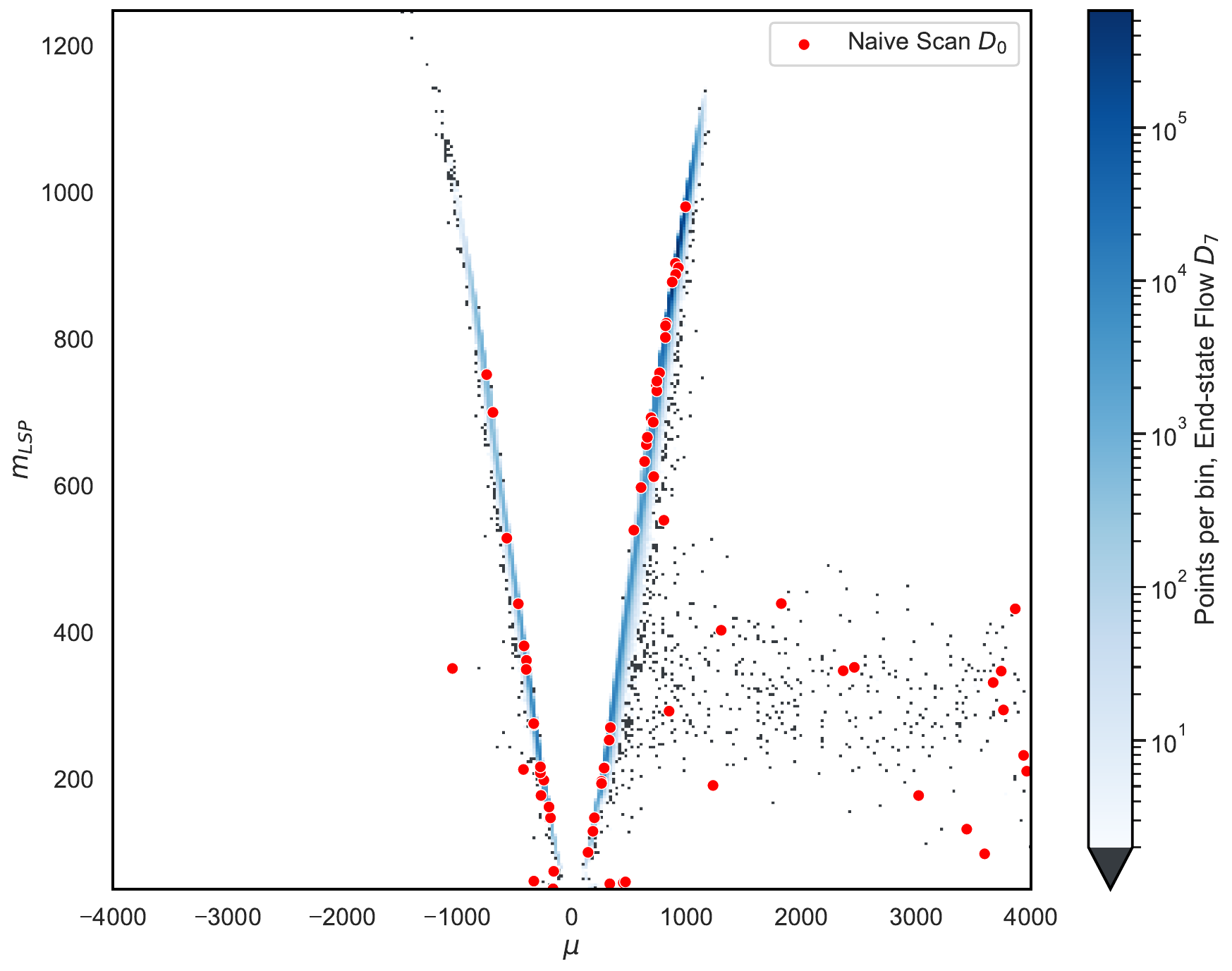}
            \caption{}
            \label{fig:sub3_5}
        \end{subfigure} 
        & 
        \begin{subfigure}{0.46\textwidth}
            \centering
             \includegraphics[width=\textwidth]{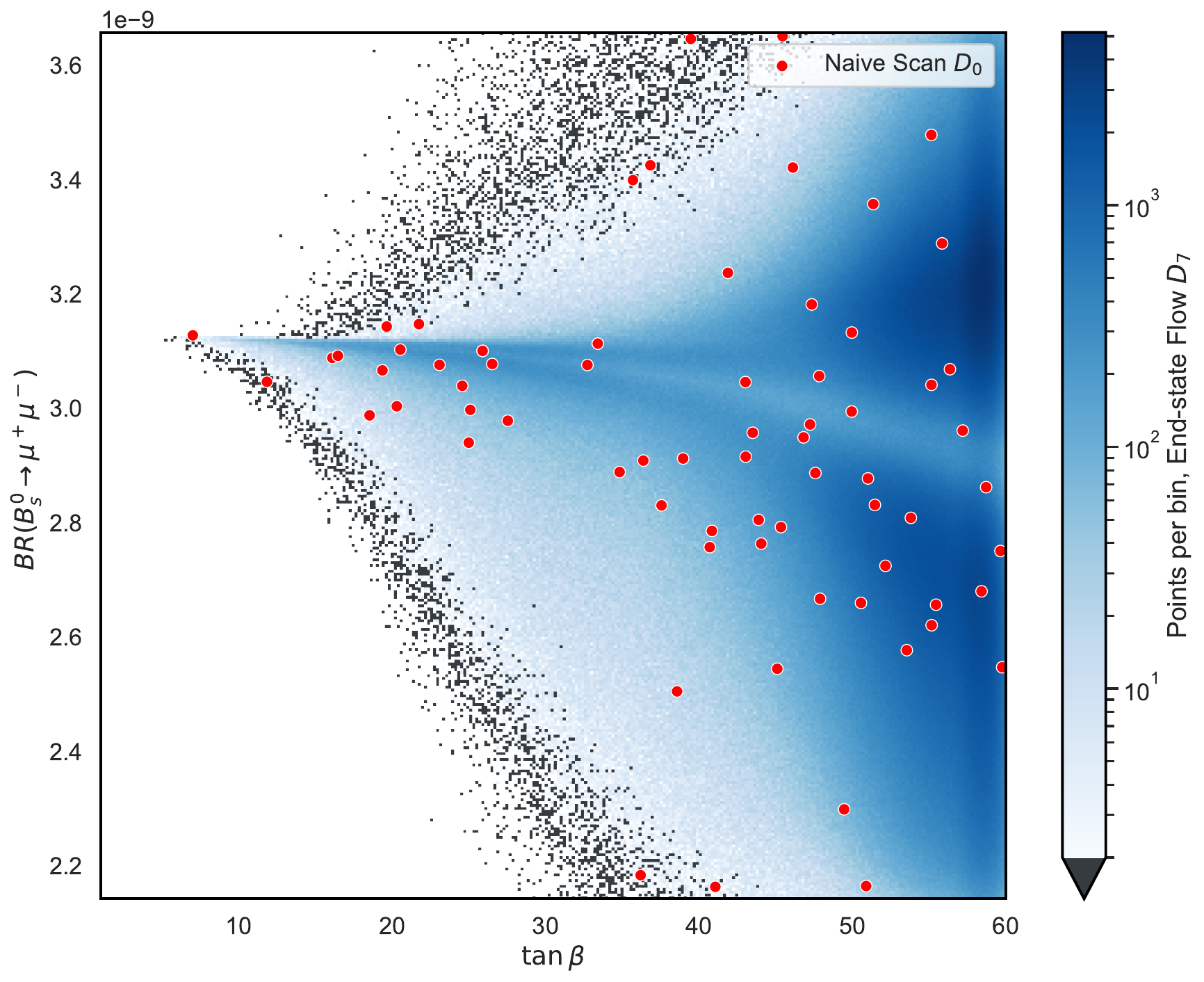}
            \caption{}
            \label{fig:sub3_6}
        \end{subfigure}
    \end{tabular}
    \caption{Selected 2D histograms comparing the 7-valid distributions $S^7_0$ from $D_0$ in red, and $S^7_7$ from $D_7$ in blue. Bins containing only a single theory point from $S^7_7$ are shown in charcoal for improved visibility in sparse regions and the axes for GUT-scale parameters are set to exclude points outside the initial scan boundaries. The parameters plotted are as follows: a.) $BR(B_s^0 \rightarrow \mu^+\mu^-)$ vs. $A_b$   b.) $m_h$ vs. $A_b$   c.) $BR(B \rightarrow X_s\gamma)$ vs.  $m_{\tilde{Q}_1}$    d.) $\frac{BR(B_u \rightarrow \tau\nu)}{BR(B_u \rightarrow \tau\nu)_{SM}}$ vs. $M_A$ e.) $m_{LSP} $   vs. $\mu$  f.) $BR(B_s^0 \rightarrow \mu^+\mu^-)$ vs. $\tan\beta$  }
\label{fig:main_square_grid3}
\end{figure}

\clearpage 
\bibliographystyle{JHEP}
\bibliography{ref} 

@article{Wojcik_2025,
   title={Graph reinforcement learning for exploring model spaces beyond the standard model},
   volume={111},
   ISSN={2470-0029},
   url={http://dx.doi.org/10.1103/PhysRevD.111.035007},
   DOI={10.1103/physrevd.111.035007},
   number={3},
   journal={Physical Review D},
   publisher={American Physical Society (APS)},
   author={Wojcik, George N. and Eu, Shu Tian and Everett, Lisa L.},
   year={2025},
   month=Feb }

@article{Givens1984ACO,
  title={A class of Wasserstein metrics for probability distributions.},
  author={Clark R. Givens and R. M. Shortt},
  journal={Michigan Mathematical Journal},
  year={1984},
  volume={31},
  pages={231-240},
  url={https://api.semanticscholar.org/CorpusID:121338763}
}

@misc{carta2025bpsspectroscopyreinforcementlearning,
      title={BPS spectroscopy with reinforcement learning}, 
      author={Federico Carta and Asa Gauntlett and Finley Griffin and Yang-Hui He},
      year={2025},
      eprint={2501.14863},
      archivePrefix={arXiv},
      primaryClass={hep-th},
      url={https://arxiv.org/abs/2501.14863}, 
}

@article{Nishimura_2023,
   title={Exploring the flavor structure of quarks and leptons with reinforcement learning},
   volume={2023},
   ISSN={1029-8479},
   url={http://dx.doi.org/10.1007/JHEP12(2023)021},
   DOI={10.1007/jhep12(2023)021},
   number={12},
   journal={Journal of High Energy Physics},
   publisher={Springer Science and Business Media LLC},
   author={Nishimura, Satsuki and Miyao, Coh and Otsuka, Hajime},
   year={2023},
   month=Dec }

@INPROCEEDINGS{710701,
  author={Rubner, Y. and Tomasi, C. and Guibas, L.J.},
  booktitle={Sixth International Conference on Computer Vision (IEEE Cat. No.98CH36271)}, 
  title={A metric for distributions with applications to image databases}, 
  year={1998},
  volume={},
  number={},
  pages={59-66},
  doi={10.1109/ICCV.1998.710701}}

@article{Halverson_2019,
   title={Branes with brains: exploring string vacua with deep reinforcement learning},
   volume={2019},
   ISSN={1029-8479},
   url={http://dx.doi.org/10.1007/JHEP06(2019)003},
   DOI={10.1007/jhep06(2019)003},
   number={6},
   journal={Journal of High Energy Physics},
   publisher={Springer Science and Business Media LLC},
   author={Halverson, James and Nelson, Brent and Ruehle, Fabian},
   year={2019},
   month=June }

@misc{harvey2021particlephysicsmodelbuilding,
      title={Particle Physics Model Building with Reinforcement Learning}, 
      author={T. R. Harvey and A. Lukas},
      year={2021},
      eprint={2103.04759},
      archivePrefix={arXiv},
      primaryClass={hep-th},
      url={https://arxiv.org/abs/2103.04759}, 
}

@misc{nishimura2025reinforcementlearningbasedstatisticalsearch,
      title={Reinforcement learning-based statistical search strategy for an axion model from flavor}, 
      author={Satsuki Nishimura and Coh Miyao and Hajime Otsuka},
      year={2025},
      eprint={2409.10023},
      archivePrefix={arXiv},
      primaryClass={hep-ph},
      doi={https://doi.org/10.1007/JHEP10(2025)043},
      url={https://arxiv.org/abs/2409.10023}, 
}

@article{Howard:2021pos,
	doi = {10.1038/s41598-022-10966-7},
	url = {https://doi.org/10.1038/s41598-022-10966-7},
	year = 2022,
	month = {may},
	publisher = {Springer Science and Business Media {LLC}
},
	volume = {12},
	number = {1},
	author = {Jessica N. Howard and Stephan Mandt and Daniel Whiteson and Yibo Yang},
	title = {Learning to simulate high energy particle collisions from unlabeled data},
	journal = {Scientific Reports}
}

@article{Ellis_2008,
   title={The fine-tuning price of neutralino dark matter in models with non-universal Higgs masses},
   volume={2008},
   ISSN={1029-8479},
   url={http://dx.doi.org/10.1088/1126-6708/2008/04/099},
   DOI={10.1088/1126-6708/2008/04/099},
   number={04},
   journal={Journal of High Energy Physics},
   publisher={Springer Science and Business Media LLC},
   author={Ellis, John and King, S.F and Roberts, J.P},
   year={2008},
   month=Apr, pages={099–099} }

@article{Itoh_2005,
   title={Tauonic B Decays in the Minimal Supersymmetric Standard Model},
   volume={114},
   ISSN={1347-4081},
   url={http://dx.doi.org/10.1143/PTP.114.179},
   DOI={10.1143/ptp.114.179},
   number={1},
   journal={Progress of Theoretical Physics},
   publisher={Oxford University Press (OUP)},
   author={Itoh, H. and Komine, S. and Okada, Y.},
   year={2005},
   month=July, pages={179–204} }

@misc{graham2026enhancingdirectdetectionhiggsino,
      title={Enhancing Direct Detection of Higgsino Dark Matter}, 
      author={Peter W. Graham and Harikrishnan Ramani and Samuel S. Y. Wong},
      year={2026},
      eprint={2409.07768},
      archivePrefix={arXiv},
      primaryClass={hep-ph},
      doi={https://doi.org/10.1103/PhysRevD.111.055030},
      url={https://arxiv.org/abs/2409.07768}, 
}

@article{Freese_2016,
   title={MSSM A-funnel and the galactic center excess: prospects for the LHC and direct detection experiments},
   volume={2016},
   ISSN={1029-8479},
   url={http://dx.doi.org/10.1007/JHEP04(2016)059},
   DOI={10.1007/jhep04(2016)059},
   number={4},
   journal={Journal of High Energy Physics},
   publisher={Springer Science and Business Media LLC},
   author={Freese, Katherine and López, Alejandro and Shah, Nausheen R. and Shakya, Bibhushan},
   year={2016},
   month=Apr, pages={1–28} }

@inproceedings{Djouadi1998d,
    author = "Djouadi, A. and others",
    collaboration = "MSSM Working Group",
    title = "{The Minimal supersymmetric standard model: Group summary report}",
    booktitle = "{GDR (Groupement De Recherche) - Supersymetrie}",
    eprint = "hep-ph/9901246",
    archivePrefix = "arXiv",
    reportNumber = "PM-98-45",
    month = "12",
    year = "1998"
}

@inproceedings{FAWCETT:20168R,
  author = "FAWCETT, William James",
  title = "{pMSSM studies with ATLAS and CMS}",
  doi = "10.22323/1.276.0146",
  booktitle = "Proceedings of Fourth Annual Large Hadron Collider Physics {\textemdash} PoS(LHCP2016)",
  year = 2016,
  volume = "276",
  pages = "146"
}

@article{PhysRevLett.126.141801,
  title = {Measurement of the Positive Muon Anomalous Magnetic Moment to 0.46 ppm},
  author = {Abi, B. and Albahri, T. and Al-Kilani, S. and Allspach, D. and Alonzi, L. P. and Anastasi, A. and Anisenkov, A. and Azfar, F. and Badgley, K. and Bae\ss{}ler, S. and Bailey, I. and Baranov, V. A. and Barlas-Yucel, E. and Barrett, T. and Barzi, E. and Basti, A. and Bedeschi, F. and Behnke, A. and Berz, M. and Bhattacharya, M. and Binney, H. P. and Bjorkquist, R. and Bloom, P. and Bono, J. and Bottalico, E. and Bowcock, T. and Boyden, D. and Cantatore, G. and Carey, R. M. and Carroll, J. and Casey, B. C. K. and Cauz, D. and Ceravolo, S. and Chakraborty, R. and Chang, S. P. and Chapelain, A. and Chappa, S. and Charity, S. and Chislett, R. and Choi, J. and Chu, Z. and Chupp, T. E. and Convery, M. E. and Conway, A. and Corradi, G. and Corrodi, S. and Cotrozzi, L. and Crnkovic, J. D. and Dabagov, S. and De Lurgio, P. M. and Debevec, P. T. and Di Falco, S. and Di Meo, P. and Di Sciascio, G. and Di Stefano, R. and Drendel, B. and Driutti, A. and Duginov, V. N. and Eads, M. and Eggert, N. and Epps, A. and Esquivel, J. and Farooq, M. and Fatemi, R. and Ferrari, C. and Fertl, M. and Fiedler, A. and Fienberg, A. T. and Fioretti, A. and Flay, D. and Foster, S. B. and Friedsam, H. and Frle\ifmmode \check{z}\else \v{z}\fi{}, E. and Froemming, N. S. and Fry, J. and Fu, C. and Gabbanini, C. and Galati, M. D. and Ganguly, S. and Garcia, A. and Gastler, D. E. and George, J. and Gibbons, L. K. and Gioiosa, A. and Giovanetti, K. L. and Girotti, P. and Gohn, W. and Gorringe, T. and Grange, J. and Grant, S. and Gray, F. and Haciomeroglu, S. and Hahn, D. and Halewood-Leagas, T. and Hampai, D. and Han, F. and Hazen, E. and Hempstead, J. and Henry, S. and Herrod, A. T. and Hertzog, D. W. and Hesketh, G. and Hibbert, A. and Hodge, Z. and Holzbauer, J. L. and Hong, K. W. and Hong, R. and Iacovacci, M. and Incagli, M. and Johnstone, C. and Johnstone, J. A. and Kammel, P. and Kargiantoulakis, M. and Karuza, M. and Kaspar, J. and Kawall, D. and Kelton, L. and Keshavarzi, A. and Kessler, D. and Khaw, K. S. and Khechadoorian, Z. and Khomutov, N. V. and Kiburg, B. and Kiburg, M. and Kim, O. and Kim, S. C. and Kim, Y. I. and King, B. and Kinnaird, N. and Korostelev, M. and Kourbanis, I. and Kraegeloh, E. and Krylov, V. A. and Kuchibhotla, A. and Kuchinskiy, N. A. and Labe, K. R. and LaBounty, J. and Lancaster, M. and Lee, M. J. and Lee, S. and Leo, S. and Li, B. and Li, D. and Li, L. and Logashenko, I. and Lorente Campos, A. and Luc\`a, A. and Lukicov, G. and Luo, G. and Lusiani, A. and Lyon, A. L. and MacCoy, B. and Madrak, R. and Makino, K. and Marignetti, F. and Mastroianni, S. and Maxfield, S. and McEvoy, M. and Merritt, W. and Mikhailichenko, A. A. and Miller, J. P. and Miozzi, S. and Morgan, J. P. and Morse, W. M. and Mott, J. and Motuk, E. and Nath, A. and Newton, D. and Nguyen, H. and Oberling, M. and Osofsky, R. and Ostiguy, J.-F. and Park, S. and Pauletta, G. and Piacentino, G. M. and Pilato, R. N. and Pitts, K. T. and Plaster, B. and Po\ifmmode \check{c}\else \v{c}\fi{}ani\ifmmode \acute{c}\else \'{c}\fi{}, D. and Pohlman, N. and Polly, C. C. and Popovic, M. and Price, J. and Quinn, B. and Raha, N. and Ramachandran, S. and Ramberg, E. and Rider, N. T. and Ritchie, J. L. and Roberts, B. L. and Rubin, D. L. and Santi, L. and Sathyan, D. and Schellman, H. and Schlesier, C. and Schreckenberger, A. and Semertzidis, Y. K. and Shatunov, Y. M. and Shemyakin, D. and Shenk, M. and Sim, D. and Smith, M. W. and Smith, A. and Soha, A. K. and Sorbara, M. and St\"ockinger, D. and Stapleton, J. and Still, D. and Stoughton, C. and Stratakis, D. and Strohman, C. and Stuttard, T. and Swanson, H. E. and Sweetmore, G. and Sweigart, D. A. and Syphers, M. J. and Tarazona, D. A. and Teubner, T. and Tewsley-Booth, A. E. and Thomson, K. and Tishchenko, V. and Tran, N. H. and Turner, W. and Valetov, E. and Vasilkova, D. and Venanzoni, G. and Volnykh, V. P. and Walton, T. and Warren, M. and Weisskopf, A. and Welty-Rieger, L. and Whitley, M. and Winter, P. and Wolski, A. and Wormald, M. and Wu, W. and Yoshikawa, C.},
  collaboration = {Muon $g\ensuremath{-}2$ Collaboration},
  journal = {Phys. Rev. Lett.},
  volume = {126},
  issue = {14},
  pages = {141801},
  numpages = {11},
  year = {2021},
  month = {Apr},
  publisher = {American Physical Society},
  doi = {10.1103/PhysRevLett.126.141801},
  url = {https://link.aps.org/doi/10.1103/PhysRevLett.126.141801}
}

@article{PhysRevD.73.072003,
  title = {Final report of the E821 muon anomalous magnetic moment measurement at BNL},
  author = {Bennett, G. W. and Bousquet, B. and Brown, H. N. and Bunce, G. and Carey, R. M. and Cushman, P. and Danby, G. T. and Debevec, P. T. and Deile, M. and Deng, H. and Deninger, W. and Dhawan, S. K. and Druzhinin, V. P. and Duong, L. and Efstathiadis, E. and Farley, F. J. M. and Fedotovich, G. V. and Giron, S. and Gray, F. E. and Grigoriev, D. and Grosse-Perdekamp, M. and Grossmann, A. and Hare, M. F. and Hertzog, D. W. and Huang, X. and Hughes, V. W. and Iwasaki, M. and Jungmann, K. and Kawall, D. and Kawamura, M. and Khazin, B. I. and Kindem, J. and Krienen, F. and Kronkvist, I. and Lam, A. and Larsen, R. and Lee, Y. Y. and Logashenko, I. and McNabb, R. and Meng, W. and Mi, J. and Miller, J. P. and Mizumachi, Y. and Morse, W. M. and Nikas, D. and Onderwater, C. J. G. and Orlov, Y. and \"Ozben, C. S. and Paley, J. M. and Peng, Q. and Polly, C. C. and Pretz, J. and Prigl, R. and zu Putlitz, G. and Qian, T. and Redin, S. I. and Rind, O. and Roberts, B. L. and Ryskulov, N. and Sedykh, S. and Semertzidis, Y. K. and Shagin, P. and Shatunov, Yu. M. and Sichtermann, E. P. and Solodov, E. and Sossong, M. and Steinmetz, A. and Sulak, L. R. and Timmermans, C. and Trofimov, A. and Urner, D. and von Walter, P. and Warburton, D. and Winn, D. and Yamamoto, A. and Zimmerman, D.},
  collaboration = {Muon g-2 Collaboration},
  journal = {Phys. Rev. D},
  volume = {73},
  issue = {7},
  pages = {072003},
  numpages = {41},
  year = {2006},
  month = {Apr},
  publisher = {American Physical Society},
  doi = {10.1103/PhysRevD.73.072003},
  url = {https://link.aps.org/doi/10.1103/PhysRevD.73.072003}
}

@article{PhysRevD.91.055002,
  title = {Lessons and prospects from the pMSSM after LHC Run I},
  author = {Cahill-Rowley, M. and Hewett, J. L. and Ismail, A. and Rizzo, T. G.},
  journal = {Phys. Rev. D},
  volume = {91},
  issue = {5},
  pages = {055002},
  numpages = {26},
  year = {2015},
  month = {Mar},
  publisher = {American Physical Society},
  doi = {10.1103/PhysRevD.91.055002},
  url = {https://link.aps.org/doi/10.1103/PhysRevD.91.055002}
}

@misc{cahillrowley2013pmssm,
      title={pMSSM Studies at the 7, 8 and 14 TeV LHC}, 
      author={M. Cahill-Rowley and J. L. Hewett and A. Ismail and T. G. Rizzo},
      year={2013},
      eprint={1307.8444},
      archivePrefix={arXiv},
      primaryClass={hep-ph}
}

@article{Khachatryan_2016,
   title={Phenomenological MSSM interpretation of CMS searches in pp collisions at                 $\sqrt{s}=7$ and 8 TeV},
   volume={2016},
   ISSN={1029-8479},
   url={http://dx.doi.org/10.1007/JHEP10(2016)129},
   DOI={10.1007/jhep10(2016)129},
   number={10},
   journal={Journal of High Energy Physics},
   publisher={Springer Science and Business Media LLC},
   author={Khachatryan, V. and Sirunyan, A. M. and Tumasyan, A. and Adam, W. and Asilar, E. and Bergauer, T. and Brandstetter, J. and Brondolin, E. and Dragicevic, M. and et al.},
   year={2016},
   month={Oct}
}

@Article{Caron2017,
author={Caron, Sascha
and Kim, Jong Soo
and Rolbiecki, Krzysztof
and de Austri, Roberto Ruiz
and Stienen, Bob},
title={The BSM-AI project: SUSY-AI--generalizing LHC limits on supersymmetry with machine learning},
journal={The European Physical Journal C},
year={2017},
month={Apr},
day={24},
volume={77},
number={4},
pages={257},
issn={1434-6052},
doi={10.1140/epjc/s10052-017-4814-9},
url={https://doi.org/10.1140/epjc/s10052-017-4814-9}
}

@article{Kronheim_2021,
   title={Bayesian neural networks for fast SUSY predictions},
   volume={813},
   ISSN={0370-2693},
   url={http://dx.doi.org/10.1016/j.physletb.2020.136041},
   DOI={10.1016/j.physletb.2020.136041},
   journal={Physics Letters B},
   publisher={Elsevier BV},
   author={Kronheim, B.S. and Kuchera, M.P. and Prosper, H.B. and Karbo, A.},
   year={2021},
   month={Feb},
   pages={136041}
}

@article{Ghosh_2012,
   title={How constrained is the constrained MSSM?},
   volume={86},
   ISSN={1550-2368},
   url={http://dx.doi.org/10.1103/PhysRevD.86.055007},
   DOI={10.1103/physrevd.86.055007},
   number={5},
   journal={Physical Review D},
   publisher={American Physical Society (APS)},
   author={Ghosh, Diptimoy and Guchait, Monoranjan and Raychaudhuri, Sreerup and Sengupta, Dipan},
   year={2012},
   month={Sep}
}

@article{Buchmueller2014,
    author = "Buchmueller, O. and Cavanaugh, R. and Roeck, A.D. and et al.",
    title = "{The CMSSM and NUHM1 after LHC Run 1.}",
    doi = "https://doi.org/10.1140/epjc/s10052-014-2922-3",
    journal = "Eur. Phys. J. C",
    volume = "74",
    number = "2922",
    year = "2014"
}

@article{Bridges_2011,
   title={A coverage study of the CMSSM based on ATLAS sensitivity using fast neural networks techniques},
   volume={2011},
   ISSN={1029-8479},
   url={http://dx.doi.org/10.1007/JHEP03(2011)012},
   DOI={10.1007/jhep03(2011)012},
   number={3},
   journal={Journal of High Energy Physics},
   publisher={Springer Science and Business Media LLC},
   author={Bridges, Michael and Cranmer, Kyle and Feroz, Farhan and Hobson, Mike and Ruiz de Austri, Roberto and Trotta, Roberto},
   year={2011},
   month={Mar}
}

@article{Bennett_2013,
	doi = {10.1088/0067-0049/208/2/20},
	url = {https://doi.org/10.1088/0067-0049/208/2/20},
	year = 2013,
	month = {sep},
	publisher = {American Astronomical Society},
	volume = {208},
	number = {2},
	pages = {20},
	author = {C. L. Bennett and D. Larson and J. L. Weiland and N. Jarosik and G. Hinshaw and N. Odegard and K. M. Smith and R. S. Hill and B. Gold and M. Halpern and E. Komatsu and M. R. Nolta and L. Page and D. N. Spergel and E. Wollack and J. Dunkley and A. Kogut and M. Limon and S. S. Meyer and G. S. Tucker and E. L. Wright},
	title = {{NINE}-{YEAR}
		                    {WILKINSON} {MICROWAVE} {ANISOTROPY} {PROBE}
		                    (
		                    {WMAP}
		                    ) {OBSERVATIONS}: {FINAL} {MAPS} {AND} {RESULTS}},
	journal = {The Astrophysical Journal Supplement Series},
}

@article{durkan2019neural,
      title={Neural Spline Flows}, 
      author={Conor Durkan and Artur Bekasov and Iain Murray and George Papamakarios},
      year={2019},
      eprint={1906.04032},
      archivePrefix={arXiv},
      primaryClass={stat.ML}
}

@article{papamakarios2018masked,
      title={Masked Autoregressive Flow for Density Estimation}, 
      author={George Papamakarios and Theo Pavlakou and Iain Murray},
      year={2018},
      eprint={1705.07057},
      archivePrefix={arXiv},
      primaryClass={stat.ML}
}

@book{mlapr,
author = {Bishop, Christopher M.},
title = {Pattern Recognition and Machine Learning (Information Science and Statistics)},
year = {2006},
isbn = {0387310738},
publisher = {Springer-Verlag},
address = {Berlin, Heidelberg}
}

@article{Hollingsworth:2021sii,
	doi = {10.1140/epjc/s10052-021-09941-9},
	url = {https://doi.org/10.1140/epjc/s10052-021-09941-9},
	year = 2021,
	month = {dec},  
	publisher = {Springer Science and Business Media {LLC}
},  
	volume = {81},
	number = {12},
	author = {Jacob Hollingsworth and Michael Ratz and Philip Tanedo and Daniel Whiteson},
	title = {Efficient sampling of constrained high-dimensional theoretical spaces with machine learning},
	journal = {The European Physical Journal C}
}

@misc{Souza,
  doi = {10.48550/ARXIV.2206.09223},
  
  url = {https://arxiv.org/abs/2206.09223},
  
  author = {de Souza, Fernando Abreu and Romão, Miguel Crispim and Castro, Nuno Filipe and Nikjoo, Mehraveh and Porod, Werner},
  
  title = {Exploring Parameter Spaces with Artificial Intelligence and Machine Learning Black-Box Optimisation Algorithms},
  
  publisher = {arXiv},
  
  year = {2022},
  
  copyright = {Creative Commons Attribution 4.0 International}
}

@article{Abel_2014,
	doi = {10.1007/jhep08(2014)010},
  
	url = {https://doi.org/10.1007/jhep08(2014)010},
  
	year = 2014,
	month = {aug},
  
	publisher = {Springer Science and Business Media {LLC}
},
  
	volume = {2014},
  
	number = {8},
  
	author = {Steven Abel and John Rizos},
  
	title = {Genetic algorithms and the search for viable string vacua},
  
	journal = {Journal of High Energy Physics}
}

@ARTICLE{7974883,
  author={Kolouri, Soheil and Park, Se Rim and Thorpe, Matthew and Slepcev, Dejan and Rohde, Gustavo K.},
  journal={IEEE Signal Processing Magazine}, 
  title={Optimal Mass Transport: Signal processing and machine-learning applications}, 
  year={2017},
  volume={34},
  number={4},
  pages={43-59},
  doi={10.1109/MSP.2017.2695801}}

@article{Cerde_o_2015,
   title={Fits to the Fermi-LAT GeV excess with right-handed sneutrino dark matter: Implications for direct and indirect dark matter searches and the LHC},
   volume={91},
   ISSN={1550-2368},
   url={http://dx.doi.org/10.1103/PhysRevD.91.123530},
   DOI={10.1103/physrevd.91.123530},
   number={12},
   journal={Physical Review D},
   publisher={American Physical Society (APS)},
   author={Cerdeño, D. G. and Peiró, M. and Robles, S.},
   year={2015},
   month=June }

@INPROCEEDINGS{9934291,
  author={Kossale, Youssef and Airaj, Mohammed and Darouichi, Aziz},
  booktitle={2022 8th International Conference on Optimization and Applications (ICOA)}, 
  title={Mode Collapse in Generative Adversarial Networks: An Overview}, 
  year={2022},
  volume={},
  number={},
  pages={1-6},
  doi={10.1109/ICOA55659.2022.9934291}}

@article{Bechtle_2014,
   title={HiggsSignals: Confronting arbitrary Higgs sectors with measurements at the Tevatron and the LHC},
   volume={74},
   ISSN={1434-6052},
   url={http://dx.doi.org/10.1140/epjc/s10052-013-2711-4},
   DOI={10.1140/epjc/s10052-013-2711-4},
   number={2},
   journal={The European Physical Journal C},
   publisher={Springer Science and Business Media LLC},
   author={Bechtle, Philip and Heinemeyer, Sven and Stål, Oscar and Stefaniak, Tim and Weiglein, Georg},
   year={2014},
   month=Feb }

@misc{https://doi.org/10.48550/arxiv.1805.03615,
  doi = {10.48550/ARXIV.1805.03615},
  
  url = {https://arxiv.org/abs/1805.03615},
  
  author = {Abel, Steven and Cerdeno, David G. and Robles, Sandra},
  
  title = {The Power of Genetic Algorithms: what remains of the pMSSM?},
  
  publisher = {arXiv},
  
  year = {2018},
  
  copyright = {arXiv.org perpetual, non-exclusive license}
}

@misc{chatterjee2025exploringbsmparameterspace,
      title={Exploring the BSM parameter space with Neural Network aided Simulation-Based Inference}, 
      author={Atrideb Chatterjee and Arghya Choudhury and Sourav Mitra and Arpita Mondal and Subhadeep Mondal},
      year={2025},
      eprint={2502.11928},
      archivePrefix={arXiv},
      primaryClass={hep-ph},
      url={https://arxiv.org/abs/2502.11928}, 
}

@misc{Kolouri:2018,
      title={Sliced-Wasserstein Autoencoder: An Embarrassingly Simple Generative Model}, 
      author={Soheil Kolouri and Phillip E. Pope and Charles E. Martin and Gustavo K. Rohde},
      year={2018},
      eprint={1804.01947},
      archivePrefix={arXiv},
      primaryClass={cs.LG}
}

@article{Spergel_2003,
   title={First‐Year
                    Wilkinson Microwave Anisotropy Probe
                    (
                    WMAP
                    ) Observations: Determination of Cosmological Parameters},
   volume={148},
   ISSN={1538-4365},
   url={http://dx.doi.org/10.1086/377226},
   DOI={10.1086/377226},
   number={1},
   journal={The Astrophysical Journal Supplement Series},
   publisher={American Astronomical Society},
   author={Spergel, D. N. and Verde, L. and Peiris, H. V. and Komatsu, E. and Nolta, M. R. and Bennett, C. L. and Halpern, M. and Hinshaw, G. and Jarosik, N. and Kogut, A. and et al.},
   year={2003},
   month={Sep},
   pages={175–194}
}

@incollection{MARTIN_1998,
	doi = {10.1142/9789812839657_0001},
  
	url = {https://doi.org/10.1142/9789812839657_0001},
  
	year = 1998,
	month = {jul},
  
	publisher = {{WORLD} {SCIENTIFIC}
},
  
	pages = {1--98},
  
	author = {STEPHEN P. MARTIN},
  
	title = {A {SUPERSYMMETRY} {PRIMER}},
  
	booktitle = {Perspectives on Supersymmetry}
}

@article{HAN2017470,
title = {Status of CMSSM in light of current LHC Run-2 and LUX data},
journal = {Physics Letters B},
volume = {769},
pages = {470-476},
year = {2017},
issn = {0370-2693},
doi = {https://doi.org/10.1016/j.physletb.2017.04.026},
url = {https://www.sciencedirect.com/science/article/pii/S0370269317303003},
author = {Chengcheng Han and Ken-ichi Hikasa and Lei Wu and Jin Min Yang and Yang Zhang},
}

@article{PhysRevD.83.095019,
  title = {Impact of CMS Multi-jets and Missing Energy Search on CMSSM Fits},
  author = {Allanach, B. C.},
  journal = {Phys. Rev. D},
  volume = {83},
  issue = {9},
  pages = {095019},
  numpages = {10},
  year = {2011},
  month = {May},
  publisher = {American Physical Society},
  doi = {10.1103/PhysRevD.83.095019},
  url = {https://link.aps.org/doi/10.1103/PhysRevD.83.095019}
}

@misc{Djouadi:1999,
  doi = {10.48550/ARXIV.HEP-PH/9901246},
  
  url = {https://arxiv.org/abs/hep-ph/9901246},
  
  author = {Djouadi, A. and Rosier-Lees, S. and Bezouh, M. and Bizouard, M. A. and Boehm, C. and Borzumati, F. and Briot, C. and Carr, J. and Causse, M. B. and Charles, F. and Chereau, X. and Colas, P. and Duflot, L. and Dupperin, A. and Ealet, A. and El-Mamouni, H. and Ghodbane, N. and Gieres, F. and Gonzalez-Pineiro, B. and Gourmelen, S. and Grenier, G. and Gris, Ph. and Grivaz, J. -F. and Hebrard, C. and Ille, B. and Kneur, J. -L. and Kostantinidis, N. and Layssac, J. and Lebrun, P. and Ledu, R. and Lemaire, M. -C. and LeMouel, Ch. and Lugnier, L. and Mambrini, Y. and Martin, J. P. and Montarou, G. and Moultaka, G. and Muanza, S. and Nuss, E. and Perez, E. and Renard, F. M. and Reynaud, D. and Serin, L. and Thevenet, C. and Trabelsi, A. and Zach, F. and Zerwas, D.},
  
  title = {The Minimal Supersymmetric Standard Model: Group Summary Report},
  
  publisher = {arXiv},
  
  year = {1999},
  
  copyright = {Assumed arXiv.org perpetual, non-exclusive license to distribute this article for submissions made before January 2004}
}

@misc{Morrison:2022,
  doi = {10.48550/ARXIV.2203.13403},
  
  url = {https://arxiv.org/abs/2203.13403},
  
  author = {Morrison, Logan and Profumo, Stefano and Tamanas, John},
  
  title = {Simulation Based Inference for Efficient Theory Space Sampling: an Application to Supersymmetric Explanations of the Anomalous Muon (g-2)},
  
  publisher = {arXiv},
  
  year = {2022},
  
  copyright = {Creative Commons Attribution 4.0 International}
}

@article{micrOMEGAs,
   author = {Belanger, G. and Boudjema, F. and Pukhov, A. and Semenov, A.},
   title = {micrOMEGAs: A tool for dark matter studies},
   volume={33},
   ISSN={03905551, 03905551},
   url={https://doi.org/10.1393/ncc/i2010-10591-3},
   DOI={10.1393/ncc/i2010-10591-3},
   number={2},
   journal={Il Nuovo Cimento C},
   publisher={SIF},
   year={2010},
   month={Aug},
   pages={111–116}
   }

@article{ALLANACH2002305,
title = {SOFTSUSY: A program for calculating supersymmetric spectra},
journal = {Computer Physics Communications},
volume = {143},
number = {3},
pages = {305-331},
year = {2002},
issn = {0010-4655},
doi = {https://doi.org/10.1016/S0010-4655(01)00460-X},
url = {https://www.sciencedirect.com/science/article/pii/S001046550100460X},
author = {B.C. Allanach},

}

@article{20121,
title = {Observation of a new particle in the search for the Standard Model Higgs boson with the ATLAS detector at the LHC},
journal = {Physics Letters B},
volume = {716},
number = {1},
pages = {1-29},
year = {2012},
issn = {0370-2693},
doi = {https://doi.org/10.1016/j.physletb.2012.08.020},
url = {https://www.sciencedirect.com/science/article/pii/S037026931200857X},
author = {G. Aad and T. Abajyan and B. Abbott and J. Abdallah and S. {Abdel Khalek} and A.A. Abdelalim and O. Abdinov and R. Aben and B. Abi and M. Abolins and et al.
}}

@article{ce431d39f29d462482f95f2cb27c9583,
title = "Study of the mass and spin-parity of the Higgs boson candidate via its decays to Z boson pairs",
author = "S. Chatrchyan and V. Khachatryan and Sirunyan, {A. M.} and A. Tumasyan and W. Adam and E. Aguilo and T. Bergauer and M. Dragicevic and J. Er{\"o} and C. Fabjan and et al.",
year = "2013",
month = feb,
day = "21",
doi = "10.1103/PhysRevLett.110.081803",
language = "English (US)",
volume = "110",
journal = "Physical Review Letters",
issn = "0031-9007",
publisher = "American Physical Society",
number = "8",
}

@article{Aad_2015,
   title={Summary of the ATLAS experiment’s sensitivity to supersymmetry after LHC Run 1 — interpreted in the phenomenological MSSM},
   volume={2015},
   ISSN={1029-8479},
   url={http://dx.doi.org/10.1007/JHEP10(2015)134},
   DOI={10.1007/jhep10(2015)134},
   number={10},
   journal={Journal of High Energy Physics},
   publisher={Springer Science and Business Media LLC},
   author={Aad, G. and Abbott, B. and Abdallah, J. and Abdinov, O. and Aben, R. and Abolins, M. and AbouZeid, O. S. and Abramowicz, H. and Abreu, H. and et al.},
   year={2015},
   month={Oct}
}

@article{Caron_2019,
   title={Constraining the parameters of high-dimensional models with active learning},
   volume={79},
   ISSN={1434-6052},
   url={http://dx.doi.org/10.1140/epjc/s10052-019-7437-5},
   DOI={10.1140/epjc/s10052-019-7437-5},
   number={11},
   journal={The European Physical Journal C},
   publisher={Springer Science and Business Media LLC},
   author={Caron, Sascha and Heskes, Tom and Otten, Sydney and Stienen, Bob},
   year={2019},
   month=Nov }

@article{Chatterjee_2025,
   title={Exploring the BSM parameter space with neural network aided Simulation-Based Inference},
   volume={2025},
   ISSN={1029-8479},
   url={http://dx.doi.org/10.1007/JHEP12(2025)138},
   DOI={10.1007/jhep12(2025)138},
   number={12},
   journal={Journal of High Energy Physics},
   publisher={Springer Science and Business Media LLC},
   author={Chatterjee, Atrideb and Choudhury, Arghya and Mitra, Sourav and Mondal, Arpita and Mondal, Subhadeep},
   year={2025},
   month=Dec }

@misc{https://doi.org/10.48550/arxiv.2207.05103,
  doi = {10.48550/ARXIV.2207.05103},
  
  url = {https://arxiv.org/abs/2207.05103},
  
  author = {Dickinson, Jennet and Bein, Samuel and Heinemeyer, Sven and Hiltbrand, Joshua and Hirschauer, Jim and Hopkins, Walter and Lipeles, Elliot and Mrowietz, Malte and Strobbe, Nadja},
  
  title = {A Grand Scan of the pMSSM Parameter Space for Snowmass 2021},
  
  publisher = {arXiv},
  
  year = {2022},
  
  copyright = {arXiv.org perpetual, non-exclusive license}
}

@article{Kobyzev_2021,
	doi = {10.1109/tpami.2020.2992934},
  
	url = {https://doi.org/10.1109/tpami.2020.2992934},
  
	year = 2021,
	month = {nov},
  
	publisher = {Institute of Electrical and Electronics Engineers ({IEEE})},
  
	volume = {43},
  
	number = {11},
  
	pages = {3964--3979},
  
	author = {Ivan Kobyzev and Simon J.D. Prince and Marcus A. Brubaker},
  
	title = {Normalizing Flows: An Introduction and Review of Current Methods},
  
	journal = {{IEEE} Transactions on Pattern Analysis and Machine Intelligence}
}

@misc{kumar2022shining,
      title={Shining light on data: Geometric data analysis through quantum dynamics}, 
      author={Akshat Kumar and Mohan Sarovar},
      year={2022},
      eprint={2212.00682},
      archivePrefix={arXiv},
      primaryClass={quant-ph}
}

@misc{kumar2022manifold,
      title={Manifold learning via quantum dynamics}, 
      author={Akshat Kumar and Mohan Sarovar},
      year={2022},
      eprint={2112.11161},
      archivePrefix={arXiv},
      primaryClass={quant-ph}
}

@misc{brehmer2020flows,
      title={Flows for simultaneous manifold learning and density estimation}, 
      author={Johann Brehmer and Kyle Cranmer},
      year={2020},
      eprint={2003.13913},
      archivePrefix={arXiv},
      primaryClass={stat.ML}
}

@misc{park2022neural,
      title={Neural Embedding: Learning the Embedding of the Manifold of Physics Data}, 
      author={Sang Eon Park and Philip Harris and Bryan Ostdiek},
      year={2022},
      eprint={2208.05484},
      archivePrefix={arXiv},
      primaryClass={hep-ph}
}

@misc{baretz2025aiassistedneutrinoflavortheory,
      title={Towards AI-assisted Neutrino Flavor Theory Design}, 
      author={Jason Benjamin Baretz and Max Fieg and Vijay Ganesh and Aishik Ghosh and V. Knapp-Perez and Jake Rudolph and Daniel Whiteson},
      year={2025},
      eprint={2506.08080},
      archivePrefix={arXiv},
      primaryClass={hep-ph},
      url={https://arxiv.org/abs/2506.08080}, 
}

@misc{baretz2023visualizationefficientgenerationconstrained,
      title={Visualization and Efficient Generation of Constrained High-dimensional Theoretical Parameter Spaces}, 
      author={Jason Baretz and Nicholas Carrara and Jacob Hollingsworth and Daniel Whiteson},
      year={2023},
      eprint={2305.12225},
      archivePrefix={arXiv},
      primaryClass={hep-ph},
      url={https://arxiv.org/abs/2305.12225}, 
}

@misc{heavyflavoraveraginggroup2014averagesbhadronchadrontaulepton,
      title={Averages of $b$-hadron, $c$-hadron, and $\tau$-lepton properties as of summer 2014}, 
      author={Heavy Flavor Averaging Group and Y. Amhis and Sw. Banerjee and E. Ben-Haim and S. Blyth and A. Bozek and C. Bozzi and A. Carbone and R. Chistov and M. Chrząszcz and G. Cibinetto and J. Dingfelder and M. Gelb and M. Gersabeck and T. Gershon and L. Gibbons and B. Golob and R. Harr and K. Hayasaka and H. Hayashii and T. Kuhr and O. Leroy and A. Lusiani and K. Miyabayashi and P. Naik and S. Nishida and A. Oyanguren Campos and M. Patel and D. Pedrini and M. Petrič and M. Rama and M. Roney and M. Rotondo and O. Schneider and C. Schwanda and A. J. Schwartz and B. Shwartz and J. G. Smith and R. Tesarek and K. Trabelsi and P. Urquijo and R. Van Kooten and A. Zupanc},
      year={2014},
      eprint={1412.7515},
      archivePrefix={arXiv},
      primaryClass={hep-ex},
      url={https://arxiv.org/abs/1412.7515}, 
}

@ARTICLE{Khachatryan2015-nq,
  title    = "Observation of the rare Bs0 $\rightarrow \mu+\mu-$ decay from the
              combined analysis of {CMS} and {LHCb} data",
  author   = "Khachatryan, V and Sirunyan, A M and Tumasyan, A and Adam, W and
              Bergauer, T and Dragicevic, M and Er{\"o}, J and Friedl, M and
              Fr{\"u}hwirth, R and Ghete, V M and Hartl, C and H{\"o}rmann, N
              and Hrubec, J and Jeitler, M and Kiesenhofer, W and Kn{\"u}nz, V
              and Krammer, M and Kr{\"a}tschmer, I and Liko, D and Mikulec, I
              and Rabady, D and Rahbaran, B and Rohringer, H and Sch{\"o}fbeck,
              R and Strauss, J and Treberer-Treberspurg, W and Waltenberger, W
              and Wulz, C-E and Mossolov, V and Shumeiko, N and Suarez
              Gonzalez, J and Alderweireldt, S and Bansal, S and Cornelis, T
              and De Wolf, E A and Janssen, X and Knutsson, A and Lauwers, J
              and Luyckx, S and Ochesanu, S and Rougny, R and Van De Klundert,
              M and Van Haevermaet, H and Van Mechelen, P and Van Remortel, N
              and Van Spilbeeck, A and Blekman, F and Blyweert, S and D'Hondt,
              J and Daci, N and Heracleous, N and Keaveney, J and Lowette, S
              and Maes, M and Olbrechts, A and Python, Q and Strom, D and
              Tavernier, S and Van Doninck, W and Van Mulders, P and Van Onsem,
              G P and Villella, I and Caillol, C and Clerbaux, B and De
              Lentdecker, G and Dobur, D and Favart, L and Gay, A P R and
              Grebenyuk, A and L{\'e}onard, A and Mohammadi, A and Perni{\`e},
              L and Randle-conde, A and Reis, T and Seva, T and Thomas, L and
              Vander Velde, C and Vanlaer, P and Wang, J and Zenoni, F and
              Adler, V and Beernaert, K and Benucci, L and Cimmino, A and
              Costantini, S and Crucy, S and Dildick, S and Fagot, A and
              Garcia, G and Mccartin, J and Ocampo Rios, A A and Ryckbosch, D
              and Salva Diblen, S and Sigamani, M and Strobbe, N and Thyssen, F
              and Tytgat, M and Yazgan, E and Zaganidis, N and Basegmez, S and
              Beluffi, C and Bruno, G and Castello, R and Caudron, A and Ceard,
              L and Da Silveira, G G and Delaere, C and du Pree, T and Favart,
              D and Forthomme, L and Giammanco, A and Hollar, J and Jafari, A
              and Jez, P and Komm, M and Lemaitre, V and Nuttens, C and Pagano,
              D and Perrini, L and Pin, A and Piotrzkowski, K and Popov, A and
              Quertenmont, L and Selvaggi, M and Vidal Marono, M and Vizan
              Garcia, J M and Beliy, N and Caebergs, T and Daubie, E and
              Hammad, G H and Ald{\'a} J{\'u}nior, W L and Alves, G A and
              Brito, L and Correa Martins Junior, M and Dos Reis Martins, T and
              Mora Herrera, C and Pol, M E and Rebello Teles, P and Carvalho, W
              and Chinellato, J and Cust{\'o}dio, A and Da Costa, E M and De
              Jesus Damiao, D and De Oliveira Martins, C and Fonseca De Souza,
              S and Malbouisson, H and Matos Figueiredo, D and Mundim, L and
              Nogima, H and Prado Da Silva, W L and Santaolalla, J and Santoro,
              A and Sznajder, A and Tonelli Manganote, E J and Vilela Pereira,
              A and Bernardes, C A and Dogra, S and Fernandez Perez Tomei, T R
              and Gregores, E M and Mercadante, P G and Novaes, S F and Padula,
              Sandra S and Aleksandrov, A and Genchev, V and Hadjiiska, R and
              Iaydjiev, P and Marinov, A and Piperov, S and Rodozov, M and
              Sultanov, G and Vutova, M and Dimitrov, A and Glushkov, I and
              Litov, L and Pavlov, B and Petkov, P and Bian, J G and Chen, G M
              and Chen, H S and Chen, M and Cheng, T and Du, R and Jiang, C H
              and Plestina, R and Romeo, F and Tao, J and Wang, Z and
              Asawatangtrakuldee, C and Ban, Y and Li, Q and Liu, S and Mao, Y
              and Qian, S J and Wang, D and Xu, Z and Zou, W and Avila, C and
              Cabrera, A and Chaparro Sierra, L F and Florez, C and Gomez, J P
              and Gomez Moreno, B and Sanabria, J C and Godinovic, N and Lelas,
              D and Polic, D and Puljak, I and Antunovic, Z and Kovac, M and
              Brigljevic, V and Kadija, K and Luetic, J and Mekterovic, D and
              Sudic, L and Attikis, A and Mavromanolakis, G and Mousa, J and
              Nicolaou, C and Ptochos, F and Razis, P A and Bodlak, M and
              Finger, M and Finger, Jr, M and Assran, Y and Ellithi Kamel, A
              and Mahmoud, M A and Radi, A and Kadastik, M and Murumaa, M and
              Raidal, M and Tiko, A and Eerola, P and Fedi, G and Voutilainen,
              M and H{\"a}rk{\"o}nen, J and Karim{\"a}ki, V and Kinnunen, R and
              Kortelainen, M J and Lamp{\'e}n, T and Lassila-Perini, K and
              Lehti, S and Lind{\'e}n, T and Luukka, P and M{\"a}enp{\"a}{\"a},
              T and Peltola, T and Tuominen, E and Tuominiemi, J and Tuovinen,
              E and Wendland, L and Talvitie, J and Tuuva, T and Besancon, M
              and Couderc, F and Dejardin, M and Denegri, D and Fabbro, B and
              Faure, J L and Favaro, C and Ferri, F and Ganjour, S and
              Givernaud, A and Gras, P and Hamel de Monchenault, G and Jarry, P
              and Locci, E and Malcles, J and Rander, J and Rosowsky, A and
              Titov, M and Baffioni, S and Beaudette, F and Busson, P and
              Charlot, C and Dahms, T and Dalchenko, M and Dobrzynski, L and
              Filipovic, N and Florent, A and Granier de Cassagnac, R and
              Mastrolorenzo, L and Min{\'e}, P and Mironov, C and Naranjo, I N
              and Nguyen, M and Ochando, C and Ortona, G and Paganini, P and
              Regnard, S and Salerno, R and Sauvan, J B and Sirois, Y and
              Veelken, C and Yilmaz, Y and Zabi, A and Agram, J-L and Andrea, J
              and Aubin, A and Bloch, D and Brom, J-M and {CMS Collaboration}",
  journal  = "Nature",
  volume   =  522,
  number   =  7554,
  pages    = "68--72",
  month    =  jun,
  year     =  2015
}

@article{Golling_2023,
   title={Morphing one dataset into another with maximum likelihood estimation},
   volume={108},
   ISSN={2470-0029},
   url={http://dx.doi.org/10.1103/PhysRevD.108.096018},
   DOI={10.1103/physrevd.108.096018},
   number={9},
   journal={Physical Review D},
   publisher={American Physical Society (APS)},
   author={Golling, Tobias and Klein, Samuel and Mastandrea, Radha and Nachman, Benjamin and Raine, John Andrew},
   year={2023},
   month=Nov }

@misc{klein2022flowsflowstrainingnormalizing,
      title={Flows for Flows: Training Normalizing Flows Between Arbitrary Distributions with Maximum Likelihood Estimation}, 
      author={Samuel Klein and John Andrew Raine and Tobias Golling},
      year={2022},
      eprint={2211.02487},
      archivePrefix={arXiv},
      primaryClass={cs.LG},
      url={https://arxiv.org/abs/2211.02487}, 
}

@ARTICLE{Lipman2022-rt,
  title         = "Flow Matching for generative modeling",
  author        = "Lipman, Yaron and Chen, Ricky T Q and Ben-Hamu, Heli and
                   Nickel, Maximilian and Le, Matt",
  month         =  oct,
  year          =  2022,
  copyright     = "http://arxiv.org/licenses/nonexclusive-distrib/1.0/",
  archivePrefix = "arXiv",
  primaryClass  = "cs.LG",
  eprint        = "2210.02747"
}

@ARTICLE{Akeroyd2010-xh,
  title    = "Measuring Vuband probing {SUSY} with double ratios of purely
              leptonic decays of {B} and {D} mesons",
  author   = "Akeroyd, A G and Mahmoudi, F",
  journal  = "Journal of High Energy Physics",
  volume   =  2010,
  number   =  10,
  pages    = "38",
  month    =  oct,
  year     =  2010
}

\end{document}